\documentclass{article}
\usepackage{graphicx} 
\usepackage{amsmath}
\usepackage{booktabs}
\usepackage{amsfonts}
\usepackage{amsthm}
\usepackage{dsfont}
\usepackage{amssymb}
\usepackage{bbm}
\usepackage{appendix}
\usepackage{url}
\usepackage{xcolor}
\usepackage{natbib}
\usepackage{authblk}
\newtheorem{assumption}{Assumption}
\newtheorem{theorem}{Theorem}
\newtheorem{lemma}[theorem]{Lemma}
\newtheorem{example}[theorem]{Example}
\newtheorem{proposition}[theorem]{Proposition}
\newtheorem{corollary}[theorem]{Corollary}
\newcommand\independent{\protect\mathpalette{\protect\independenT}{\perp}}
\def\independenT#1#2{\mathrel{\rlap{$#1#2$}\mkern2mu{#1#2}}}
\usepackage[margin=1in]{geometry}
\title{Tensor decomposed factor loadings for time-varying covariance estimation and counterfactual imputation}
\author[1]{Luke Hardcastle}
\author[2]{Arkaprava Roy}
\author[1]{Pantelis Samartsidis}
\affil[1]{Medical Research Council Biostatistics Units, University of Cambridge, UK}
\affil[2]{Department of Biostatistics, University of Florida}
\date{}
\begin{document}

\maketitle

\begin{abstract}
    Factor models are a common tool for covariance estimation and counterfactual imputation in panel data settings, where data are assumed to depend on a small number of latent factors. A standard assumption of this approach is that the unit specific loadings remain constant in time, implying the same between-unit covariance structure at all time points. When this assumption fails, covariance estimates and estimates of causal effects will be biased. We propose a novel factor analysis model that incorporates a smoothly varying time-varying factor loadings matrix. The main contribution is to model this temporal variation using tensor decomposition techniques and B-spline approximations, retaining a parsimonious and low-dimensional representation of the time-varying loadings. We show how standard shrinkage priors can be adapted to jointly infer the number of factors and the tensor rank, and outline an MCMC algorithm for posterior sampling. The model exhibits improved performance compared to alternative dynamic factor models in terms of covariance estimation. For counterfactual imputation, however, we show that the standard factor model is robust to misspecification of the loadings matrix when the number of factors is unknown. The model is applied to simulated data and data on the impact of election day registration policies on voter turnout.
\end{abstract}

\section{Introduction}
\label{sec;1Introduction}
This paper concerns the Bayesian latent factor model for Gaussian outcomes
\begin{gather}
    \label{eq;1StandardFactorModel}
    y_{t} = \Lambda_0\eta_t + \epsilon_t, \quad t = 1,\dots,T \\
    \nonumber
    \eta_t \sim \text{Normal}(0,I_J), \quad \epsilon_t \sim \text{Normal}(0,\Sigma).
\end{gather}
Here $y_t \in \mathbb{R}^N$ is a vector of observations at time $t$, $\eta_t$ is a vector of time dependent latent factors, $\Lambda_0 \in \mathbb{R}^{N\times J}$ is the matrix of factor loadings, and $\Sigma \in \mathbb{R}^{N\times N}$ is a diagonal matrix containing unit specific idiosyncratic variances, $\sigma^2_i$. A key assumption encoded by \eqref{eq;1StandardFactorModel} is that the marginal between unit covariance structure is time-invariant, as revealed by marginalising out the latent factors
\begin{equation}
    \label{eq;1FixedCovariance}
    \Omega_t := \text{Cov}(y_t\mid\Lambda_0,\Sigma) = \Lambda_0\Lambda_0^\top + \Sigma.
\end{equation}

Factor models and extensions are widely used in a variety of application areas including finance \citep{lopes2004bayesian,fruhwirth2025sparse}, genomics \citep{carvalho2008high, liang2025bayesian}, ecology \citep{heaps2024structured} and epidemiology \citep{samartsidis2024bayesian} for the purposes of covariance estimation and forecasting. A more recent application is in the field of causal inference when estimating individual treatment effects of non-randomised interventions \citep{xu2017generalized,pang2022bayesian}. For untreated potential outcomes, $y_{it}^{(0)}$ generated according to \eqref{eq;1StandardFactorModel}, missing observations \citep{rubin2005causal}, i.e.\ counterfactuals, can be imputed using the inferred covariance \eqref{eq;1FixedCovariance} and the observed untreated outcomes. Working in the Bayesian paradigm, this corresponds to simulating counterfactuals from the inferred posterior predictive distribution conditional on the observed untreated outcomes. This approach is a natural generalisation of the common difference-in-differences design for estimating causal effects, see \citet{samartsidis2019assessing} and \citet{arkhangelsky2024causal} for recent reviews of approaches in this area. A ubiquitous assumption required to estimate causal effects in this context is that the data-generating model has been correctly specified. This has motivated a range of recent extensions that account for increasingly complex data-generating processes, as well as that allow for weaker assumptions required to identify and estimate causal effects. These include the incorporation of data from multiple studies, and simultaneous modelling of the treatment and outcome mechanisms \citep{nethery2023integrated,samartsidis2024bayesian, schmidt2025bayesian}. 

For factor models, the assumption that the true data-generating process is given by \eqref{eq;1StandardFactorModel} implies that \eqref{eq;1FixedCovariance} is time-invariant. When this does not hold, i.e.\ when the covariance varies in time, the model is misspecified and both covariance estimates and estimates of causal effects will be biased. The central aim of the work is to weaken the assumption of a time invariant covariance matrix \eqref{eq;1FixedCovariance}, and to study the performance of the resulting model in both the context of covariance estimation and counterfactual imputation. 

There are several existing approaches to handle this form of misspecification. Factor stochastic volatility models allow for time-varying covariances through dynamic factor variances \citep{chib2006analysis, kastner2017efficient}. More directly, \citet{lopes2007factor} introduced both a factor loadings model with a random walk prior on the loadings, and both \citet{motta2011locally} and \citet{su2017time} introduced smooth time-varying factor loadings from the frequentist perspective. Further, \citet{durante2014locally,fox2015bayesian} account for variation in the factor loadings using Gaussian processes, with the former explicitly considering temporal variation. Specifically in the context of counterfactual imputation time-varying synthetic controls are often considered within the framework of dynamic linear models, for example by \citet{brodersen2015inferring, klinenberg2023synthetic,li2025compositional}.

\subsection{Our contributions}
\label{sec;1.1Contributions}

We introduce a time-varying covariance through a time-varying factor loadings matrix
\begin{gather}
    \label{eq;1TensorFactorModel_simple}
    y_{t} = \Lambda_{:,:,t}\eta_t + \epsilon_t.
\end{gather}
Our primary contribution is to view $\Lambda \in \mathbb{R}^{N\times J\times T}$ as a third-order tensor, with frontal slices $\Lambda_{:,:,t}$ representing the $N\times J$ factor loadings matrix at time $t$. We then induce temporal dependence in the factor loadings, and therefore also the covariance matrix, through a tensor decomposition, such that the temporal variation in each entry of $\Lambda$ can be modelled via a mixture of a small number of shared B-splines. The standard factor model exploits low-rank structure to impute missing observations. Our approach can be seen as exploiting low-rank structure within the low-rank structure, to account for temporal variation in $\Lambda$.

Section~\ref{sec;2TheModel} introduces the model and specification of the prior distribution. We show how to extend commonly used existing priors with a global-local shrinkage structure to jointly determine both the number of factors and the tensor rank and study the properties of the prior that the time-varying loadings inherit. In Section~\ref{sec;3LargeSampleProperties} we study the large sample properties of the proposed model when estimating the variance-covariance matrix, showing under standard assumptions the model achieves the standard non-parametric rate of posterior contraction in terms of average negative log-affinity and Hellinger divergence and that this can be extended to convergence in Frobenius norm.

Section~\ref{sec;4OtherApproaches} focuses on the performance of the model in the counterfactual imputation setting. We show that the time-varying model improves accuracy of counterfactual estimates compared to the standard factor model when the number of factors is correctly specified in both models. When a prior is used to infer the number of factors, however, we show that the standard factor model is generally able to account for temporal variation by increasing the number of factors and outline when specification of the time-varying loadings model will have the largest benefit.  Section~\ref{sec;5Computation} outlines the approach to posterior computation using Gibbs sampling within a non-reversible parallel tempering procedure. We conclude the paper with extensive simulation studies evaluating model performance in both covariance estimation (Section~\ref{sec;6CovEst}) and counterfactual imputation (Section~\ref{sec;7CF}), and an application to data evaluating the causal impact election day voter registration policies.

\section{Tensor decomposed factor-loadings}
\label{sec;2TheModel}
\subsection{Tensors and tensor decomposition}
\label{sec;2.1Tensors}
We introduce relevant content for understanding tensors and tensor decompositions. A more detailed exposition of relevant concepts can be found in \citet{kolda2009tensor}. In this work we are interested in third-order tensors, $\Phi \in \mathbb{R}^{N\times J\times T}$. Here, $N, J$ and $T$ are the dimensions of the modes of the tensor. Working directly in the setting of factor models we will refer to these modes respectively as the unit mode, factor mode and temporal mode throughout. The vector derived by fixing two indices of the tensor is commonly known as a fibre, denoted $\Phi_{i,j,:} \in \mathbb{R}^T$, and the matrix derived by fixing a single index is referred to as a slice, e.g.\ the frontal slice $\Phi_{:,:,t} \in \mathbb{R}^{N\times J}$.

The tensor $\Phi$ is said to admit a rank-$R$ CANDECOMP/PARAFAC (CP) decomposition if there exist mode matrices $A \in \mathbb{R}^{N\times R}, B\in\mathbb{R}^{J\times R}, C\in\mathbb{R}^{T\times R}$ such that
\begin{equation}
    \label{eq;2CPDecomposition}
    \Phi = \sum_{r=1}^RA_{:,r} \circ B_{:,r} \circ C_{:,r}, \quad \Phi_{ijt} = \sum_{r=1}^RA_{ir}B_{jr}C_{tr},
\end{equation}
where $x\circ y$ denotes the outer product of $x$ with $y$. The rank of $\Phi$ is defined as the smallest $R$ such that \eqref{eq;2CPDecomposition} holds, generalising the rank factorisation for matrices. In practice, we will assume \eqref{eq;2CPDecomposition} only holds approximately. Tensors and tensor decompositions are increasingly used in the modelling of complex data and latent structures. For recent works see \citet{guhaniyogi2017bayesian, roy2025bayesian} and a more comprehensive review can be found in \citet{shi2023bayesian}.

\subsection{Tensor decomposed time-varying factor loadings}
\label{sec;2.2TFA}
The time-varying factor loadings model is given by
\begin{gather}
    \label{eq;2TensorFactorModel}
    y_t = (\Lambda_0 + \Phi_{:,:,t})\eta_t + X_t\beta + \epsilon_t, \\
    \nonumber
    \eta_t \sim \text{Normal}(0,I_J), \quad \epsilon_t \sim \text{Normal}(0,\Sigma).
\end{gather}
This is a modification of \eqref{eq;1TensorFactorModel_simple} where we have re-written $\Lambda_{:,:,t} = \Lambda_0 + \Phi_{:,:,t}$ in terms of baseline factor loadings $\Lambda_0 \in \mathbb{R}^{N\times J}$ and $\Phi \in \mathbb{R}^{N\times J\times T}$, the tensor of deviations from this baseline. Further, we have included (potentially time-varying) covariates given by $X_t \in \mathbb{R}^{N\times p}$, with corresponding time-invariant coefficients $\beta \in \mathbb{R}^p$. The remaining terms are as defined in Section~\ref{sec;1Introduction}. The time-varying covariance is then given by the third-order tensor $\Omega \in \mathbb{R}^{N\times N\times T}$ such that 
\begin{equation*}
    \Omega_{t} = (\Lambda_0 + \Phi_{t})(\Lambda_0 + \Phi_{t})^\top + \Sigma,
\end{equation*}
where we have adopted the convention $\Omega_t = \Omega_{:,:,t},\Lambda_{t}=\Lambda_{:,:,t},\Phi_{t}=\Phi_{:,:,t}$. 
We assume that $\Phi$ admits a rank-$R$ CP decomposition, i.e.\ \eqref{eq;2CPDecomposition}, with unit, factor and temporal mode matrices, $A, B,C$ respectively, as defined in the previous section. Further, we model the columns of the temporal mode matrix $C$, using cubic B-splines, $C = DE$, over a uniform grid of knots, where $D$ is a $T\times K$ matrix containing the evaluations of $K$ B-spline basis functions at $t/T$ for $t = 1,\dots,T$, and $E \in \mathbb{R}^{K\times R}$ is the corresponding matrix of spline coefficients.

The temporal variation of $\Lambda$ around $\Lambda_0$ is given by the temporal fibres of $\Phi$
\begin{equation}
\label{eq;2TemporalVariation}
    \Phi_{i,j,:} = \left(\sum_{r=1}^RA_{ir}B_{jr}\sum_{k=1}^KD_{tk}E_{kr}\right)_{t=1,\dots,T}.
\end{equation}
As such the temporal variation in each element of the factor loadings matrix is governed by a linear combination of a small number of time-varying terms $C_{tr} = \sum_{k=1}^KD_{tk}E_{kr}$. These terms are shared between all elements of the factor loadings matrix, with entry specific weights dictating the sign and magnitude of each of these terms given by products $A_{ir}B_{jr}$. Variation in the factor loadings can therefore be seen as a mixture of B-splines with unit and factor specific weights that admit a low-rank structure.

There are several advantages to this specification: \textit{i)} We retain a low-dimensional and parsimonious representation of the time-varying covariance matrix through the specification of $N(J + 1) + R(N+J+K)$ parameters. In comparison, directly modelling $\Lambda$ would require $NJT$ parameters. \textit{ii)} The original latent factor model \eqref{eq;1StandardFactorModel} is completely nested within \eqref{eq;2TensorFactorModel} when all entries of $\Phi$ are 0. In contrast, if $\Lambda$ is approximated directly with a CP decomposition, then setting each $C_{tr} = 1$ results in the approximation $\Lambda_t = AB^\top$, potentially losing resolution in the resulting covariance matrix when compared with the simpler model for $R < J$. \textit{iii)} The CP decomposition \eqref{eq;2CPDecomposition} naturally encourages sparsity due to the triple product terms. As such entries in $\Phi$ will only be non-negligible if for some $r \in \{1,\dots,R\}$ all of $A_{ir}, B_{jr}, C_{tr}$ are non-negligible. 

\subsubsection{Alternative time-varying specifications}

The tensor decomposed time-varying loadings model naturally admits several alternative dynamic factor and counterfactual imputation models as special cases. Factor stochastic volatility models \citep{chib2006analysis,kastner2017efficient} evolve the log-variances of $\eta_t$ according to an autoregressive process. The factor loadings in these models are time-varying and can be written as $\Lambda_t = \tilde\Lambda_0G_t$, for diagonal $G_t \in \mathbb{R}^{J\times J}$. This can be re-written as \eqref{eq;2TensorFactorModel} taking $J=R$ and
\begin{equation*}
    \Lambda_0 = 0, \; A = \tilde\Lambda_0, \;B = I_J, \; C_{t,:} = \operatorname{diag}(G_t)^\top.
\end{equation*}
Note this includes extensions such as when these dynamics evolve according to Markov switching regimes \citep{lopes2007factor}. More generally, any time-varying factor loadings model can be represented as \eqref{eq;2TensorFactorModel} with $R \leq \min\{NJ, NT, JT\}$ \citep{kolda2009tensor}, including evolving the elements of $\Lambda_t$ according to a random walk \citep{lopes2007factor}, however the required rank will likely be large in this case.

Factor models are closely related to the synthetic controls method for counterfactual imputation \citep{abadie2010synthetic, kim2020bayesian}. Here counterfactuals for a single treated unit are inferred as $y_{it} = w^\top y_{-it}$, for $w\in \mathbb{R}^{N-1}$ typically taken to be sparse. These models are predicated on the assumption that the data are generated according to \eqref{eq;1StandardFactorModel}. The time-varying loadings model results in an implied, time-varying synthetic control weight given by
\begin{equation*}
    w_t = \Sigma_{-i}^{-1}\Lambda_{-i,:,t}(I_J + \Lambda_{-i,:,t}^\top\Sigma_{-i}^{-1}\Lambda_{-i,:,t})^{-1}\Lambda_{i,:,t}^\top.
\end{equation*}
Recently synthetic control models with time-varying weights evolving according to random walk or autoregressive processes have been introduced \citep{brodersen2015inferring,klinenberg2023synthetic}. Assuming units who never receive treatment evolve according to \eqref{eq;1StandardFactorModel}, the implied loadings are therefore $\Lambda_t = \Lambda_0 + \Phi_t$, where $\Phi_t$ is non-zero only for the treated unit. Therefore these time-varying synthetic control models can be considered within the time-varying factor loadings model by taking $\Lambda_{0,i,:} = 0$, $A_{ir} = 1$ if and only if $i$ is a treated unit, and 0 otherwise, and setting $BC^\top = \Lambda_{0,-i}^\top W$, where $W$ is the matrix of time-varying weights.

\subsubsection{Identifiability}
\label{sec;2Identifiability}
Standard factor models are not identifiable without additional constraints, as the likelihood is invariant to right multiplying $\Lambda_0$ by an orthogonal matrix $O\in\mathbb{R}^{J\times J}$ and left multiplying $\eta_t$ by its inverse, for example allowing for permutations and sign changes. This rotational invariance occurs in the time-varying loadings model when $B^\top$ is also right-multiplied by $O$. Solutions in the standard factor setting typically involve placing constraints on the entries of $\Lambda_0$ aiding interpretability at the cost of additional computational burden \citep{geweke1996measuring,lopes2004bayesian, fruhwirth2025sparse}.

The CP decomposition introduces additional identifiability considerations \citep[Section~3.2]{kolda2009tensor}. For a given $r$, $A_{:,r}\circ B_{:,r} \circ C_{:,r}$ is invariant to the rescaling of the $r^{th}$ column of the corresponding mode matrices by constants $z_a,z_b,z_c$ such that $z_az_bz_c=1$. Further, $\Phi$ is invariant when applying the same column permutation to each mode matrix. In particular, invariance to permutation both in terms of the factors and tensor rank means that the factor mode matrix, $B$, can undergo both column and row permutation. Given our focus on estimating $\Omega$, and computing the unobserved counterfactuals that depend on $\Lambda_{t}\eta_t$, we do not place identifiability constraints on $\Lambda_0, A, B$. We discuss additive identifiability between $\Lambda_0$ and $\Phi$ in Section~\ref{sec;2.3.1Splines} and the implications of non-identifiability for posterior computation in Section~\ref{sec;5Computation}.

\subsection{The prior distribution}
\label{sec;2.3Priors}
Complete specification of the model in the Bayesian paradigm requires the specification of a prior for $(\Lambda_0, A, B,E, \Sigma, \beta)$. For the covariate coefficients, $\beta$, we specify a weakly-informative $\beta \sim \text{Normal}(0,10I_p)$ prior. For the idiosyncratic variances, $\sigma_i^2$, we follow \citet{fruhwirth2025sparse} and specify independent inverse-Gamma prior distributions 
\begin{gather}
    \label{eq;varianceprior}
    \sigma_i^2 \sim \text{inverse-Gamma}(2.5, 1.5/(\hat{\Omega}_0^{-1})_{ii}), \\
    \nonumber
    \hat{\Omega}_0^{-1} = (3 + T/2)\left(3I_N + \left(\sum_{t=1}^Ty_t y_t^\top\right)/2\right)^{-1}.
\end{gather}
 This uses the empirical covariance of $y_t$ to prevent modes at 0 in the marginal posteriors for $\sigma_i^2$ that occur when the noise is absorbed by $\Lambda_{i,:,t}^\top\eta_t$. This would otherwise hinder posterior computation and model interpretability \citep{fruhwirth2025sparse}. 

 \subsubsection{Prior distribution for the splines}
\label{sec;2.3.1Splines}
For the spline coefficients we specify a Normal random walk prior, with $V_r = \sigma_{e,r}^{-2}Q + F$ and
\begin{equation}
    \label{eq;SplinePrior}
    E_{:,r} \sim \text{Normal}(0,V_r^{-1}), \quad \sigma^{-2}_{e,r} \sim \text{inverse-Gamma}(a_e,b_e),
\end{equation}
for $r=1,\dots,R$. Here $Q$ is the precision matrix corresponding to a 2\textsuperscript{nd} order random walk and $F$ is an offset required to ensure the prior is proper. The prior for $\sigma^2_{e,r}$ determines the strength of the penalisation between spline coefficients, with specification of separate terms for each $r$ allowing for different levels of expressivity between decomposition ranks. In all the examples in this paper we use the hyperparameter values $a_e = 10, b_e = 1/10$. This encodes a preference for less expressive changes in $C_{,r}$ through smaller values of $\sigma^2_{e,r}$, while not over-penalising larger values of $\sigma^2_{e,r}$ when informed by the data. More generally, penalisation for each rank could be completely pooled as $\sigma^2_{e,r} = \sigma_{e}^2$, or a hierarchical prior for $\sigma^2_{e,r}$ that shares information on the strength of penalisation between ranks could be specified. We expect the former would limit the flexibility of the underlying model, while the latter would increase the computational burden with limited benefit to overall model performance.

Non-identifiability arises in the model through the additive decomposition $\Lambda_{t} = \Lambda_0 + \Phi_{t}$, where the likelihood is invariant to transformations of the form 
\begin{equation*}
    \Lambda_0 \mapsto \Lambda_0 + A\operatorname{diag}(c)B^\top, \quad E \mapsto E  - 1_Kc^\top, \; c\in\mathbb{R}^R,
\end{equation*}
as B-splines form a partition of unity. We prevent this undesirable behaviour using constraints, considering both sum-to-zero constraints on the spline coefficients and on the columns of $C$
\begin{gather}
    \label{eq;2SplineIdent1}
    \sum_{k=1}^KE_{kr} = 0, \quad r = 1,\dots,R, \\
    \label{eq;2SplineIdent2}
    \sum_{t=1}^TC_{tr} = 0, \quad r = 1,\dots,R.
\end{gather}
These conditions induce the following properties in the model:
\begin{lemma}
    \label{lemma;SplineIdentifiability}
    For the model specified in \eqref{eq;2TensorFactorModel} with $\Phi$ admitting a rank-$R$ CP decomposition, the following hold
    \begin{enumerate}
        \item The time-varying factor loadings can be viewed as a spline with matrix valued coefficients, 
        \begin{equation*}
            \Lambda_{t} = \sum_{k=1}^KD_{tk}(\Lambda_0 + A\operatorname{diag}(E_{k,:})B^\top),
        \end{equation*}
        Further, given conditions \eqref{eq;2SplineIdent1} and \eqref{eq;2SplineIdent2} respectively,
        \begin{equation*}
            \Lambda_0 = \frac{1}{K}\sum_{k=1}^K(\Lambda_0 + A\operatorname{diag}(E_{k,:})B^\top), \quad \Lambda_0 = \frac{1}{T}\sum_{t=1}^T\Lambda_t.
        \end{equation*}
        \item If $D$ has full column rank and alternative parameters $(\Lambda_0',A',B',E')$ are such that either \eqref{eq;2SplineIdent1} or \eqref{eq;2SplineIdent2} also holds, then $\Lambda_{t} = \Lambda_{t}'$ for all $t$ implies that $\Lambda_0 = \Lambda_0'$ and $\Phi = \Phi'$.
    \end{enumerate}
\end{lemma}
\begin{proof}
    1.\ Follows directly from the definition of $\Lambda_{t}$ and \eqref{eq;2SplineIdent1}, and B-splines being a partition of unity. The conditions in 2.\ imply that $(\Lambda_0 + A\operatorname{diag}(E_{k,:})B^\top)$ and $(\Lambda_0' + A'\operatorname{diag}(E'_{k,:})B'^\top)$ are equal for all $k$. Equality of the baseline loadings then follows from 1.\ and therefore $\Phi=\Phi'$.
\end{proof}

This guarantees identifiability of $\Lambda_0$ and $\Phi$ given $\Lambda$. It does not, however, guarantee identifiability of $\Lambda_t$ given the data. The second part of Lemma \ref{lemma;SplineIdentifiability} does not imply equality in $A, B$ or $C$ as they are still subject to the rotational, permutation and scaling ambiguity highlighted previously. Note additionally that the interpretation of $\Lambda_0$ as the time-averaged factor loadings only holds under \eqref{eq;2SplineIdent2}. Further,
\begin{equation*}
            \frac{1}{T}\sum_{t=1}^T\Omega_t = \Lambda_0\Lambda_0^\top + \frac{1}{T}\sum_{t=1}^T\Phi_t\Phi_t^\top + \frac{1}{T}\sum_{t=1}^T(\Lambda_0\Phi_t^\top + \Phi_t\Lambda_0^\top) + \Sigma.
        \end{equation*}
Therefore $\Lambda_0\Lambda_0^\top + \Sigma$ cannot be interpreted as the time-averaged covariance matrix under either \eqref{eq;2SplineIdent1} or \eqref{eq;2SplineIdent2}, however, note that the third term vanishes under \eqref{eq;2SplineIdent2}. All the results in Section~\ref{sec;6CovEst} and Section~\ref{sec;7CF} use \eqref{eq;2SplineIdent2}. We remark that this condition often results in more stable posterior computation, although the difference between posteriors under each constraint is typically small.

Throughout we assume that $\eta_t$ and $\eta_s$ are independent for all $t \neq s$ and as such there is no temporal dependence between observations after conditioning on $(\Lambda,\Sigma,\beta)$. The temporal dependence between factor loadings matrices is given by 
\begin{equation*}
    \operatorname{cov}(\Lambda_{ijt},\Lambda_{i'j's}) = \sum_{r=1}^RA_{ir}A_{i'r}B_{jr}B_{j'r}(D_{t,:}\tilde{V}_r^{-1}D_{s,:}^\top),
\end{equation*}
where the covariance is implicitly dependent on $A, B, \sigma^2_{e,r}$, and
\begin{equation*}
	\tilde{V}_r = 
    V_r - V_rD^\top1_T(1_T^\top DV_rD^\top1_T)^{-1}1_T^\top DV_r,
\end{equation*}
is the second order random walk precision matrix accounting for \eqref{eq;2SplineIdent2}. As such dependence between $\Lambda_{ijt}$ and $\Lambda_{i'j's}$ is determined by the strength of the random walk prior and the tensor ranks that are loaded on by $(i,i')$ and $(j,j')$. In particular, as the covariance is determined by the individual elements of the mode matrices it exhibits a natural symmetry, i.e.\
\begin{equation*}
    \operatorname{cov}(\Lambda_{ijt},\Lambda_{i'j's}) = \operatorname{cov}(\Lambda_{i'jt},\Lambda_{ij's}) = \operatorname{cov}(\Lambda_{ij't},\Lambda_{i'js}) = \operatorname{cov}(\Lambda_{ijs},\Lambda_{i'j't}).
\end{equation*}

\subsubsection{Determining the number of factors and the tensor rank}
\label{sec;2.3.2FactorsRank}

Standard factor models require specification of the number of factors. Too few and the model will not be expressive enough to accurately approximate the true covariance, too many, and the model may not be sufficiently parsimonious. Similar considerations hold for the time-varying factor loadings model, with the additional consideration that the tensor rank, $R$, also requires specification. A standard approach to this problem is to begin with an over-fitted factor model, such that the specified number of factors is larger than the true number of factors. A shrinkage prior is then placed on the columns of $\Lambda_0$, ensuring that only a few factors are loaded on, and the resulting number of effective factors is close to the true number of factors \citep{bhattacharya2011sparse, pati2014posterior,legramanti2020bayesian}. We take a similar approach, fitting a model with $\tilde J > J$ factors and $\tilde R > R$ tensor rank, and then applying a global-local shrinkage prior to simultaneously infer the number of factors and the tensor rank from the data.

We use the following specification for a generic global-local type shrinkage prior, with local and global variance parameters $\psi$ and $\delta$ respectively,
\begin{equation}
    \label{eq;2GLPrior}
    \Lambda_{0,ij} \sim \text{Normal}(0,\psi^{\Lambda_0}_{ij}\delta_j^{(J)}), \quad  A_{ir} \sim \text{Normal}(0,\psi^A_{ir}\delta_r^{(R)}), \quad B_{jr}\sim \text{Normal}(0,\psi^B_{jr}\delta_j^{(J)}).
\end{equation}
This specification includes the multiplicative Gamma process shrinkage prior \citep{bhattacharya2011sparse}, the Dirichlet-Laplace prior \citep{bhattacharya2015dirichlet}, the normal-Gamma prior \citep{ghosh2009default} and the cumulative shrinkage process prior \citep{legramanti2020bayesian}. For simplicity we assume the same class of shrinkage prior for $\Lambda_0, A, B$ with potentially differing parameters, although there is no reason \textit{a priori} that different classes of shrinkage prior could not be used for each parameter. For the remainder of the paper we will often abuse notation and differentiate the shrinkage parameters by the subscripts only, e.g.\ $\psi_{ij} := \psi^{\Lambda_0}_{ij} , \delta_j := \delta_j^{(J)}$, and denote both the over-fitted and true number of factors by $J$ and similarly the over-fitted and true tensor rank by $R$. Before considering specific examples of such priors we consider the properties of this general formulation.
\begin{lemma}
    \label{lemma;2ShrinkagePriorProperties}
    For the model defined in \eqref{eq;2TensorFactorModel}, with $\mathbb{E}[\sigma_i^2] < \infty$ and conditional on the prior for the baseline loadings and tensor mode matrices in \eqref{eq;2GLPrior}, the following properties hold 
    \begin{enumerate}
        \item The marginal prior means are given by
        \begin{equation*}
            \mathbb{E}[\Phi_{ijt}] = 0, \quad \mathbb{E}[\Lambda_{ijt}] = 0, \quad \mathbb{E}[\Omega_{ii't}] = 0,
        \end{equation*}
        for $i\neq i'$ and $t=1,\dots, T$ and
        \begin{equation*}
            \mathbb E[\Omega_{iit}]=\sum_{j=1}^J\mathbb{E}[\Lambda_{ijt}^2]+\mathbb{E}[\sigma_i^2]>0.
        \end{equation*}
        \item The variances of the factor loadings and the tensor deviations from the baseline loadings conditional on the global shrinkage parameters are
        \begin{align*}
            \mathbb{E}[\Phi_{ijt}^2\mid \delta_j,\delta^{(R)}] &= \sum_{r=1}^R\mathbb{E}[A_{ir}^2\mid\delta_r]\mathbb{E}[B_{jr}^2\mid\delta_j]\operatorname{var}(C_{tr}), \\
            &= \delta_j\sum_{r=1}^R\delta_r\mathbb{E}[\psi_{ir}]\mathbb{E}[\psi_{jr}]\operatorname{var}(C_{tr}), \\
            \mathbb{E}[\Lambda_{ijt}^2\mid \delta_j,\delta^{(R)}] &= \delta_j\left(\mathbb{E}[\psi_{ij}] + \sum_{r=1}^R\delta_r\mathbb{E}[\psi_{ir}]\mathbb{E}[\psi_{jr}]\operatorname{var}(C_{tr})\right).
        \end{align*}
        \item If $\Lambda_0,A, B, C$ have finite second moments then $\mathbb{E}[\Lambda_{ijt}^2] < \infty$. If additionally $B,C$ have finite fourth moments then $\mathbb{E}[\Omega_{ilt}^2] < \infty$ for $i\neq l$, and if $\Lambda_0,A,B,C, \sigma_i,$ each have finite fourth moments then $\mathbb{E}[\Lambda_{ijt}^4] < \infty$ and $\mathbb{E}[\Omega_{iit}^2] < \infty$.
    \end{enumerate}
\end{lemma}

\begin{proof}
    1.\ and 2.\ follow from \eqref{eq;2GLPrior} and the tower property. 3.\ The additional fourth moments conditions for $B,C$ are to ensure the terms $B_{jr}B_{jr'}C_{tr}C_{tr'}$ that arise in $\Omega_{ilt}^2$ are finite. The results then follow from \textit{a priori} independence of the elements of $A,B,C$ and Minkowski's inequality.
\end{proof} 
The above second and fourth moment conditions for $C$ are met for $a_e > 2$ and $b_e >0$. Further, the results on the diagonal entries of $\Omega_t$ require $\mathbb{E}[\sigma_i^4] < \infty$. This condition is met by \eqref{eq;varianceprior}. Note that the requirement of finite fourth moments of the mode matrices, $B,C$, to ensure the off-diagonal elements of $\Omega_t$ have finite second moments is stronger than typically required by standard factor models, that only require finite second moments of the loadings \citep{bhattacharya2011sparse}. 

In the following we focus on the tail properties of the implied prior for $\Lambda_t$, given the prior for $\Lambda_0, A, B$. 

\begin{lemma}
    \label{lemma;PriorTailProperties}
    Suppose that for each $r$ the elements of $A, B, C, \Lambda_0$ are \textit{a priori} mutually independent. Then the following properties hold
    \begin{enumerate}
        \item If $A_{ir}$, $B_{jr}$, $C_{tr}$ have sub-Weibull tails under $\Pi$ with exponents $\alpha_A, \alpha_B, \alpha_C$, i.e.\
        \begin{equation*}
            \Pi(|A_{ir}| > x) \leq c_1\exp\{-c_2x^{\alpha_A}\}, \quad x \to \infty
        \end{equation*}
        for $c_1,c_2 > 0$ \citep{vladimirova2020sub} then $\Phi_{ijt}$ has sub-Weibull tails with tail exponent $\alpha_{\Phi} = (\alpha_A^{-1} + \alpha_B^{-1} + \alpha_C^{-1})^{-1}$. Further if $\Lambda_{0,ij}$ also has sub-Weibull tails with exponent $\alpha_{\Lambda_0}$ then $\Lambda_{ijt}$ has sub-Weibull tails with exponent $\alpha_{\Lambda} = \min\{\alpha_{\Lambda_0},\alpha_\Phi\}$.
        \item If, conditional on the global shrinkage parameters, $A_{ir}$, $B_{jr}$, $C_{tr}$ have polynomial tails under $\Pi$ with tail indices $\alpha_A, \alpha_B, \alpha_C$, i.e.\
        \begin{equation*}
            \Pi(|A_{ir}| > x) = L_{A}(x)x^{-\alpha_A}, \quad x \to \infty
        \end{equation*}
        for slowly varying $L_A(x)$, then $\Phi_{ijt}$ has polynomial tails with tail index $\alpha_{\Phi} = \min\{\alpha_A,\alpha_B,\alpha_C\}$. Further if $\Lambda_0$ has polynomial tails with tail index $\alpha_{\Lambda_0}$, then $\Lambda_{ijt}$ has polynomial tails with tail index $\alpha_{\Lambda} = \min\{\alpha_{\Lambda_0},\alpha_\Phi\}$.
    \end{enumerate}
\end{lemma}
\begin{proof}
    1.\ follows directly from \citet[Proposition 2.3]{vladimirova2020sub}. 2.\ follows from the product or sum of two independent random variables with polynomial tails inheriting the smaller tail index of the two \citep[e.g.,][]{jessen2006regularly}. Conditioning on the global shrinkage parameters is required for independence.
\end{proof}

\begin{example}
    \label{example;MGPS}
    The multiplicative Gamma process shrinkage prior for factor loadings \citep{bhattacharya2011sparse} is given by 
    \begin{gather*}
        \Lambda_{0,ij} \sim \text{Normal}(0,\psi_{ij}\delta_j), \quad \psi_{ij}^{-1} \sim \text{Gamma}(\nu_{\Lambda_0}/2,\nu_{\Lambda_0}/2), \\
        \delta_j^{-1} = \prod_{l=1}^j\upsilon_l, \quad \upsilon_1 \sim \text{Gamma}(a_{\Lambda_0,1},1), \quad \upsilon_l \sim \text{Gamma}(a_{\Lambda_0,2},1), \; l = 2,\dots.
    \end{gather*}
    This naturally extends to the time-varying loadings model with the prior for $A$ defined similarly except for hyperparameters $\nu_{A}, a_{A,1}, a_{A,2}$ and the prior for $B$
    \begin{equation*}
        B_{jr} \sim \text{Normal}(0,\psi_{jr}\delta_j), \quad \psi_{jr}^{-1} \sim \text{Gamma}(\nu_{B}/2,\nu_{B}/2),
    \end{equation*}
    and $\delta_j$ defined as above. Note that for this prior to have finite fourth moments we require $\nu_{B} > 4$. 

    The conditional priors after marginalising out the local shrinkage parameters and conditional on the global shrinkage parameters are then given by t-distributions
    \begin{equation*}
        \Lambda_{0,ij} \sim t_{\nu_{\Lambda_0}}(0,\delta_j), \quad A_{ir} \sim t_{\nu_{A}}(0,\delta_r), \quad B_{jr} \sim t_{\nu_{B}}(0,\delta_j).
    \end{equation*}
    The marginal priors for $\Phi$ and $\Lambda$ therefore inherit polynomial tails with tail indices given by $\alpha_{\Phi} = \min\{\nu_{A},\nu_{B}, 2a_e\}$ and $\alpha_\Lambda = \min\{\alpha_{\Phi}, \nu_{\Lambda_0}\}$, where $2a_e$ is the tail index of the marginal prior for the elements of $C$.
\end{example}

\begin{example}
    \label{example;DL}
    The Dirichlet-Laplace prior is defined by
    \begin{equation*}
        \psi^{\Lambda_0}_{ij},\psi^{A}_{ir},\psi^{B}_{jr} \overset{iid}{\sim} \text{Exp}(1/2), \quad \sqrt{\delta_j} \sim \text{Gamma}(a_J,1/2), \quad \sqrt{\delta_r} \sim \text{Gamma}(a_R,1/2),
    \end{equation*}
    and has sub-Weibull tails with tail-exponent $\alpha = 1/2$ \citep[Proposition 3.1]{bhattacharya2015dirichlet}. If $C$ also has sub-Weibull tails, then the implied priors for $\Phi$ and $\Lambda$ have sub-Weibull tails with exponent $(4 + \alpha_C^{-1})^{-1}$. Note, if the prior for $C_{tr}$ has polynomial tails then the prior for $\Phi$ and $\Lambda$ inherits these tails.
\end{example}

\section{Large sample properties}
\label{sec;3LargeSampleProperties}

In this section we investigate the large sample properties of the time-varying factor loadings model by establishing the posterior contraction rate attained under mild assumptions as $T\to\infty$. Theorem \ref{thm;3ContractionReyni} states that given Assumptions \ref{asmp;1modes}--\ref{asmp;4knots} the posterior achieves a contraction rate of $\epsilon_T = T^{-\frac{\iota}{1+2\iota}}(\log T)^\kappa$ with respect to the average negative log affinity. Theorem \ref{thm;3ContractionHellinger} then states that under the same assumptions, this implies that the same contraction rate is achieved with respect to Hellinger distance. Finally Theorem \ref{thm;3ContractionFrobenius} shows that under slightly stronger assumptions the same contraction rate is achieved with respect to Frobenius distance. 

The theorems are a direct application of the theory developed by \citet{ghosal2017fundamentals}, in particular they show that the conditions of \citet[Theorem 8.23]{ghosal2017fundamentals} are met. The overall strategy of first showing contraction in average negative log affinity was established by \citet{ning2020bayesian}. See \citet{jeong2021unified,roy2025bayesian,roy2026bayesian} for similar applications of this approach.

Throughout we collate the parameters in the model as
\begin{equation*}
    \Theta = (\Lambda_0, A, B, E, \Sigma, \beta),
\end{equation*}
denoting the true parameters as $\Theta_*$ (and e.g.\ $A_*$), and the true time-varying covariance at time $t$ by $\Omega_{t,*}$. We further denote the density of the data generating distribution at time $t$ based on these parameters by $q_{t,\Theta}$ corresponding to $y_t \sim \text{Normal}(X_t\beta,\Omega_t)$, and the joint law over all $t$ as $Q_{\Theta}$ with density $q_\Theta$.
We denote the prior as $\Pi$ and the posterior given observations until time $T$ as $\Pi_T$. Further, the average negative log affinity and the average squared Hellinger distance are given by
\begin{equation}
    \label{eq;Reyni}
    d_{R,T}(Q_{\Theta},Q_{\Theta_*}) = -\frac{1}{T}\log\int\sqrt{q_{\Theta}
    q_{\Theta_*}},
\end{equation}
and 
\begin{equation}
    \label{eq;Hellinger}
    d_{H,T}^2(Q_\Theta,Q_{\Theta_*}) = \frac{1}{T}\sum_{t=1}^T\int\left(\sqrt{q_{t,\Theta}}-\sqrt{q_{t,\Theta_*}}\right)^2,
\end{equation}
respectively.

We make the following assumptions
\begin{assumption}[True data-generating mechanism, bounded modes, baseline loadings, and covariates]
    \label{asmp;1modes}
    The true data-generating mechanism is given by \eqref{eq;2TensorFactorModel}, $\Phi$ admits a rank-$R$ CP decomposition with mode matrices as defined in \eqref{eq;2CPDecomposition}, and $A_*, B_*, C_*, \Lambda_{0,*}$ are bounded i.e.\ 
    $\|A_*\|_\infty$, $\|B_*\|_\infty$, $\|C_*\|_\infty$, $\|\Lambda_{0,*}\|_\infty$, $\|\beta_*\|_\infty \leq \bar C$. Further, for the idiosyncratic variances $0<\underline\sigma^2\leq \sigma_{i,*}^2\leq \bar\sigma^2$ for $i=1,\dots,N$.
\end{assumption}
\begin{assumption}[Covariates]
    \label{asmp;2Covariates}
    The number of covariates $p$ is fixed as $T\to\infty$. Further $\|X_{t}\|_\infty \leq C_X$, for $t= 1,\dots,T$, and $\lambda_{\min}(T^{-1}\sum_{t=1}^TX_t^\top X_t) \geq c_X$.
\end{assumption}
\begin{assumption}[Smooth temporal fibres]
    \label{asmp;2smooth}
    Each $C_{t,r} = c_{r}(t/T)$ belongs to the H\"older class of regularity level $\iota >0$ on $[0, 1]$.
\end{assumption}
\begin{assumption}[Known number of factors and tensor rank]
    \label{asmp;3ranks}
    The number of units, $N$, is fixed, and the number of factors $J$ and the rank of $\Phi$, $R$, are both known and fixed as $T\to \infty$. 
\end{assumption}
\begin{assumption}[Slowly growing spline basis]
    \label{asmp;4knots}
    The size of the B-spline basis, $K$, depends on $T$ with $K\asymp T^{1/(1+2\iota)}$.
\end{assumption}

Assumptions \ref{asmp;1modes}, \ref{asmp;2smooth} \& \ref{asmp;4knots} are standard in functional analysis and asymptotic analysis of tensor factorisation based models \citep{pati2014posterior, ghosal2017fundamentals, guhaniyogi2017bayesian, roy2025bayesian}. In light of Assumption \ref{asmp;3ranks} we only consider Gaussian priors on $\Lambda_0, A, B$ with known variances rather than the shrinkage priors discussed in Section~\ref{sec;2.3.2FactorsRank}. Further, we consider a standard Gaussian prior for $E$ with fixed variances $\sigma_{e,r}^2$, assume a general order for the spline $m > \iota$, and assume a fixed inverse-Gamma prior for the elements of $\Sigma$, rather than the data dependent prior defined in Section~\ref{sec;2.3Priors}. Finally, note that Assumption \ref{asmp;2smooth} automatically implies that $\Phi_{i,j,:}$ and $\Lambda_{i,j,:}$ also belong to the same H\"older class.

\begin{theorem}
    \label{thm;3ContractionReyni}
    Given Assumptions \ref{asmp;1modes}--\ref{asmp;4knots}, let $\epsilon_T = T^{-\frac{\iota}{1+2\iota}}(\log T)^\kappa$ for a sufficiently large constant $\kappa > 0$. Then, for a sufficiently large constant $M > 0$,
    \begin{equation}
        \label{eq;3ContractionReyni} \mathbb{E}_{Q_{\Theta_*}}\left[\Pi_T(d_{R,T}(Q_\Theta,Q_{\Theta_*}) > M\epsilon_T^2)\right] \to 0, \quad T \to \infty.
    \end{equation}
\end{theorem}
\begin{proof}
    The proof is provided in Appendix~\ref{app;2Proofs} and follows the strategy outlined above.
\end{proof}

\begin{theorem}
    \label{thm;3ContractionHellinger}
    Given Assumptions \ref{asmp;1modes}--\ref{asmp;4knots}, let $\epsilon_T = T^{-\frac{\iota}{1+2\iota}}(\log T)^\kappa$ for a sufficiently large constant $\kappa > 0$. Then, for a sufficiently large constant $M > 0$,
    \begin{equation}
        \label{eq;3ContractionHellinger} \mathbb{E}_{Q_{\Theta_*}}\left[\Pi_T(d_{H,T}(Q_\Theta,Q_{\Theta_*}) > M\epsilon_T)\right] \to 0, \quad T \to \infty.
    \end{equation}
\end{theorem}
\begin{proof}
    We show that contraction in the R\'enyi divergence (Theorem \ref{thm;3ContractionReyni}) implies contraction in Hellinger distance. For each $t$, let
    \begin{equation*}
        \varrho_t(\Theta,\Theta_*) = \int \sqrt{q_{t,\Theta}q_{t,\Theta_*}}.
    \end{equation*}
    Since the observations are independent across $t$,
    \begin{equation*}
        d_{R,T}(Q_\Theta,Q_{\Theta_*})
        = -\frac{1}{T}\log\int\sqrt{q_\Theta q_{\Theta_*}}
        = -\frac{1}{T}\sum_{t=1}^T\log \varrho_t(\Theta,\Theta_*).
    \end{equation*}
    Using $1-x\leq -\log x$ for $x\in(0,1]$ and the definition \eqref{eq;Hellinger} gives
    \begin{equation*}
        d_{H,T}^2(Q_\Theta,Q_{\Theta_*})
        \leq -\frac{2}{T}\sum_{t=1}^T\log \varrho_t(\Theta,\Theta_*)
        = 2d_{R,T}(Q_\Theta,Q_{\Theta_*}).
    \end{equation*}
    Then for every $M>0$,
    \begin{equation*}
        \left\{\Theta:d_{H,T}(Q_\Theta,Q_{\Theta_*})>M\epsilon_T\right\}
        \subseteq
        \left\{\Theta:d_{R,T}(Q_\Theta,Q_{\Theta_*})>M^2\epsilon_T^2/2\right\},
    \end{equation*}
    establishing the required contraction rate.
\end{proof}

With the following additional assumption we can show that the same contraction rate is achieved with respect to Frobenius norm.
\begin{assumption}[Extra assumption for Frobenius convergence]
    \label{asmp;5Frob}
    Assume that the priors for $\Lambda_0, A, B, E, \Sigma$ are defined on domains truncated to compact intervals that are sufficiently large to contain the true values in the interior.
\end{assumption}

This truncation is a standard requirement for showing convergence in R\'enyi divergence implies convergence in Frobenius norm. We can now state the following theorem for contraction in Frobenius norm. We provide a sketch of the proof with a full proof provided in Appendix~\ref{app;2Proofs}.

\begin{theorem}
    \label{thm;3ContractionFrobenius}
    Given Assumptions \ref{asmp;1modes}--\ref{asmp;5Frob}, let $\epsilon_T = T^{-\frac{\iota}{1+2\iota}}(\log T)^\kappa$ for a sufficiently large constant $\kappa > 0$. Then, for a sufficiently large constant $M > 0$,
    \begin{equation}
        \label{eq;3ContractionFrobenius} \mathbb{E}_{Q_{\Theta_*}}\left[\Pi_T(T^{-1}\sum_{t=1}^T\|\Omega_t - \Omega_{t,*}\|_F + \|\beta-\beta_*\|_2 > M \epsilon_T)\right] \to 0, \quad T\to\infty.
    \end{equation}
\end{theorem}
\begin{proof}[Sketch proof]
    To show that posterior contraction holds in Frobenius distance we need to show that 
    \begin{equation}
        \label{eq;FrobeniusRenyiInequality}
        T^{-1}\sum_{t=1}^T\|\Omega_t-\Omega_{t,*}\|_F^2 + \|\beta-\beta_*\|_2 \leq Cd_{R,T}(Q_{\Theta},Q_{\Theta_*}),
    \end{equation}
    for $C>0$ independent of $T$. After applying Cauchy-Schwarz the required result is then implied by Theorem \ref{thm;3ContractionReyni}. In Appendix~\ref{app;2Proofs} we show that 
    \begin{equation*}
        (T^{-1}\sum_{t=1}^T\|\Omega_{t}-\Omega_{t,*}\|_F)^2 \leq C_1T^{-1}\sum_{t=1}^T\|R_t\|_{F}^2 \leq C_2d_{R,T},
    \end{equation*}
    for known constants $C_1,C_2$ and $R_t = \Omega_{t,*}^{-1/2}(\Omega_{t}-\Omega_{t,*})\Omega_{t,*}^{-1/2}$ if the eigenvalues of $R_t$ are bounded as $T\to \infty$. This follows directly from Assumption \ref{asmp;5Frob}. We further show a similar bound holds for $\beta$.
\end{proof}

Assumption \ref{asmp;5Frob} is a convenient assumption to show contraction in Frobenius norm. We expect it to be possible to show contraction in Frobenius norm under alternative assumptions, for example a stronger version of Assumption \ref{asmp;2smooth} with $\iota > 1/2$ and following \citet[Theorem 12]{jeong2021unified}.
 
\section{Fixed factor loadings under misspecification}
\label{sec;4OtherApproaches}

\begin{figure}
    \centering
    \includegraphics[width=\linewidth]{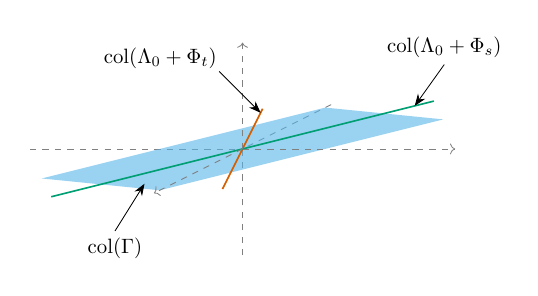}
    \caption{Visualisation of the Grassmannian of $J$-dimensional subspaces of $\operatorname{col}(\Gamma)$. For the standard factor model $\Lambda_0\eta_t \in \operatorname{col}(\Gamma)$ (blue plane). The time-varying model assumes the time-varying mean at time $t$ concentrates around $\operatorname{col}(\Lambda_0 + \Phi_t)$ (red line).}
    \label{fig:Grassmann}
\end{figure}

Here we examine the performance of the fixed loadings model when the true loadings are time-varying. The fixed loadings model is trivially nested within the time-varying loadings model when the number of factors is the same. Notably, however, when the number of factors is overspecified, the $J$ factor time-varying loadings model with $R$ tensor rank can be represented as a $J+R$ factor fixed loadings model by re-writing the latent factor component of \eqref{eq;2TensorFactorModel} as
\begin{gather}
    \label{eq;3Equivalence}
    (\Lambda_0 + A\operatorname{diag}(C_{t,:})B^\top)\eta_t = \Gamma M_t\eta_t =  \Gamma\begin{bmatrix}
        \eta_t \\
        \operatorname{diag}(C_{t,:})B^\top\eta_t
    \end{bmatrix}, \\ 
    \nonumber
    \Gamma = [\Lambda_0 \;A], \quad M_t = 
    \begin{bmatrix}
        I_J \\
        \operatorname{diag}(C_{t,:})B^\top
    \end{bmatrix}.
\end{gather}
This representation highlights that across all time points the time-varying factor model assumes that the observations are concentrated near the $J+R$ dimensional column space of $\Gamma$, denoted $\operatorname{col}(\Gamma)$. At any given $t$, however, the data concentrate around a $J$ dimensional subspace of $\operatorname{col}(\Gamma)$. Geometrically, therefore, we can view $M_t$ as defining curves on the Grassmann manifold corresponding to the $J$ dimensional subspaces of $\operatorname{col}(\Gamma)$. In contrast the $J+R$ factor model assumes the data concentrate around a $J+R$ dimensional subspace of $\mathbb{R}^N$. This is visualised in Figure~\ref{fig:Grassmann}.
An alternative perspective is viewing \eqref{eq;2TensorFactorModel} as a standard factor model with factors, $\tilde\eta_t \in \mathbb{R}^{J+R}$ such that
\begin{equation*}
    \tilde\eta_t \sim \text{Normal}(0,V_t), \quad V_t = M_tM_t^\top = \begin{bmatrix}
        I_J & B\operatorname{diag}(C_{t,:}) \\
        \operatorname{diag}(C_{t,:})B^\top & \operatorname{diag}(C_{t,:})B^\top B\operatorname{diag}(C_{t,:})
    \end{bmatrix},
\end{equation*}
where $V_t$ has rank at most $J$. The above algebraic equivalence highlights that for counterfactual imputation misspecification is not sufficient to guarantee clearly superior performance under the time-varying loadings model. This can be seen as an extension to existing results in the econometrics literature \citep[e.g.][]{chen2014detecting} that show that structural breaks in factor loadings are equivalent to models with a larger number of factors. In the following proposition we quantify the differences in the posterior predictive distributions for a single missing observation $y_{it}$ conditional on known $(\Lambda_0, A, B,C,\Sigma)$, i.e.\ integrating only over posterior uncertainty in $\eta_t$. The corresponding predictive distributions, $q_{-i,t},q_{-i,0}$ for the time-varying and fixed loadings models, with shared idiosyncratic variance, $\sigma^2$, are therefore
\begin{gather*}
    q_{-i,t}(y_{it}\mid y_{-it}) \sim \text{Normal}(\mu_t, s_t^2), \quad q_{-i,0}(y_{it}\mid y_{-it}) \sim \text{Normal}(\mu_0, s_0^2), \\
    \mu_t = \Lambda_{i,:,t}^\top(\sigma^2I_J + \Lambda_{-i,:,t}^\top\Lambda_{-i,:,t})^{-1}\Lambda_{-i,:,t}^\top y_{-it}, \\
    s_t^2 = \sigma^2(1 + \Lambda_{i,:,t}^\top(\sigma^2I_J + \Lambda_{-i,:,t}^\top\Lambda_{-i,:,t})^{-1}\Lambda_{i,:,t}),
\end{gather*}
with $\mu_0,s_0$ defined similarly replacing $\Lambda_t$ by $\Gamma$. Define 
\begin{gather*}
    c_t = 1 + \Lambda_{i,:,t}^\top(\Lambda_{-i,:,t}^\top\Lambda_{-i,:,t})^{-1}\Lambda_{i,:,t} = 1 + \max_{\eta\in \operatorname{col}(M_t), \eta \neq 0}\frac{(\Gamma_{i}^\top \eta)^2}{\|\Gamma_{-i} \eta\|^2_2}, \\ c_0 = 1 + \Gamma_i^\top(\Gamma_{-i}^\top\Gamma_{-i})^{-1}\Gamma_i = 1 + \max_{\eta\in\mathbb{R}^{J+R}, \eta \neq 0}\frac{(\Gamma_{i}^\top \eta)^2}{\|\Gamma_{-i} \eta\|^2_2}.
\end{gather*}
These are the factors associated with the predictive variance of a new observation in linear regression. In particular, these factors are larger when the loadings correspond to the weakest directions of $\Gamma_{-i}$. In the following also define $P_t$ as the orthogonal projection onto $\operatorname{col}(\Lambda_{-i,:,t})$. Note further as $\operatorname{col}(\Lambda_t) \subseteq \operatorname{col}(\Gamma)$, we have $c_t\leq c_0$.

\begin{proposition}
    \label{prop;PredictiveBounds}
    Assume that the parameters $\Lambda_0, A, B, C, \Sigma$ are fixed and known, that $\Sigma = \sigma^2I$, that $\Gamma_{-i}$ has full column rank with smallest singular value $\gamma > 0$, and that $y_t$ are generated according to \eqref{eq;2TensorFactorModel}. Then the following hold
    \begin{enumerate}
        \item The differences between the predictive means and variances are bounded
        \begin{gather*}
            |\mu_t - \mu_0| \leq \sqrt{c_0-c_t}\|(I-P_t)y_{-it}\|_2 + \frac{\sigma^2(1 + \|M_t\|_{op})\|\Gamma_i\|_2}{\gamma^3}\|y_{-it}\|_2 =: \Delta_\mu\\
            |s_t - s_0| \leq \sigma^2(c_0-c_t) + \frac{\sigma^4(c_0-1)}{\gamma^2} =: \Delta_s.
        \end{gather*}
        \item For the 2-Wasserstein distance the following holds
        \begin{equation*}
            W^2_2(q_{-i,t},q_{-i,0}) \leq \Delta_\mu^2 + \frac{\Delta_s^2}{4\sigma^2}
        \end{equation*}
        with $W^2_2(q_{-i,t},q_{-i,0}) \to 0$ in probability as $\sigma^2 \to 0$.
        \item The KL divergence between the predictive distributions is given by
        \begin{equation*}
            KL(q_{-i,t},q_{-i,0}) = \frac{1}{2}\left(\log\frac{c_0}{c_t} + \frac{c_t}{c_0} - 1\right) + \frac{(\mu_t-\mu_0)^2}{2s_0} + O(\sigma^2)
        \end{equation*}
        Further as $\sigma^2 \to 0$
        \begin{equation*}
            \mathbb{E}_{\eta_t}[KL(q_{-i,t},q_{-i,0})] \to \frac{1}{2}\log\frac{c_0}{c_t}
        \end{equation*}
    \end{enumerate}
\end{proposition}
\begin{proof}
    See Appendix~\ref{app;ProofPredictiveBounds}
\end{proof}

Any improvement in predictive ability under the time-varying model is bounded by the differences $c_0-c_t$ and $\log c_0 - \log c_t$. In particular, $c_0,c_t$ will be equal if and only if $(\Gamma_{-i}^\top\Gamma_{-i})^{-1}\Gamma_i\in \operatorname{col}(M_t)$, but will be large when the counterfactual values load on factor directions weakly represented by $\Gamma_{-i}$. Further, the second and third results show that the predictive distributions weakly converge in the low noise regime, but that they do not converge strongly in terms of KL divergence.

\begin{example}
    \label{example;pred}
    Consider the tensor factor loadings model with $J=2, R = 1$. For mutually orthogonal vectors $v_1,v_2,v_3 \in \mathbb{R}^{N-1}$ each with norm $\sqrt{N-1}$ define
    \begin{equation*}
        \Lambda_0 = \begin{bmatrix}
            1 & 1 \\
            v_1 & v_2
        \end{bmatrix}, \quad 
        A = \begin{bmatrix}
            -1 \\
            \delta v_3
        \end{bmatrix}.
    \end{equation*}
    Taking $i=1$ to be the treated unit we have
    \begin{equation*}
        c_0 = 1 + \frac{1}{N-1}\left(2+\frac{1}{\delta^2}\right), \quad c_t = 1 + \frac{1}{N-1}(1 - C_tB^\top)^\top(I_2 + \delta^2C_tB^\top)^{-1}(1 - C_tB^\top),
    \end{equation*}
    and 
    \begin{equation*}
        c_0 - c_t = \frac{1}{N-1}\frac{(1+\delta^21^\top C_tB^\top)^2}{\delta^2(1+\delta^2\|C_tB^\top\|^2)}.
    \end{equation*}
\end{example}

\begin{figure}
    \centering
    \includegraphics[width=\linewidth]{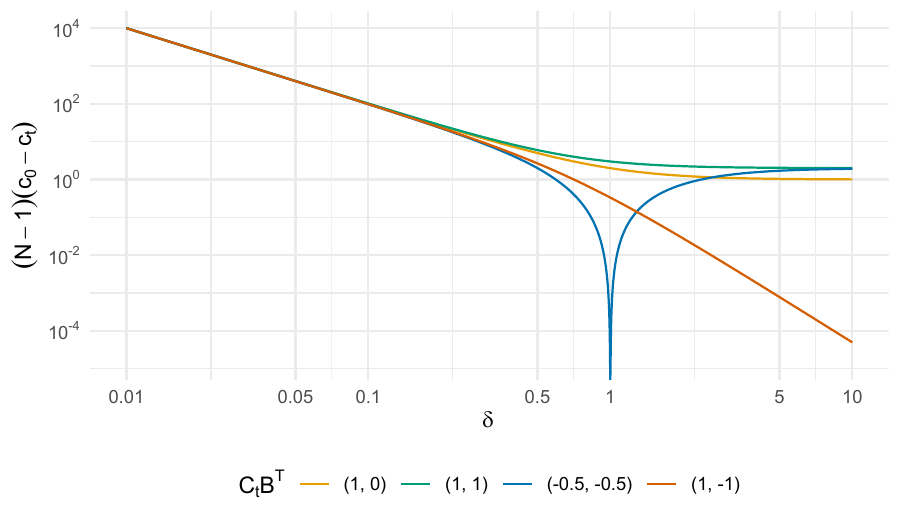}
    \caption{The difference $c_0-c_t$ scaled by $N-1$ for the values of $\Lambda_0,A$ defined in Example \ref{example;pred} for varying values of $\delta$ and $C_tB^\top$. Note that for $\delta = 1$ and $C_t B^\top = (-1/2,-1/2)$ this difference is equal to 0.}
    \label{fig:ExamplePred}
\end{figure}

The difference $c_0-c_t$ in Example \ref{example;pred} is plotted in Figure~\ref{fig:ExamplePred} for varying $\delta$ for different values of $C_tB^\top$. Note that for all values of $C_tB^\top$ the difference is large for small $\delta$ as $A$ is dominated by the treated unit. $C_tB^\top = (-1/2,-1/2)$ is the only case where the difference is able to equal zero, but otherwise the difference tends to $1/(N-1)$ as $\delta$ increases. The exception is $C_tB^\top = (1,-1)$ as the terms in the numerator cancel. Example \ref{example;pred} highlights that typically $c_0-c_t$ will be small, although the conditions where the difference is exactly 0 and where the difference is large are both rare.

Proposition \ref{prop;PredictiveBounds} does not account for the posterior uncertainty in $\Lambda_0, A, B, C$. The $J+R$ fixed loadings model requires $R(T - J - K)$ parameters more than the time-varying model, where this value may be negative. In particular if we assume $K \asymp T^{1/(1+2\iota)}$ with the columns of $C$ being $\iota$-H\"older smooth, then the benefit of the time-varying model is strongly dependent on the smoothness of the time-varying covariance. Additional differences in posterior predictive distributions are then primarily due to the prior distribution.

\section{Posterior computation}
\label{sec;5Computation}

Posterior computation uses Gibbs sampling to generate samples of the model parameters $\Theta$ and hyperparameters $\Psi$,
\begin{equation*}
    (\Theta, \Psi) = \{\beta,\Sigma,\Lambda_0,A,B,E,\eta,\psi^{\Lambda_0},\psi^{A},\psi^{B},\delta^{(J)},\delta^{(R)},\sigma^2_e\}.
\end{equation*}
Updates to the elements of $\Theta$ conditional on $\Psi$ all have closed form full conditionals, and the updates to $\Psi$ require minimal adaptation from samplers established in the literature, e.g.\ those found in \citet{bhattacharya2011sparse} and \citet{onorati2025posterior}. The computational cost is dominated by the need to invert a $KR \times KR$ matrix when updating the spline coefficients.

In Section~\ref{sec;2.3.1Splines} we noted that the time-varying mean is not identifiable under the model. This follows from the algebraic equivalence \eqref{eq;3Equivalence} between the time-varying and fixed loadings models. When combined with shrinkage priors to infer $J$ and $R$ this introduces multi-modality in the posterior as columns are able to move between $\Lambda_0$ and $A$, with the introduction or removal of factors. The challenges of this multi-modality are compounded by the triple product terms in the CP-decomposition, that mean that this column switching rarely occurs within the Gibbs sampling. In practice, we therefore find that the sampler often remains in a single mode. This can lead to accurate point estimates, but understated uncertainty in credible intervals.

To fully characterise the posterior we therefore embed the Gibbs sampler within a non-reversible parallel tempering scheme \citep{syed2022non}. In brief, parallel tempering runs $L$ chains simultaneously each with separate temperature $\omega_l$. After a single iteration of the Gibbs sampler, the sampler proposes to swap chains with neighbouring temperatures, with proposals accepted according to a Metropolis accept-reject step. This process allows the sampler to navigate a challenging posterior by sampling from a simpler reference distribution. The non-reversible extension of \citet{syed2022non} improves the efficiency of this procedure by deterministically swapping even or odd pairs of temperatures. We note that with the introduction of this temperature parameter the updates in the Gibbs sampler retain a closed form. Full details of the parallel tempering scheme and Gibbs sampler are provided in Appendix~\ref{app;PosteriorComputation}.

\section{Covariance estimation - simulations and applications}
\label{sec;6CovEst}

In the following two sections we illustrate the performance of the model in terms of covariance estimation and counterfactual imputation on simulated and real datasets. Details on how all simulated datasets were generated are in Appendix~\ref{app;SimulationDetails}, along with a full summary of the prior distribution used and the computational settings. Throughout this section we implement the multiplicative Gamma process shrinkage prior for the time-varying loadings model as defined in Example \ref{example;MGPS} and the standard version of this prior for the standard factor model; results for the Dirichlet-Laplace prior (Example \ref{example;DL}) are included in Appendix~\ref{app;SimulationMoreResults}. 

\subsection{Covariance estimation - simulated data}
\label{sec;6.1CovEstSim}

We numerically assess the properties of the model in terms of time-varying covariance estimation. The primary measure of accuracy we use is the time-averaged Frobenius distance between the true and inferred covariance matrices. We consider the time-varying factor loadings model, the standard factor loadings model and the factor stochastic volatility model \citep{kastner2017efficient}. As noted in Section~\ref{sec;2.2TFA}, this can be seen as a special case of \eqref{eq;2TensorFactorModel}.

\begin{table}
    \centering
    \begin{tabular}{cr|ccc}
        \hline
         & &
         Time-varying loadings & 
         Fixed loadings & Factor stochastic volatility \\
        \hline
        $(J,R)$
        & (1, 1) & 2.97 (2.30, 3.66) & 13.26 (12.93, 13.63) & 10.16 ( 9.64, 10.77) \\
        & (1, 3) & 2.73 (1.98, 4.13) & 12.78 (12.46, 13.26) & 11.90 (11.33, 12.52) \\
        & (1, 5) & 2.17 (1.74, 2.71) & 15.23 (14.97, 15.56) & 13.97 (13.56, 14.46) \\
        & (3, 1) & 2.81 (2.03, 3.91) &  8.93 ( 8.59,  9.39) & 9.10 (8.55, 9.74) \\
        & (3, 3) & 3.10 (2.33, 3.91) &  9.17 ( 8.95,  9.51) & 8.68 (8.18, 9.35) \\
        & (3, 5) & 2.88 (2.20, 3.86) &  7.38 ( 7.20,  7.71) & 7.50 (6.98, 8.28) \\
        & (5, 1) & 2.83 (2.09, 3.63) &  4.86 ( 4.49,  5.52) & 4.85 (4.14, 5.76) \\
        & (5, 3) & 3.72 (2.87, 4.66) &  7.77 ( 7.49,  8.16) & 7.78 (7.19, 8.43) \\
        & (5, 5) & 3.17 (2.54, 4.00) &  8.89 ( 8.72,  9.10) & 9.16 (8.78, 9.67) \\
        \hline 
        DGP 
        & Interpolated 
        & 3.73 (2.89, 5.01) & 7.59 (7.30, 7.94) & 7.35 (6.90, 7.96) \\
        & Smooth changepoint 
        & 3.05 (2.35, 3.88) & 5.99 (5.33, 6.63) & 6.22 (5.25, 7.26) \\
        & No variation 
        & 2.58 (1.60, 4.02) & 2.29 (1.56, 3.20) & 3.47 (2.40, 5.50) \\
        & Random walk $C$ 
        & 4.01 (3.42, 4.86) & 4.74 (4.14, 5.55) & 5.59 (4.74, 6.53) \\
        & Random walk $\Lambda$ 
        & 6.48 (5.80, 7.16) & 8.27 (8.03, 8.64) & 8.78 (8.37, 9.29) \\
    \end{tabular}
    \caption{Time-averaged Frobenius distances between the true time-varying covariance matrices and the inferred covariance matrices for the time-varying factor loadings, standard factor loadings and factor stochastic volatility models. Median values with 95\% credible intervals in brackets. Top: Data generated according to \eqref{eq;2TensorFactorModel} with the given values of $J$ and $R$. Bottom: Data generated according to the data-generating processes described in Appendix~\ref{app;DataGeneration}. Appendix~\ref{app;cov_est} contains an expanded version of this table considering other values of $(J,R)$.}
    \label{tab:cov_est_sim}
\end{table}

The first part of Table~\ref{tab:cov_est_sim} outlines the results of the models for data generated from \eqref{eq;2TensorFactorModel} for varying values of $(J,R)$ with $N=25$, $T=100$. We use $K=10$ for the time-varying loadings model, and otherwise the priors stated in Section~\ref{sec;2.3Priors}. The time-varying model exhibits the smallest estimation error across all three models for all pairs of $(J,R)$. This benefit is most notable for larger $R$, in particular when $J$ is also small. Further, the tensor factor model does not seem to exhibit any loss of precision as $J$ and $R$ increase. The factor stochastic volatility model does not seem to show much improvement compared to the standard factor model in this setting.

The second part of Table~\ref{tab:cov_est_sim} shows the same results under alternative data-generating procedures, the exact specifications of which are given in Appendix~\ref{app;DataGeneration}. The first two correspond to smoothly changing $\Lambda_t$, without an explicit low-rank structure, where the time-varying model has similar estimation accuracy as compared to when there is an explicit low rank structure in $\Lambda$. The case of no variation (i.e.\ when $\Lambda_t = \Lambda_0$ for $t=1,\dots,T$), shows the time-varying model with only slightly larger estimation error when compared to the correctly specified time invariant factor model, and improved accuracy compared to the factor stochastic volatility model. The final two cases represent non-smooth changes in $\Lambda_t$. The first through a random walk on $C_t$, i.e.\ a low-rank structure with non-smooth variation in $t$, and the second through a random walk on the entries of $\Lambda_t$ corresponding to a scenario with no low-rank structure. In both cases the time-varying model exhibits improved accuracy compared to the factor and factor stochastic volatility models, though in both cases this performance is worse than in the smooth case, in particular when $\Lambda$ does not admit a tensor decomposition. This highlights that the proposed model can still provide a good approximation to a time-varying loadings matrix, even in the absence of low-rank structure.

\begin{figure}
    \centering
    \includegraphics[width=\linewidth]{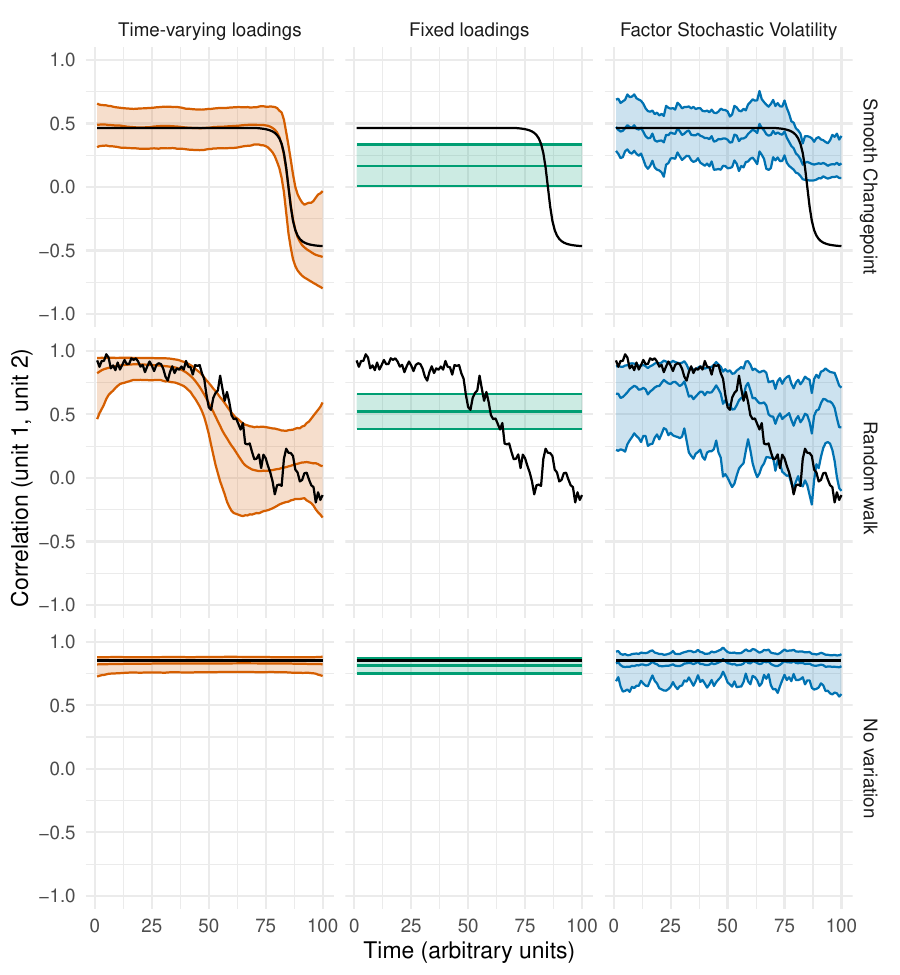}
    \caption{Estimates of correlations with posterior medians (solid line) and 95\% credible intervals (shaded regions) under three data-generating scenarios considered in Section~\ref{sec;6.1CovEstSim} and listed in Appendix~\ref{app;DataGeneration}, for the standard factor model (left, green), factor stochastic volatility model (centre, blue) and time-varying loadings model (right, orange). True correlations are given by black lines.}
    \label{fig:cov_est_sim}
\end{figure}

Illustrative results for the inferred correlations under the smooth changepoint, random walk and no variation scenarios are given in Figure~\ref{fig:cov_est_sim} for two example units per scenario. The true correlation is given by the black line and inferred results are included for the factor model, factor stochastic volatility model and tensor model. The fixed loadings model is unable to account for the time-varying structure and instead infers the average correlation. Note the increased uncertainty in the time-varying scenarios compared to the no variation case. The factor stochastic volatility model can incorporate variation in the loadings, however it primarily does this through increasing the variance in the inferred correlation matrix. This increase in variance is also present when there is no time-variation. The tensor model accounts for the smooth changes in the loadings in the first scenario. For the loadings evolving according to a random walk it is able to infer the time-variation, although at the cost of increased variance. In the no variation setting the model is able to accurately infer a close to constant correlation. 

\subsection{Consistency as $T\to\infty$}
\label{sec;6.2Consistency}
\begin{figure}
    \centering
    \includegraphics[width=\linewidth]{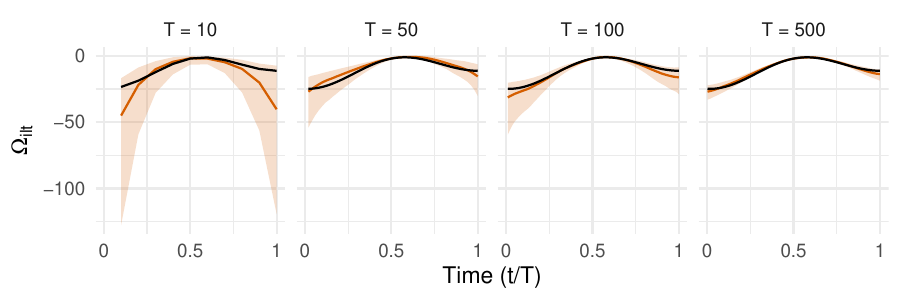}
    \caption{Inferred covariance under the time-varying loadings model with the multiplicative Gamma process shrinkage prior as $T\to \infty$. Time is scaled as $t/T$. The true covariance is given in the black line, inferred posterior median covariance is the thick orange line, with shaded regions giving 95\% credible intervals.}
    \label{fig:consistency}
\end{figure}

We also provide evidence that posterior consistency holds under the prior outlined in Section~\ref{sec;2.3Priors} showing the inferred covariance for $T=10,50,100,500$, for data generated under a true low-rank structure. The number of factors, tensor rank and units remain constant with $T$. Figure~\ref{fig:consistency} shows the results for two chosen coordinates, with the 95\% credible intervals contracting around the true covariance as $T\to\infty$. A table comparing the results to the standard factor model and showing the change in Frobenius distance as $T\to\infty$ is provided in Appendix~\ref{app;cov_est}.

\section{Counterfactual imputation - simulations and applications}
\label{sec;7CF}

\subsection{Causal framework}

We now consider the performance of the model in the context of counterfactual imputation, with a particular focus on comparing to the standard factor model following the discussion in Section~\ref{sec;4OtherApproaches}. Throughout we work in the potential outcomes framework \citep{rubin2005causal}. For untreated and treated potential outcomes, defined in Appendix~\ref{app;CausalFramework} as $y_{it}^{(0)}$ and $y_{it}^{(1)}$ respectively, we are interested in inferring sample-level individual treatment effects of the form
\begin{equation*}
    \mathrm{ITE}_{it} = y_{it}^{(1)} - y_{it}^{(0)}.
\end{equation*}
In particular we focus primarily on inferring the sample average treatment effect on the treated under a binary treatment given by
\begin{equation*}
    \frac{1}{N_d}\sum_{i=1}^N\sum_{t=1}^Td_{it}(y_{it}^{(1)} - y_{it}^{(0)}), \quad N_d= \sum_{i=1}^N\sum_{t=1}^Td_{it}
\end{equation*}
where $d \in \{0,1\}^{N\times T}$ is a matrix of binary treatment indicators. This effect can be identified given sufficient assumptions on the structure of $y_{it}$, and then estimated by replacing $y_{it}^{(1)}$ with the directly observed treated values, and inferring the counterfactuals $y_{it}^{(0)}$ from the posterior predictive distribution.

We consider four treatment assignment mechanisms: \textit{i)} Block: Non-reversible treatment assignment occurring at a single fixed time for all treated units; \textit{ii)} Staggered: Non-reversible treatment that begins at random, independent times for each treated unit; \textit{iii)} Block reversible: A reversible treatment beginning and ending at a single fixed time for all treated units; \textit{iv)} Reversible: A reversible treatment that begins and ends at random, independent times for each treated unit. The full set of assumptions required to identify and estimate individual treatment effects under each of these treatment regimes is provided in Appendix~\ref{app;CausalFramework}.

\subsection{Counterfactual imputation for simulated data}
\label{sec;7.1CF}

We assess the performance of the time-varying loadings model for counterfactual imputation. Table~\ref{tab:CF_true_low_rank} reports root mean squared error and log score for the time-varying loadings model, the standard factor model with shrinkage prior and the standard factor model with fixed number of factors, under the four treatment regimes described previously. The results here are for 5 treated units and, for the block reversible and block non-reversible cases, 20 treated periods. Results under alternative settings are shown in Appendix~\ref{app;SimulationMoreResults}. We further vary the construction of $(\Lambda_0, A)$, considering the cases when these matrices are randomly drawn and dense and randomly drawn and sparse. Finally we also consider a construction where the treated rows of $\Gamma$ are aligned with a direction approximately in the nullspace of the untreated loadings (see Appendix~\ref{app;SimulationDetails}). Given the analysis in Section~\ref{sec;4OtherApproaches} this is precisely when $c_0-c_t$ will be large and therefore we can expect the largest benefit from the time-varying model.

For every scenario the time-varying loadings model out-performs the factor model with the true number of factors in terms of both metrics. As expected from the analysis in Section~\ref{sec;4OtherApproaches}, however, there is minimal difference in predictive performance when the standard factor model infers the number of factors and $c_0-c_t$ is small. Further, the benefit of the time-varying loadings model is larger in terms of log scores, suggesting that the algebraic equivalence between the models is not sufficient to account for joint uncertainty when inferring counterfactuals for multiple units. This difference in performance is far larger under the nullspace construction, although this benefit is most noticeable when units are treated simultaneously, rather than under staggered or independently reversible regimes.

\begin{figure}
    \centering
    \includegraphics[width=\linewidth]{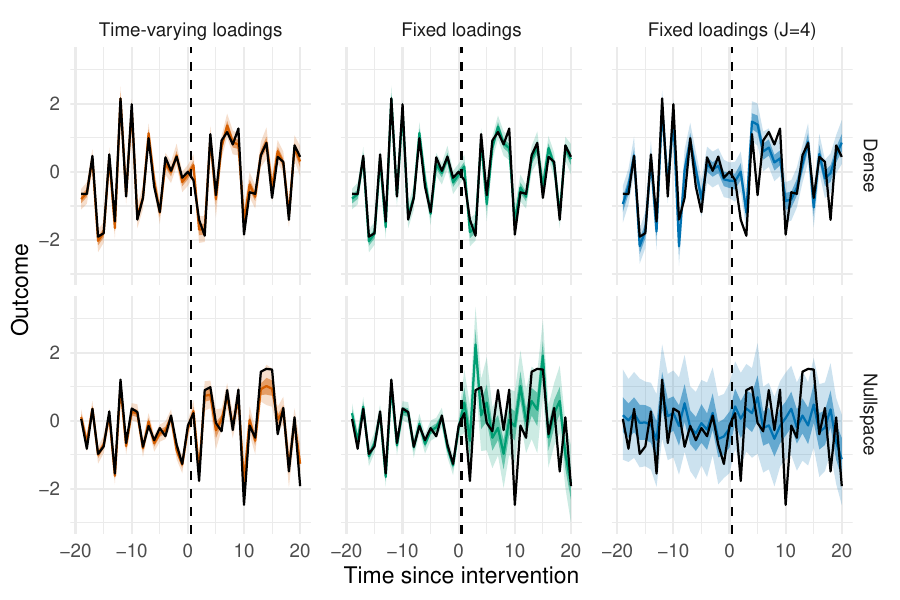}
    \caption{Posterior predictive distributions under the dense (top) and nullspace (bottom) specifications for the time-varying loadings model, the factor model with $J$ set to its true value ($J=4$), and the factor model with the multiplicative Gamma process shrinkage prior. The dashed line indicates the point of intervention. Before this point the plots are a measure of goodness of fit, after, they are a measure of imputation accuracy.}
    \label{fig:CF_imp_sim}
\end{figure}

Plots of inferred trajectories are shown in Figure~\ref{fig:CF_imp_sim}, for all three models under the dense and nullspace constructions for a non-reversible treatment. In both cases, the time-varying loadings model has small predictive error in both the pre-treatment and treatment periods. Under the dense construction both factor models produce reasonable predictions, although there is a clear benefit even in this scenario to allowing the standard factor model to over-fit the number of factors. Under the near nullspace construction, the over-fitted factor model provides a good fit to the data prior to intervention, but poor imputations post-treatment highlighting the reliance of the model on the treated units to infer the relevant factors. Under this scenario, the factor model with the true number of factors is unable to account for the misspecification, inflating the idiosyncratic variance.

\begin{table}
\centering
\resizebox{\textwidth}{!}{%
\begin{tabular}{ll|cccccccc}
\hline
 &  & \multicolumn{2}{c}{Time-varying loadings} & \multicolumn{2}{c}{Fixed loadings} & \multicolumn{2}{c}{Fixed loadings ($J = 4$)} & \multicolumn{2}{c}{} \\
Treatment & Setting & RMSE & Log score & RMSE & Log score & RMSE & Log score & $c_0$ & $\bar c_t$ \\
\hline
Block & Dense & 0.23 (0.19, 0.27) & -0.51 & 0.24 (0.20, 0.28) & -0.43 & 0.62 (0.55, 0.71) & 1.10 & 1.60 & 1.23 \\
 & Sparse & 0.39 (0.34, 0.46) & 0.08 & 0.40 (0.35, 0.46) & 0.18 & 0.75 (0.66, 0.85) & 0.89 & 1.51 & 1.08 \\
 & Nullspace & 0.31 (0.23, 0.41) & -0.46 & 0.83 (0.64, 1.03) & 0.09 & 1.01 (0.88, 1.14) & 1.16 & 195.13 & 2.06 \\
\hline
Block reversible & Dense & 0.23 (0.20, 0.27) & -0.51 & 0.26 (0.22, 0.30) & -0.42 & 0.82 (0.72, 0.93) & 0.90 & 1.85 & 1.31 \\
 & Sparse & 0.21 (0.18, 0.25) & -0.61 & 0.24 (0.21, 0.28) & -0.48 & 0.56 (0.49, 0.64) & 0.44 & 2.61 & 1.44 \\
 & Nullspace & 0.24 (0.19, 0.30) & -0.61 & 0.64 (0.46, 0.86) & -0.33 & 0.93 (0.80, 1.07) & 0.93 & 195.13 & 2.21 \\
\hline
Staggered & Dense & 0.25 (0.19, 0.33) & -0.30 & 0.28 (0.22, 0.37) & -0.20 & 0.56 (0.44, 0.85) & 0.96 & 1.58 & 1.20 \\
 & Sparse & 0.40 (0.30, 0.55) & 0.24 & 0.39 (0.30, 0.53) & 0.20 & 0.65 (0.55, 0.79) & 2.11& 1.12 & 1.07 \\
 & Nullspace & 0.25 (0.19, 0.33) & -0.41 & 0.34 (0.24, 0.53) & -0.26 & 1.11 (0.91, 1.35) & 2.79 & 188.08 & 1.86 \\
\hline
Reversible & Dense & 0.24 (0.21, 0.29) & -0.46 & 0.27 (0.23, 0.32) & -0.33 & 0.85 (0.77, 0.94) & 1.51 & 1.98 & 1.54 \\
 & Sparse & 0.23 (0.20, 0.27) & -0.53 & 0.26 (0.22, 0.30) & -0.42 & 0.43 (0.37, 0.50) & 0.02 & 3.98 & 1.55 \\
 & Nullspace & 0.25 (0.21, 0.29) & -0.43 & 0.29 (0.24, 0.34) & -0.31 & 1.02 (0.90, 1.16) & 1.19 & 195.13 & 2.62 \\
\hline
\end{tabular}
}
\caption{Predictive performance for counterfactual imputation when the time-varying loadings admit a CP-decomposition, under four different treatment regimes, and three constructions of $(\Lambda_0, A)$. Posterior median root mean squared error with 95\% credible intervals and log score are reported for the time-varying loadings model, the standard factor model with an unknown number of factors, and the standard factor model with $J$ set to the true number of factors. $c_0$ and $\bar c_t$ are the constants defined in Section~\ref{sec;4OtherApproaches}, with $\bar c_t$ the time-averaged constant.}
\label{tab:CF_true_low_rank}
\end{table}

Table~\ref{tab:CF_no_low_rank} shows the same analysis under the four time-varying scenarios with either no low rank structure or non-smooth variation. We consider each of the treatment regimes, again comparing the time-varying model to the factor model with both the true number of factors and an unknown number of factors. 

For the smooth changepoint, interpolated and low-rank random walk, the time-varying loadings model provides the lowest or joint lowest RMSE and log score across all treatment regimes, with the benefit most noticeable in terms of the log score. This is particularly true for the block treatment regime and the smooth changepoint scenario, as treatment occurs exactly around the point the loadings begin to vary. When $\Lambda$ varies according to a random walk, the results are less consistent. Notably, the factor model with a known number of factors performs best under the block treatment regime, suggesting that the time-varying model is over-fitting in this case, although this benefit is smaller in the reversible block regime, where post-intervention untreated data also informs imputations in the treatment period. 
\begin{table}
\centering
\resizebox{\textwidth}{!}{%
\begin{tabular}{ll|cccccc}
\hline
 &  & \multicolumn{2}{c}{Time-varying loadings} & \multicolumn{2}{c}{Fixed loadings} & \multicolumn{2}{c}{Fixed loadings ($J = 3$)} \\
Loadings & Treatment & RMSE & Log score & RMSE & Log score & RMSE & Log score \\
\hline
Smooth changepoint & Block & 0.70 (0.56, 0.91) & 0.98 & 0.83 (0.74, 0.93) & 5.05 & 0.95 (0.91, 0.99) & 12.15 \\
 & Block on-off & 0.43 (0.39, 0.47) & 0.17 & 0.46 (0.41, 0.51) & 0.19 & 0.67 (0.61, 0.75) & 0.53 \\
 & Staggered & 0.78 (0.67, 0.92) & 1.22 & 0.75 (0.67, 0.83) & 1.57 & 0.94 (0.89, 1.00) & 2.90 \\
 & On-off & 0.47 (0.43, 0.50) & 0.15 & 0.52 (0.48, 0.56) & 0.25 & 0.77 (0.71, 0.85) & 0.63 \\
\hline
Interpolated & Block & 0.49 (0.44, 0.56) & 0.27 & 0.55 (0.50, 0.61) & 0.36 & 1.06 (0.98, 1.15) & 1.54 \\
 & Block on-off & 0.47 (0.42, 0.52) & 0.22 & 0.52 (0.46, 0.57) & 0.29 & 0.92 (0.83, 1.01) & 0.94 \\
 & Staggered & 0.65 (0.56, 0.77) & 0.83 & 0.64 (0.56, 0.74) & 0.82 & 1.04 (0.96, 1.13) & 2.46 \\
 & On-off & 0.55 (0.50, 0.60) & 0.34 & 0.60 (0.56, 0.66) & 0.44 & 0.98 (0.91, 1.06) & 1.04 \\
\hline
Low-rank random walk & Block & 0.32 (0.29, 0.37) & -0.17 & 0.33 (0.29, 0.36) & -0.18 & 0.50 (0.46, 0.56) & 0.35 \\
 & Block on-off & 0.41 (0.36, 0.47) & -0.02 & 0.42 (0.38, 0.48) & 0.03 & 0.58 (0.54, 0.65) & 0.65 \\
 & Staggered & 0.40 (0.35, 0.46) & 0.08 & 0.40 (0.36, 0.46) & 0.14 & 0.61 (0.55, 0.67) & 0.88 \\
 & On-off & 0.44 (0.40, 0.51) & 0.11 & 0.46 (0.42, 0.51) & 0.18 & 0.56 (0.51, 0.60) & 0.44 \\
\hline
Random walk & Block & 0.79 (0.65, 0.96) & 2.32 & 0.65 (0.58, 0.73)$^\dagger$ & 1.46$^\dagger$ & 0.68 (0.62, 0.75) & 0.90 \\
 & Block on-off & 0.51 (0.45, 0.57) & 0.83 & 0.60 (0.55, 0.67) & 0.93 & 0.63 (0.57, 0.69) & 0.56 \\
 & Staggered & 0.77 (0.65, 0.91) & 1.26 & 0.69 (0.61, 0.79) & 1.21 & 0.84 (0.77, 0.92) & 1.93 \\
 & On-off & 0.69 (0.61, 0.81) & 0.58 & 0.68 (0.62, 0.76) & 0.65 & 0.72 (0.67, 0.78) & 0.73 \\
\hline
\end{tabular}
}
\caption{Performance of counterfactual imputation for 10 treated units, $N=25$ total units and $T=100$ time points, and 10 treated units, under the time-varying loadings model and standard factor model each with the multiplicative Gamma process shrinkage prior, and the factor loadings model with the true number of factors ($J=3$), and for data-generating scenarios in Appendix~\ref{app;DataGeneration}. The treatment regimes are those outlined in Appendix~\ref{app;CFSimDetails}. For the root mean squared error (RMSE) the posterior median and 95\% credible intervals are reported, and the log score for the counterfactual observations averaged over the treated periods. $^\dagger$: indicates that the MCMC had not converged.}
\label{tab:CF_no_low_rank}
\end{table}

\subsection{Election day voter registration}
\label{sec;7EDR}
We now consider applying the time-varying loadings model to estimate the effect of election day registration policies on voter turnout in the USA. This was first considered within the generalised synthetic control framework of \citet{xu2017generalized}. Data consist of voter turnout for presidential elections in 47 US states between 1920 and 2012. Additional covariates include the presence of universal mail-in registration and motor voter registration, see \citet{xu2017generalized} for full details.

The intervention is a state-level policy allowing voter registration on election day, rather than requiring registration in advance. The treatment design follows a staggered adoption mechanism with the nine treated states adopting the policy at different times. These occurred in three waves with Maine, Minnesota and Wisconsin adopting the policy in 1976, Idaho, New Hampshire and Wyoming in 1996 and Montana, Connecticut and Iowa in the 21\textsuperscript{st} Century. Given the heterogeneous motivations for implementing these policies at different times and the full population observed, the primary causal effects of interest are the individual treatment effects on specific states across the treated period defined below. 

\begin{figure}
    \centering
    \includegraphics[width=\linewidth]{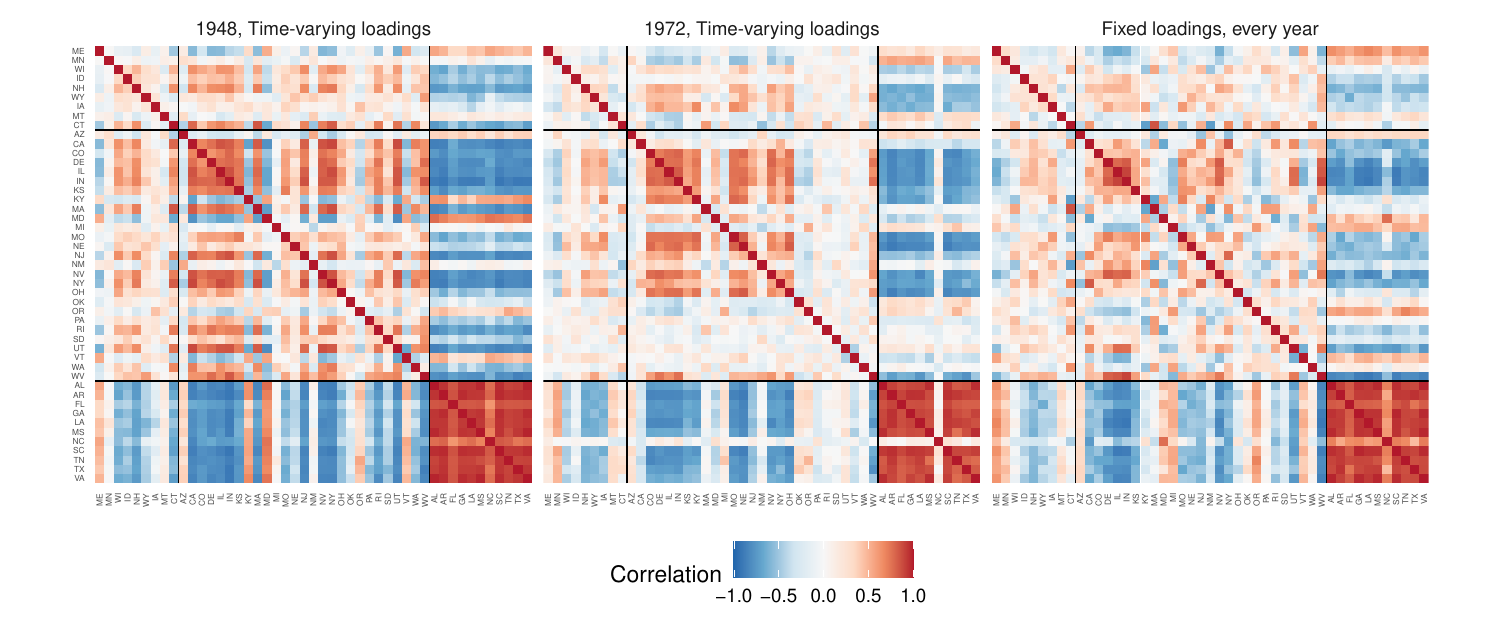}
    \caption{Full correlation matrices under the time-varying loadings model in 1948 (left), the same model in 1972 (centre), and the fixed factor loadings model (right, every year). States are ordered into treated units, untreated non-southern units, and untreated southern states, with black lines dividing the groups.}
    \label{fig:EDR_corr}
\end{figure}

The data covers 24 elections; as this corresponds to a period of 92 years, however, it is not unreasonable to suspect that the dependence between voter turnouts in states will evolve in this time. We apply the time-varying factor model and the standard factor model with the multiplicative Gamma process shrinkage prior. Working with real data the true number of factors is unknown, however, we also consider the standard factor model with $J=2$, reflecting the original analysis of \citet{xu2017generalized}. We also follow the original analysis incorporating both individual effects for state and time. Figure~\ref{fig:EDR_corr} shows inferred posterior median correlation plots for the time-varying model in 1948 and 1972, and the standard factor model. Both models recover the strong positive correlation between southern states (bottom right sector). The time-varying model infers stronger positive and negative correlations between most states in 1948, while these correlations generally weaken outside the southern states by 1972. This potentially corresponds to reduced variation between the states later into the 20\textsuperscript{th} Century.

\begin{table}
\centering
\resizebox{\textwidth}{!}{%
\begin{tabular}{ll|cccc}
\hline
State & Model & RMSE & Log score & Cumulative effect & Average effect \\
\hline
ME (1976) & Time-varying loadings & 1.06 (0.53, 3.37) & 0.99 & 49.80 (-51.79, 131.92) & 4.98 (-5.18, 13.19) \\
 & Fixed loadings & 1.50 (0.59, 4.39) & 1.24 & 49.44 (-49.25, 125.89) & 4.94 (-4.93, 12.59) \\
 & Fixed loadings ($J = 2$) & 5.16 (3.76, 7.01) & 2.71 & 88.10 (33.17, 143.16) & 8.81 (3.32, 14.32) \\
\hline
MN (1976) & Time-varying loadings & 0.91 (0.47, 2.06) & 0.81 & 42.45 (-14.41, 113.72) & 4.25 (-1.44, 11.37) \\
 & Fixed loadings & 1.59 (0.56, 2.96) & 1.20 & 46.48 (-11.39, 108.33) & 4.65 (-1.14, 10.83) \\
 & Fixed loadings ($J = 2$) & 2.39 (1.72, 3.25) & 1.95 & 37.52 (8.55, 65.20) & 3.75 (0.86, 6.52) \\
\hline
WI (1976) & Time-varying loadings & 0.64 (0.37, 1.14) & 0.46 & 76.91 (26.09, 127.36) & 7.69 (2.61, 12.74) \\
 & Fixed loadings & 0.62 (0.36, 1.15) & 0.46 & 74.13 (32.01, 116.77) & 7.41 (3.20, 11.68) \\
 & Fixed loadings ($J = 2$) & 1.87 (1.30, 2.75) & 1.65 & 95.80 (73.29, 120.04) & 9.58 (7.33, 12.00) \\
\hline
ID (1996) & Time-varying loadings & 1.74 (0.57, 3.34) & 1.23 & -16.47 (-46.92, 17.34) & -3.29 (-9.38, 3.47) \\
 & Fixed loadings & 2.65 (1.68, 3.79) & 1.90 & -16.87 (-41.59, 9.70) & -3.37 (-8.32, 1.94) \\
 & Factor MGPS ($J = 2$) & 3.84 (2.93, 5.03) & 2.42 & -26.63 (-42.75, -11.80) & -5.33 (-8.55, -2.36) \\
\hline
NH (1996) & Time-varying loadings & 1.02 (0.46, 2.58) & 0.87 & 33.65 (-0.77, 65.46) & 6.73 (-0.15, 13.09) \\
 & Fixed loadings & 2.13 (0.53, 3.56) & 1.26 & 27.95 (-7.56, 54.15) & 5.59 (-1.51, 10.83) \\
 & Fixed loadings ($J = 2$) & 2.77 (2.09, 3.66) & 2.05 & 39.07 (27.73, 50.94) & 7.81 (5.55, 10.19) \\
\hline
WY (1996) & Time-varying loadings & 0.79 (0.45, 1.59) & 0.67 & 18.58 (-7.26, 49.47) & 3.72 (-1.45, 9.89) \\
 & Fixed loadings & 0.77 (0.45, 1.48) & 0.66 & 21.05 (-3.39, 45.19) & 4.21 (-0.68, 9.04) \\
 & Fixed loadings ($J = 2$) & 5.50 (4.20, 7.12) & 2.73 & 17.47 (-3.88, 37.77) & 3.49 (-0.78, 7.55) \\
\hline
\end{tabular}
}
\caption{Results for the election day registration example for states treated in 1976 and 1996 under the time-varying factor loadings model, the fixed factor loadings model and the fixed factor loadings model with $J=2$. Posterior median root mean squared error (with 95\% credible intervals) and log scores are reported for the pre-treated observations. Posterior median estimates of causal effects are those defined in \eqref{eq;EDR_causal_effects} with corresponding credible intervals.}
\label{tab:edr}
\end{table}

Results for the states in the first two treated waves are shown in Table~\ref{tab:edr}. Root mean squared error and log score are based on the pre-treatment fit to the data. For each state, we then also report both the cumulative and average individual treatment effects
\begin{equation}
    \label{eq;EDR_causal_effects}
    \mathrm{CITE}_{i} = \sum_{t\geq\tau_i}(y_{it}^{(1)} - y_{it}^{(0)}), \quad \mathrm{AITE}_i = \frac{1}{T-\tau_i + 1}\sum_{t\geq\tau_i}(y_{it}^{(1)} - y_{it}^{(0)}),
\end{equation}
where $\tau_i$ is the treatment time for unit $i$. 

\begin{figure}
    \centering
    \includegraphics[width=\linewidth]{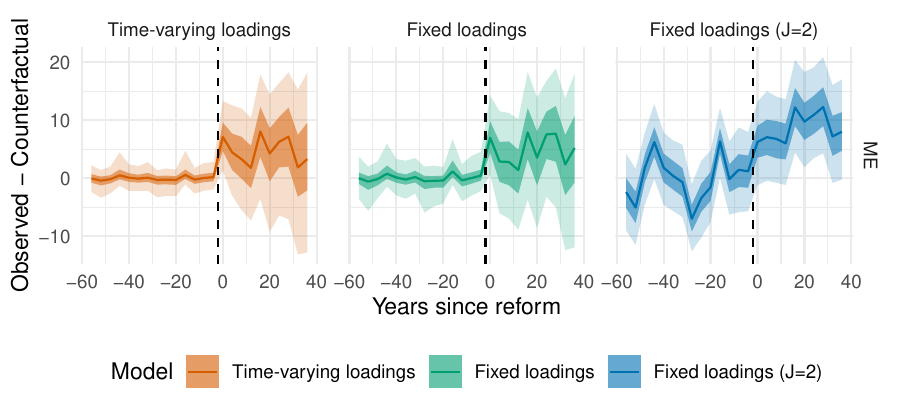}
    \caption{Differences between observed voter turnout and inferred voter turnout for Maine. The dashed line indicates 1976 when election day registration was implemented. Before this line the trajectory provides a measure of model fit. After the line the trajectory is the estimate of the individual treatment effects. The models are the time-varying loadings and standard factor models with the multiplicative Gamma process prior and the factor model with $J=2$.}
    \label{fig:CF_Maine}
\end{figure}

Under the fixed factor loadings model with $J=2$, the results in each state align with those of \citet{xu2017generalized}. For each state, the time-varying model results in improved or equivalent fit to the standard factor model in terms of both metrics in the pre-treatment period, and both models provide an improved fit to the pre-treatment data compared to the $J=2$ factor model. The inferred causal effects are noticeably different to the $J=2$ model, with typically larger uncertainty intervals due to less information informing each factor in the post-treatment periods. For Maine, Minnesota, New Hampshire and Idaho, causal estimates with credible intervals that exclude 0 under the $J=2$ model now include zero. Further, while the effect estimates under the time-varying loadings and factor model are generally similar, they noticeably differ for New Hampshire and Wyoming. Illustrative plots of inferred trajectories for Maine are shown in Figure~\ref{fig:CF_Maine}, where the time-varying model provides the best fit to the pre-treatment data, and lower post-treatment uncertainty compared to the standard factor model. In contrast, the factor model with $J=2$ provides a poor fit to the pre-treatment data. Further results are provided in Appendix~\ref{app;EDR} including estimates of the number of required factors and tensor rank.

\section{Discussion}

We have introduced a time-varying factor loadings model based on a tensor decomposition of the time-varying factor loadings, and a studied the properties of the model as $T\to\infty$. In the case of counterfactual imputation, our primary finding is that existing factor models are often able to account for time-varying confounding when the time-varying confounding exhibits a low-rank structure. When this low-rank structure is not present (corresponding to the full random walk scenario in our simulations), imputations under any model are likely to be poor over extended time periods.

There are several methodological and theoretical extensions to this work. The data-generating setting we have considered is standard, but does not reflect the complexities arising in real-world causal settings. Extensions to the model that would allow valid causal inference in these cases include incorporating incorporating dependency between factors to improve both covariance estimation and counterfactual imputation \citep{cai2026dynamic}, and extending the model to non-Gaussian outcomes \citep{gopalan2014bayesian}. Further, the tensor decomposition can be extended to incorporate additional dependencies, for example spatial dependence between units through $A$, or by extending the model to account for multiple treatments or multiple studies \citep{granger2024investigating, samartsidis2024bayesian}. It may also be useful to implement priors directly on the time-varying covariance matrix by extending \citet{heaps2024structured}. We decomposed $\Lambda$ using a CP-decomposition. The loadings could be decomposed using more complex structures, for example a Tucker decomposition that allows the rank to vary between modes \citep{kolda2009tensor, roy2025bayesian}. We note that we have modelled the temporal variation in $C_{:,r}$ using B-splines. The overall structure of the model, however, allows for more general dynamics, for example random walk or autoregressive dynamics, or identifying a small number of changepoints.

Theoretically, our analysis was limited to the case of fixed $N$ with known $J$ and $R$. This analysis could be extended to the case where $N,T \to \infty$ and when $J$ and $R$ are unknown, and to account more faithfully for the prior used in practice, for example following \citet{bach2026posterior}. Further study of the properties of the shrinkage priors would also be useful, e.g.\ establishing stochastic ordering \citep{durante2017note}. Finally, and more generally, further theoretical study of causal models under other forms of misspecification may be able to identify further instances where the effect of misspecification on counterfactual imputation is relatively benign.

\section*{Acknowledgements}

LH and PS were supported by Medical Research Council Career Development Award UKRI332.

\section*{Declaration of generative AI use}

LH used Claude (Opus 5.5) to assist with coding and to proofread a draft of this work for typographical errors.

\bibliography{bib}

\newpage
\appendix

\section{Proofs of results in Section~\ref{sec;3LargeSampleProperties}}
\label{app;2Proofs}

This section provides full proofs for the results in Section~\ref{sec;3LargeSampleProperties} and Section~\ref{sec;4OtherApproaches}.

\subsection{Notation}

For a matrix $A$ denote the largest and smallest eigenvalues by $\lambda_{\max}(A)$ and $\lambda_{\min}(A)$ respectively. Denote by $\|\cdot\|_F$ the Frobenius norm for matrices, $\|\cdot\|_\infty$ as the $\infty-$norm for vectors and for matrix $A$, $\|A\|_\infty = \max_{i,j}|A_{ij}|$, $\|\cdot\|_{op}$ the operator norm for matrices $\|A\|_{op}=\sqrt{\lambda_{\max}(A^\top A)}$. For sequences $a_T,b_T$ we write $a_T \lesssim b_T$ if $a_T\leq cb_T$ for $c$ independent of $T$ and $a_T\asymp b_T$ if $a_T \lesssim b_T$ and $b_T \lesssim a_T$.

\subsection{Auxiliary results}

\begin{lemma}
    \label{lem;1Bounds}
    For $(\Lambda_0,A,B,C,\Sigma)$ with entries that have absolute values bounded by $C_1$, for any $t \in \{1,\dots,T\}$ and $\Omega^{(1)}_t, \Omega^{(2)}_t$ implied by \eqref{eq;2TensorFactorModel}, the following holds for $C >0$
    \begin{align}
    \label{eq;AInequality}
        \|\Omega^{(1)}_t-\Omega^{(2)}_t\|_{op} \leq C(&\|\Lambda_0^{(1)}-\Lambda_0^{(2)}\|_{op} + \|A^{(1)}-A^{(2)}\|_{op}+ \|B^{(1)}-B^{(2)}\|_{op} \\
        \nonumber
        + &\|C_{t,:}^{(1)}-C_{t,:}^{(2)}\|_{\infty} + \|\Sigma^{(1)}-\Sigma^{(2)}\|_{op})
    \end{align}
\end{lemma}
\begin{proof}
    The inequality follows directly from repeated application of the triangle inequality, $\|AB\|_{op}\leq \|A\|_{op}\|B\|_{op}$ and the identity $U_1V_1^\top - U_2V_2^\top = U_1(V_1-V_2)^\top + (U_1-U_2)V_2^\top$,
        \begin{align*}
            \|\Omega^{(1)}_t-\Omega^{(2)}_t\|_{op} &= \|\Lambda_t^{(1)}\Lambda_t^{(1)\top}- \Lambda_t^{(2)}\Lambda_t^{(2)\top} + \Sigma^{(1)}-\Sigma^{(2)}\|_{op} \\ 
            &\leq \|\Lambda_t^{(1)}\Lambda_t^{(1)\top}- \Lambda_t^{(2)}\Lambda_t^{(2)\top}\|_{op} + \|\Sigma^{(1)}-\Sigma^{(2)}\|_{op}. \\
            \|\Lambda_t^{(1)}\Lambda_t^{(1)\top}- \Lambda_t^{(2)}\Lambda_t^{(2)\top}\|_{op} &= \|\Lambda_t^{(1)}(\Lambda_t^{(1)} - \Lambda_t^{(2)})^\top + (\Lambda_t^{(1)} - \Lambda_t^{(2)})\Lambda_t^{(2)\top}\|_{op} \\
            &\leq (\|\Lambda_t^{(1)}\|_{op}+\|\Lambda_t^{(2)}\|_{op})\|\Lambda_t^{(1)} - \Lambda_t^{(2)}\|_{op}. \\
            \|\Lambda_t^{(1)} - \Lambda_t^{(2)}\|_{op} &\leq \|\Lambda_0^{(1)}-\Lambda_0^{(2)}\|_{op} + \|\Phi_t^{(1)}-\Phi_t^{(2)}\|_{op}. \\
            \|\Phi_t^{(1)}-\Phi_t^{(2)}\|_{op} &\leq \|A^{(1)} - A^{(2)}\|_{op}\|C_{t,:}^{(1)}\|_{\infty}\|B^{(1)}\|_{op} \\ 
            &+ \|C_{t,:}^{(1)}- C_{t,:}^{(2)}\|_{\infty}\|A^{(2)}\|_{op}\|B^{(1)}\|_{op} \\ &+ \|B^{(1)} - B^{(2)}\|_{op}\|C_{t,:}^{(2)}\|_{\infty}\|A^{(2)}\|_{op}.
        \end{align*}
        Combining the above inequalities produces the required bound.
    \end{proof}
\begin{corollary}
    \label{corollary;Bounds}
    Lemma \ref{lem;1Bounds} holds replacing $\|\cdot\|_{op}$ with $\|\cdot\|_F$. 
\end{corollary}

\subsection{Proof of Theorem \ref{thm;3ContractionReyni}}

\begin{proof}[\textit{Proof of Theorem \ref{thm;3ContractionReyni}}]
    We need to show that the following conditions hold
    \begin{enumerate}
        \item (Prior mass) $\Pi(KL(Q_{\Theta_{*}},Q_{\Theta})< CT\epsilon_T^2) \geq \exp(-C'T\epsilon_T^2)$, and $\Pi(V(Q_{\Theta_*},Q_\Theta)\le CT\epsilon_T^2) \geq \exp(-C'T\epsilon_T^2)$.
        \item (Sieve) There exists $W_T$ such that $\Pi(W_T^c) \leq \exp(-(C_T+2)T\epsilon_T^2)$, for $C_T \to \infty$.
        \item Exponentially consistent tests such that
        \begin{equation*}
            \mathbb{E}_{\Theta_*}[\chi_T] \leq \exp(-L_TT\epsilon_T^2/2), \quad \sup_{\{\Theta \in W_T : d_{R,T}(Q_{\Theta},Q_{\Theta_*}) > M\epsilon_T^2\}}\mathbb{E}_{\Theta}[1-\chi_T] \lesssim \exp(-L_TT\epsilon_T^2),
        \end{equation*}
        for $L_T > C_T + 2$.
    \end{enumerate}

    \textbf{Prior mass:} Let $R_t = \Omega_{t,*}^{-1/2}(\Omega_{t} - \Omega_{t,*})\Omega_{t,*}^{-1/2}$, with eigenvalues $\rho_{t,s} \in (-1,\infty)$. The KL between $Q_{\Theta}$ and $Q_{\Theta_*}$ can be written as
    \begin{equation*}
        KL(Q_{\Theta_*},Q_{\Theta}) = \sum_{t=1}^T\frac{1}{2}\sum_{s=1}^N\left(\log(1+\rho_{t,s}) - \frac{\rho_{t,s}}{1+\rho_{t,s}}\right) + \frac{1}{2}\sum_{t=1}^T\|\Omega_t^{-1/2}X_t(\beta_* - \beta)\|^2_2.
    \end{equation*}
    For the first part using a Taylor expansion and the Frobenius norm bound on the eigenvalues,
    \begin{equation*}
        \sum_{t=1}^T\frac{1}{2}\sum_{s=1}^N\left(\log(1+\rho_{t,s}) - \frac{\rho_{t,s}}{1+\rho_{t,s}}\right)
        \leq \sum_{t=1}^T\frac{C_1}{2}\sum_{s=1}^N\frac{\rho_{t,s}^2}{2}\leq C_2\sum_{t=1}^T\|R_t\|_F^2 \leq C_3 \sum_{t=1}^T\|\Omega_{t} - \Omega_{t,*}\|^2_F,
    \end{equation*}
    where the last inequality requires $\inf_t\lambda_{\min}(\Omega_{t,*}) > 0$ that follows from Assumption \ref{asmp;1modes}.
    For the second 
    \begin{equation*}
        \frac{1}{2}\sum_{t=1}^T\|\Omega_t^{-1/2}X_t(\beta_* - \beta)\|^2_2 \leq  \frac{1}{2}\sum_{t=1}^T\|\Omega_t^{-1/2}\|^2_{op}\|X_t\|^2_{op}\|\beta_* - \beta\|^2_2.
    \end{equation*}
    Define
    \begin{equation*}
        B_T = \{\Theta : \text{for } U \in \{\Lambda_0, A, B, \Sigma\},\|U-U_*\|_F \leq c\epsilon_T, \|\beta-\beta_*\|_2 \leq c\epsilon_T, \|E-E_{*,K}\|_\infty \leq c\epsilon_T\}.
    \end{equation*}  
    For the fixed parameters $(\Lambda_0, A, B, \Sigma, \beta)$ we have that (for example)
    \begin{equation*}
        \Pi(\|A-A_*\|_F\leq \epsilon_T) \geq \exp(-CT\epsilon_T^2),
    \end{equation*}
    by standard Gaussian and inverse-Gamma concentration inequalities. By Assumption \ref{asmp;2smooth} and \citet[Lemma E.7]{ghosal2017fundamentals} we have that the approximation error introduced by the B-spline approximation of $C_*$ is $K^{-\iota}$, i.e.\ $\|C_* - DE_{*,K}\|_{\infty} \lesssim K^{-\iota}$. This implies $\|C-C_*\|_\infty \leq cK^{-\iota} + \|E - E_{*,K}\|_\infty$. By Assumption \ref{asmp;4knots} we have $K^{-\iota} \lesssim\epsilon_T$, and that $K\lesssim T \epsilon_T^2/\log T$ for $\kappa > 1/2$. We therefore have
    \begin{equation*}
        -\log\Pi(\|E-E_{*,K}\|_\infty \leq c\epsilon_T) \lesssim K\log(1/\epsilon_T) \lesssim T\epsilon_T^2,
    \end{equation*}
    and therefore using Corollary \ref{corollary;Bounds}
    \begin{equation*}
        B_T \subset \{\Theta : \sum_{t=1}^T\left(\|\Omega_t-\Omega_{t,*}\|_F^2 + \|X_t(\beta-\beta_*)\|^2_2\right) \leq c'T\epsilon_T^2\} \subset \{\Theta : KL(Q_{\Theta_*},Q_{\Theta}) \leq c''T\epsilon_T^2\}
    \end{equation*}
    showing the prior mass condition holds.
    
    \textbf{Sieve:} Define the sieve $W_T$ as follows
    \begin{equation*}
        W_T = \{\Theta :\|\Lambda_0\|_\infty,\|A\|_\infty,\|B\|_\infty,\|E\|_\infty, \|\beta\|_\infty \leq T^q, \quad \sigma_i^2 \in (1/T, e^{c_2T\epsilon_T^2}), \;i = 1,\dots, N\}.
    \end{equation*}
    For the Gaussian elements, we have
    \begin{equation*}
        \Pi(\|Z\| > T^q) \leq Ce^{-cT^{2q}},
    \end{equation*}
    and note that $T^{2q}\gg T\epsilon_T^2$ if $q > 1/(2(1 + 2\iota))$. Therefore for $q > 1/(2(1 + 2\iota))$ applying the union bound we get
    \begin{equation*}
        \Pi\left(\max\{\|\Lambda_0\|_\infty,\|A\|_\infty,\|B\|_\infty,\|E\|_\infty, \|\beta\|_\infty\} > T^q\right) \lesssim (K+1)\exp(-cT^{2q}) \leq \exp(-LT\epsilon_T^2),
    \end{equation*}
    for fixed $L$ and $T$ large enough.
    For the idiosyncratic variances we have 
    \begin{equation*}
        \Pi(\sigma_i^2 < 1/T) \lesssim T^{a-1}e^{-bT}, \quad \Pi(\sigma_i^2 >  e^{c_2T\epsilon_T^2}) \lesssim  e^{-ac_2T\epsilon_T^2},
    \end{equation*}
    where $a$ and $b$ are the parameters of the inverse-Gamma prior. Therefore $\Pi(\sigma^2 \notin (1/T, e^{c_2T\epsilon_T^2})^N) \leq N(T^{a-1}e^{-bT} + e^{-ac_2T\epsilon_T^2}) \lesssim e^{-ac_2T\epsilon_T^2}$, and combining these results gives
    \begin{equation*}
        \Pi(W_T^c) \leq \exp(-LT\epsilon_T^2)
    \end{equation*}
    as required.
    
    \textbf{Exponentially consistent tests:}
    Finally we construct exponentially consistent tests based on the average negative log-affinity. In the following the bounds on the error of the likelihood ratio test, and the subsequent Cauchy-Schwarz step, are directly given by \citet{ning2020bayesian}, and are fully stated here for clarity of exposition. Define the likelihood ratio test $\phi_T = \mathds{1}(q_{\Theta_1}/q_{\Theta_*} \geq 1)$ for fixed alternative $\Theta_1$. Applying Markov's inequality to $\sqrt{q_{\Theta_1}/q_{\Theta_*}}$ we have that the Type I and Type II errors are bounded as
    \begin{equation*}
        \mathbb{E}_{\Theta_*}[\phi_T], \mathbb{E}_{\Theta_1}[1-\phi_T] \leq \exp(-Td_{R,T}(Q_{\Theta_1},Q_{\Theta_*})),
    \end{equation*}
    for $d_{R,T}$ defined in \eqref{eq;Reyni}. Therefore if $d_{R,T}(Q_{\Theta_1},Q_{\Theta_*}) \geq M^2\epsilon_T^2$, Type I and Type II errors are bounded by $\exp(-M^2T\epsilon_T^2)$. We now show that a similar bound holds for $\Theta_2$ in a neighbourhood of $\Theta_1$. By the Cauchy-Schwarz inequality the type II error at such a $\Theta_2$ is bounded as
    \begin{equation*}
        \mathbb{E}_{\Theta_2}[1-\phi_T] \leq (\mathbb{E}_{\Theta_1}[1-\phi_T])^{1/2}(\mathbb{E}_{\Theta_1}[(Q_{\Theta_2}/Q_{\Theta_1})^2])^{1/2}.
    \end{equation*}
    The first part of the right hand side is bounded by $\exp(-M^2T\epsilon_T^2/2)$. We now show that for every $\Theta_2$ such that 
    \begin{equation}
        \label{eq;PieceCondition}
        \max_t\|\Omega_{t,2}-\Omega_{t,1}\|_F \leq \frac{a\epsilon_T}{T}, \quad \|\beta_2-\beta_1\|_\infty \leq \frac{C\epsilon_T}{\sqrt{Tp}},
    \end{equation}
    we have the bound
    \begin{equation*}
        \mathbb{E}_{\Theta_1}[(Q_{\Theta_2}/Q_{\Theta_1})^2] \leq e^{Ca^2T\epsilon_T^2},
    \end{equation*}
    see \citet{ning2020bayesian} for similar conditions.
    To see this we have for $2\Omega_{t,1} - \Omega_{t,2} \succ 0$
    \begin{equation*}
        \log\mathbb{E}_{\Theta_1}[(Q_{\Theta_2}/Q_{\Theta_1})^2] = -\frac{1}{2}\sum_{t=1}^T\sum_{s=1}^N\log(1-\rho_{t,s}^2) + \sum_{t=1}^T(X_t(\beta_1-\beta_2))^\top(2\Omega_{t,1} - \Omega_{t,2})^{-1} (X_t(\beta_1-\beta_2)),
    \end{equation*}
    where $\rho_{t,s}$ are the eigenvalues of $R_t$, now defined in terms of $\Omega_{t,1},\Omega_{t,2}$.
    For the first part of the right hand side we have 
    \begin{equation*}
         -\frac{1}{2}\sum_{t=1}^T\sum_{s=1}^N\log(1-\rho_{t,s}^2) \leq \frac{1}{2(1-v^2)}\sum_{t=1}^T\sum_{s=1}^N\rho_{t,s}^2 = C\sum_{t=1}^T\|R_t\|_F^2,
    \end{equation*}
    using the inequality $-\log(1-x) \leq x/(1-v^2)$ for $0\leq x \leq v^2$, and  further $T^{-1}\sum_{t=1}^T\|R_t\|_F^2 \leq a^2\epsilon^2$ by \eqref{eq;PieceCondition}. 
    The second part is bounded by
    \begin{equation*}
    \sum_{t=1}^T\|\Omega_{t,2}^{-1}\|_{op}\|(2\Omega_{t,2}^{-1/2}\Omega_{t,1}\Omega_{t,2}^{-1/2} - I)^{-1}\|_{op}\|X_t\|_{op}^2\|\beta_2-\beta_1\|_2^2 \leq 2Tp\|\beta_2-\beta_1\|_\infty^2\sum_{t=1}^T\|X_t\|_{op}^2,
    \end{equation*}
    Therefore for sufficiently large $M$
    \begin{equation*}
        \mathbb{E}_{\Theta_2}[1-\phi_T] \leq e^{-cM^2T\epsilon_T^2}.
    \end{equation*}

    Defining $\phi_{T,j}$ as the test in each piece of $W_T$ defined by \eqref{eq;PieceCondition}, we take the final exponentially consistent test to be $\chi_T = \max_j\phi_{T,j}$. The Type II error is bounded by the largest Type II error across the pieces and is therefore exponentially small. The Type I error is given by
    \begin{equation*}
        \mathbb{E}_{\Theta_*}[\chi_T] \leq \sum_j \mathbb{E}_{\Theta_*}[\phi_{T,j}] \leq \mathcal{C}_T\exp(-M^2T\epsilon_T^2/2),
    \end{equation*}
    where $\mathcal{C}_T$ is the number of pieces satisfying \eqref{eq;PieceCondition} required to cover $W_T$. We therefore need to show that $\log\mathcal{C}_T \lesssim T\epsilon_T^2$.

    From the definition of $W_T$ we have that each element of $(\Lambda_0, A, B, E)$ is bounded by $T^q$, and that $\max_t \|C_t\|_\infty \leq CT^q$ for some $C>0$. Assume that the element-wise difference between the Gaussian components of $\Theta_1, \Theta_2$ differ by at most $\delta_T$. Then the differences between the matrix parameters are bounded e.g.\
    \begin{equation*}
        \|A_1-A_2\|_\infty \leq \delta_T.
    \end{equation*}
    Further
    \begin{equation*}
        \max_t\|C_{t,:,1} - C_{t,:,2}\|_\infty \leq \delta_T.
    \end{equation*}
    and
    \begin{equation*}
        \max_t\|\Phi_{t,1} - \Phi_{t,2}\|_F \leq CT^{2q}\delta_T.
    \end{equation*}
    Then as $\max_t\|\Lambda_{t}\|_{op} \leq CT^{3q}$ for $\Theta \in W_T$
    \begin{equation*}
        \max_t\|\Lambda_{t,1}\Lambda_{t,1}^{\top}-\Lambda_{t,2}\Lambda_{t,2}^{\top}\|_F \leq CT^{5q}\delta_T.
    \end{equation*}
    If the differences between the elements of $\Sigma$ are also at most $\delta_T$ then
    \begin{equation*}
        \max_t\|\Omega_{t,1}-\Omega_{t,2}\|_F \leq CT^{5q}\delta_T.
    \end{equation*}
    Taking $\delta_T = c_0\epsilon_TT^{-(1+5q)}$ satisfies \eqref{eq;PieceCondition}, noting that $\|\Omega_t^{-1}\|_{op} \leq T$ everywhere in the sieve and noting that a version of the above argument holds for $\beta$.
    
    There are $\mathcal{D}_T = NJ + NR + JR + KR$ elements in $\Lambda_0, A, B, E$, and each coordinate lies in the interval $[-T^q,T^q]$. Therefore the total number of grid points is
    \begin{equation*}
        \mathcal{C}_{\Lambda,T}\leq(1 + 2T^q/\delta_T)^{\mathcal{D}_T}
    \end{equation*}
    and therefore
    \begin{equation*}
        \log\mathcal{C}_{\Lambda,T} \leq \mathcal{D}_T\log(1 + CT^{1+6q}/\epsilon_T) \lesssim K\log T \lesssim T\epsilon_T^2.
    \end{equation*}
    Similarly for the elements of $\Sigma$ and $\beta$, $\log \mathcal{C}_{\Sigma,T} \lesssim T\epsilon_T^2$ and $\log \mathcal{C}_{\beta,T} \lesssim T\epsilon_T^2$. Combining the covers gives the required result.
\end{proof}

\subsection{Proof of Theorem \ref{thm;3ContractionFrobenius}}

\begin{proof}[\textit{Proof of Theorem \ref{thm;3ContractionFrobenius}}]
    To show that posterior contraction holds in Frobenius distance we need to show that 
    \begin{equation*}
        T^{-1}\sum_{t=1}^T\|\Omega_t-\Omega_{t,*}\|_F^2 + \|\beta-\beta_*\|_2 \leq Cd_{R,T}(Q_{\Theta},Q_{\Theta_*}),
    \end{equation*}
    for $C>0$ independent of $T$. After applying Cauchy-Schwarz the required result is then implied by Theorem \ref{thm;3ContractionReyni}.

    For a given $t$ the following inequality holds when $\beta = \beta_*$
    \begin{equation*}
        \|\Omega_t-\Omega_{t,*}\|_F^2 \leq \|\Omega_{t,*}^{1/2}\|_{op}^2\|R_t\|^2_F\|\Omega_{t,*}^{1/2}\|_{op}^2,
    \end{equation*}
    and therefore \eqref{eq;FrobeniusRenyiInequality} holds if for all $t$, $\|R_t\|_F^2 \leq Cd_{R,t}$. Note that we have 
    \begin{equation}
    \label{eq;ReyniHelper}
        d_{R,t} = \frac{1}{4}\sum_{s=1}^N[2\log(1+\rho_s/2) - \log(1+\rho_s)], \quad \|R_t\|_F^2 = \sum_{s=1}^N\rho_s^2,
    \end{equation}
    where $\rho_s$ are the eigenvalues of $R_t$ defined previously.
    Then 
    \begin{equation*}
        d_{R,t} = \frac{1}{4}\sum_{s=1}^N\log\left(\frac{(1+\rho_s/2)^2}{1+\rho_s}\right) = \frac{1}{4}\sum_{s=1}^N\log\left(1 + \frac{\rho_s^2}{4(1+\rho_s)}\right),
    \end{equation*}
    and applying the inequality $\log(1+x) \geq x/(1+x)$ we have 
    \begin{equation*}
        d_{R,t} \geq \frac{1}{4}\sum_{s=1}^N\frac{\rho_s^2}{(\rho_s+2)^2}.
    \end{equation*}
    Now note that by Assumption \ref{asmp;5Frob}, the eigenvalues of $R_t$ are bounded by a constant $M_1$ as $T\to \infty$, and therefore
    \begin{equation*}
        4(M_1+2)^2d_{R,t} \geq \sum_{s=1}^N\rho_s^2 = \|R_t\|_F^2.
    \end{equation*}
    
    Note when $\beta \neq \beta_*$ \eqref{eq;ReyniHelper} includes the additional term
    \begin{equation*}
        \frac{1}{2}[X_t(\beta-\beta_*)]^\top(\Omega_t+\Omega_{t,*})^{-1}[X_t(\beta-\beta_*)]
    \end{equation*}
    By Assumptions \ref{asmp;2Covariates} \& \ref{asmp;5Frob} we have that the eigenvalues of $\Omega_{t,*}$ and $\Omega_t$ are bounded above for all $t$ by $\bar\lambda$ and
    \begin{equation*}
        d_{R,T} \geq \frac{1}{8\bar\lambda}(\beta-\beta_*)^\top\left(\frac{1}{T}\sum_{t=1}^TX_t^\top X_t\right)(\beta-\beta_*)
        \geq \frac{c_X}{8\bar\lambda}\|\beta-\beta_*\|_2^2,
    \end{equation*}
    completing the proof.
\end{proof}

\subsection{Proof of Proposition \ref{prop;PredictiveBounds}}
\label{app;ProofPredictiveBounds}
\begin{proof}[Proof of Proposition~\ref{prop;PredictiveBounds}]
    In the following we use the fact that for a matrix $X$ with full column rank and smallest singular value $\gamma$, we have
    \begin{equation}
        \label{eq;Prop9Identity1}
        \|(X^\top X)^{-1}X^\top - (X^\top X + \sigma^2 I)^{-1}X^\top\|_{op} \leq \frac{\sigma^2}{\gamma^3}
    \end{equation}
    and 
    \begin{equation}
    \label{eq;Prop9Identity2}
        0 \preceq (X^\top X)^{-1} - (X^\top X + \sigma^2 I)^{-1} \preceq \frac{\sigma^2}{\gamma^2}(X^\top X)^{-1}.
    \end{equation}
    \textbf{Difference in predictive means and variances:}
    Applying the triangle inequality to difference between the predictive means implies
    \begin{equation*}
        |\mu_t - \mu_0| \leq |\mu_t -w_t^\top y_{-it}| +|\mu_0 -w_0^\top y_{-it}| + |(w_t-w_0)^\top y_{-it}|
    \end{equation*}
    for $w_t = \Lambda_{i,:,t}(\Lambda_{-i,:,t}^\top\Lambda_{-i,:,t})^{-1}\Lambda_{-i,:,t}^\top$ i.e.\ the weights of the predictive means without the prior penalty, and $w_0$ defined similarly. The inequality then holds by noting that the first and second terms are bounded by $\sigma^2\gamma^{-3}\|\Gamma_{i}\|_2\|M_t\|_{op}\|y_{-it}\|_2$ and $\sigma^2\gamma^{-3}\|\Gamma_{i}\|_2\|y_{-it}\|_2$, using \eqref{eq;Prop9Identity1} and for the final term $|(w_t-w_0)^\top y_{-it}| \leq \|(I-P_t)w_0\|_2\|(I-P_t)y_{-it}\|_2= \sqrt{c_0 - c_t}\|(I-P_t)y_{-it}\|_2$.

    The variances are such that $\sigma^2c_t - s_t \in [0,\sigma^4(c_t-1)/\gamma^2]$ and similarly for $c_0, s_0$ by \eqref{eq;Prop9Identity2}. Therefore $s_t-s_0 = -\sigma^2(c_0-c_t) - (\sigma^2c_t - s_t) + (\sigma^2c_0 - s_0)$ and the inequality follows from the triangle inequality.

    \textbf{Wasserstein bound:} The 2-Wasserstein distance between Gaussians is
    \begin{equation*}
        W_2^2(q_{-i,t},q_{-i,0}) = (\mu_t-\mu_0)^2 + (\sqrt{s_t}-\sqrt{s_0})^2.
    \end{equation*}
    Noting that $(\sqrt{s_t}-\sqrt{s_0})^2 \leq (s_t-s_0)/4\sigma^2$ gives the required bound. Convergence requires $\|(I-P_t)y_{-it}\|_2 \to 0$ in probability as $\sigma^2 \to 0$. This holds as $y_{it}$ was generated by the time-varying model.

    \textbf{KL divergence}
    The KL divergence is
    \begin{equation*}
        KL(q_{-i,t};q_{-i,0}) = \frac{1}{2}\left(\log\frac{s_0}{s_t} + \frac{s_t}{s_0} - 1\right) + \frac{(\mu_t-\mu_0)^2}{2s_0}.
    \end{equation*}
    The result follows noting that $s_t/\sigma^2 = c_t + O(\sigma^2)$ and similarly for $s_0,c_0$. Similar arguments to those stated above give the required limit. 
\end{proof}

\section{Posterior computation}
\label{app;PosteriorComputation}
Here we outline the Gibbs sampler used for posterior sampling and the accompanying parallel tempering scheme. The full sampling scheme is as follows
\begin{enumerate}
    \item For each temperature, update each element of $\Theta$.
    \item For each temperature, update each element of $\Psi$.
    \item Apply a single step of the non-reversible parallel tempering algorithm.
\end{enumerate}

\subsection{Gibbs sampler}

The Gibbs sampler deterministically scans through the following conditional updates. Throughout we use $X\mid \dots$ to denote the distribution of $X$ conditional on all the elements of $\Theta$ excluding $X$. Note that for the hyperparameters and $\Lambda_0, A, B, E$ sampling from the tempered posterior only requires replacing $\Sigma^{-1}$ with $\omega\Sigma^{-1}$. The sampler below is stated in terms of fully observed data. Throughout we denote the precision matrix for the prior of a parameter by $W_X$ e.g.\ $W_A$. Note most of these updates are simple generalisations of Gibbs steps for standard Gaussian factor models given in, e.g.\ , \citet{bhattacharya2011sparse}.

\begin{enumerate}
	\item Sample the full $K\times R$ matrix of spline coefficients, $E$. Without the constraint this update is given by
	\begin{equation*}
		E\mid \dots \sim \text{Normal}(\mu_E, V_E^{-1}),
	\end{equation*}
    where
    \begin{gather*}
        V_E^{-1}  = \sum_{t=1}^T \left(\operatorname{diag}(B^\top\eta_t)\,A^\top \Sigma^{-1}A\,\operatorname{diag}(B^\top\eta_t)\right) \otimes \left(D_{t,:}^\top D_{t,:}\right) + W_{E}, \\
        \mu_E = V_E\sum_{t=1}^T \left(\operatorname{diag}(B^\top\eta_t)\,A^\top \Sigma^{-1}(y_t - \Lambda_0\eta_t - x_t\beta)\right) \otimes D_{t,:}^\top.
    \end{gather*}
    Note here that $W_E$ is the block diagonal matrix accounting for both $\sigma_{e,r}^2$ and the linear constraints. The full conditional can then be adjusted to account for either of the constraints \eqref{eq;2SplineIdent1} or \eqref{eq;2SplineIdent2} using the method of \citep{cong2017fast}.
	\item For $r = 1,\dots, R$ sample in turn
	\begin{equation*}
		B_{:,r}\mid \dots \sim \text{Normal}(\mu_{B_{r}}, V_{B_{r}}^{-1})
	\end{equation*}
    where
    \begin{gather*}
        V_{B_{r}}^{-1} = \sum_{t=1}^T C_{tr}^2\left(\sum_{i=1}^N \sigma_i^{-2}A_{ir}^2\right)\eta_t\eta_t^\top + W_{B_r}, \\
        \mu_{B_{r}} = V_{B_{r}}\sum_{t=1}^T C_{tr}\,\eta_t\,A_{:,r}^\top \Sigma^{-1}\left(y_t - \Lambda_0\eta_t - x_t\beta - \sum_{q\neq r} C_{tq}A_{:,q}B_{:,q}^\top\eta_t\right),
    \end{gather*}
	\item For $i=1,\dots,N$ sample in turn
	\begin{equation*}
		\Gamma_i \mid \dots \sim \text{Normal}(\mu_{\Gamma_i}, V_{\Gamma_i}^{-1})
    \end{equation*}
    where
    \begin{gather*}
        V_{\Gamma_i}^{-1} = \sigma_i^{-2}\sum_{t=1}^T\,\tilde\eta_t\tilde\eta_t^\top + W_{\Gamma_i}, \\
        \mu_{\Gamma_i} = V_{\Gamma_i}\sigma_i^{-2}\sum_{t=1}^T(y_{it} - x_{it}^\top\beta)\,\tilde\eta_t,
    \end{gather*}
    where $W_{\Gamma_i}$ is a block diagonal precision matrix concatenating the precision matrices for $\Lambda_{0,i}$ and $A_{i,:}$.
    \item For $t = 1,\dots,T$ sample 
    \begin{equation*}
		\eta_t \mid \dots \sim \text{Normal}(\mu_{\eta_t}, V_{\eta_t}^{-1})
    \end{equation*}
    \begin{gather*}
        V_{\eta_t}^{-1} = \Lambda_{:,:,t}^\top\Sigma^{-1}\Lambda_{:,:,t} + I_J, \quad
        \mu_{\eta_t} = V_{\eta_t}\Lambda_{:,:,t}^\top\Sigma^{-1}(y_t - x_t\beta)
    \end{gather*}
	\item Sample the covariate coefficients.
    \begin{equation*}
		\beta \mid \dots \sim \text{Normal}(\mu_{\beta}, V_{\beta}^{-1})
    \end{equation*}
    \begin{gather*}
        V_{\beta}^{-1} = \sum_{t=1}^T x_t^\top \Sigma^{-1}x_t + W_\beta, \quad
        \mu_{\beta} = V_{\beta}\sum_{t=1}^T x_t^\top\Sigma^{-1}(y_t - \Lambda_{:,:,t}\eta_t)
    \end{gather*}
	\item For $i=1,\dots,N$ sample 
	\begin{equation*}
		\sigma_i^2\mid \dots \sim \text{inverse-Gamma}\left(2.5 + \frac{\omega T}{2},\; \frac{1.5}{(\hat\Omega_0^{-1})_{ii}} + \frac{\omega }{2}\sum_{t=1}^T \left(y_{it} - (\Lambda_{:,:,t}\eta_t)_i - x_{it}^\top\beta\right)^2\right).
	\end{equation*}
    and note that we have included the temperature $\omega$.
	\item Sample the hyperparameters, starting with $\sigma_{e,r}^2$ for $r=1,\dots,R$, as 
    \begin{equation*}
        \sigma^2_{e,r}\mid \dots \sim \text{inverse-Gamma}\left(a_e + \frac{\operatorname{rank}(Q)}{2},\; b_e + \frac{1}{2}e_r^\top Q e_r\right).
    \end{equation*}
    Then sample the hyperparameters in the shrinkage priors, as one of the following steps
    \begin{enumerate}
        \item \textbf{Multiplicative Gamma process shrinkage:} For $i=1,\dots,N$, $j=1,\dots,J$ and $r=1,\dots,R$ sample the local shrinkage parameters:
        \begin{align*}
            \psi^{\Lambda_0}_{ij}\mid \dots &\sim \text{Gamma}\left(\frac{\nu_{\Lambda_0} + 1}{2},\; \frac{\nu_{\Lambda_0} + \delta^{(J)}_j\Lambda_{0,ij}^2}{2}\right), \\
            \psi^{B}_{jr}\mid \dots &\sim \text{Gamma}\left(\frac{\nu_{B} + 1}{2},\; \frac{\nu_{B} + \delta^{(J)}_jB_{jr}^2}{2}\right), \\
            \psi^{A}_{ir}\mid \dots &\sim \text{Gamma}\left(\frac{\nu_{A} + 1}{2},\; \frac{\nu_{A} + \delta^{(R)}_rA_{ir}^2}{2}\right).
        \end{align*}
        For $j=1,\dots,J$ and then $r=1,\dots,R$ sample the global column shrinkage parameters:
        \begin{equation*}
            \upsilon^{(J)}_j\mid \dots \sim \text{Gamma}\left(a_{\Lambda_0,\min(j,2)} + \frac{(N+R)(J-j+1)}{2},\; 1 + \frac{1}{2}\sum_{k=j}^J\frac{\delta^{(J)}_k}{\upsilon^{(J)}_j}\left(\sum_{i=1}^N\psi^{\Lambda_0}_{ik}\Lambda_{0,ik}^2 + \sum_{r=1}^R\psi^{B}_{kr}B_{kr}^2\right)\right),
        \end{equation*}
        \begin{equation*}
            \upsilon^{(R)}_r\mid \dots \sim \text{Gamma}\left(a_{A,\min(r,2)} + \frac{N(R-r+1)}{2},\; 1 + \frac{1}{2}\sum_{q=r}^R\frac{\delta^{(R)}_q}{\upsilon^{(R)}_r}\sum_{i=1}^N\psi^{A}_{iq}A_{iq}^2\right).
        \end{equation*}
        \item \textbf{Dirichlet-Laplace:} For $j=1,\dots,J$ and $r = 1,\dots,R$ sample the global column shrinkage parameters
        \begin{align*}
            \delta^{(J)}_j\mid \dots &\sim \text{GIG}\left(a_J - N - R,\; 1,\; 2\Big(\sum_{i=1}^N|\Lambda_{0,ij}| + \sum_{r=1}^R|B_{jr}|\Big)\right), \\
            \delta^{(R)}_r\mid \dots &\sim \text{GIG}\left(a_R - N,\; 1,\; 2\sum_{i=1}^N|A_{ir}|\right),
        \end{align*}
        where GIG is the generalised-inverse-Gaussian distribution.
        For $i=1,\dots,N$, $j=1,\dots,J$ and $r=1,\dots,R$ sample the local shrinkage parameters conditional on the global parameters:
        \begin{align*}
            1/\psi^{\Lambda_0}_{ij}\mid \dots &\sim \text{inverse-Gaussian}\left(\delta^{(J)}_j/|\Lambda_{0,ij}|,\; 1\right), \\
            1/\psi^{B}_{jr}\mid \dots &\sim \text{inverse-Gaussian}\left(\delta^{(J)}_j/|B_{jr}|,\; 1\right), \\
            1/\psi^{A}_{ir}\mid \dots &\sim \text{inverse-Gaussian}\left(\delta^{(R)}_r/|A_{ir}|,\; 1\right).
        \end{align*}
        Note this accounts for the correction to the original Dirichlet-Laplace sampler noted by \citet{onorati2025posterior}.
    \end{enumerate}    
\end{enumerate}

\subsection{Non-reversible parallel tempering}

We use the non-reversible parallel tempering algorithm, see \citet{syed2022non} for a full introduction and description of the algorithm. In brief, the algorithm runs $L$ parallel chains, each with temperature $\omega_l$, targeting the tempered posteriors
\begin{equation*}
    \Pi_{T,\omega_l}(\Theta) \propto \exp\left(\omega_l l(\Theta;y_{1:T})\right)\Pi(\Theta),    
\end{equation*}
where $\omega_l = 1$ corresponds to sampling from the posterior and $\omega_l = 0$ corresponds to sampling from the prior. The algorithm alternates between a single scan of the Gibbs sampler for each $\omega_l$, and exchanging temperature parameters. In the standard parallel tempering algorithm these swaps are proposed at random. The non-reversible extension \citep{syed2022non} alternates between proposing to swap odd pairs, e.g.\ $(\omega_1,\omega_2)$, and even pairs, e.g.\ $(\omega_2,\omega_3)$. Swaps are then accepted or rejected pairwise with the standard Metropolis acceptance probability. We tune both the temperature ladder and calculate the global communication barrier following the approach of \citet{syed2022non}.

The above approach uses the prior distribution as the reference distribution. In practice we find that using the prior for $\Sigma$ as the reference resulted in poor mixing as for lower temperatures all the noise was absorbed by the idiosyncratic variance. To ameliorate this issue we instead use an adaptively learned reference for each $\sigma_i^2$ \citep{surjanovic2022parallel} that is the Gamma distribution moment-matched to the posterior draws for $\omega = 1$ to avoid this collapse. In all our experiments we set $L = 16$ and tune the temperature ladder $\{\omega_l\}_{l=1}^L$ such that rejection rates remain constant between pairs of temperatures.

We monitor convergence through the number of round trips, i.e.\ when a chain moves from $\omega_1$ to $\omega_L$ and back to $\omega_1$, and $\hat R$ of the time-varying mean and the idiosyncratic variances, using the threshold $\hat R > 1.1$ as a flag for non-convergence.

\section{Causal framework}
\label{app;CausalFramework}

In this section we outline the causal framework and assumptions required to infer the causal effect of a binary treatment restricted to treated units at treated time points. Define the observed treatment indicator matrix as $D_* \in \{0,1\}^{N\times T}$. Working in the potential outcomes framework \citep{rubin2005causal} we write the potential outcome for unit $i$ at time $t$ given treatment schedule $D$ as $y_{it}(D)$. Further we write
\begin{equation*}
    y_{it}^{(0)} = y_{it}(0), \quad y_{it}^{(1)} = y_{it}(D_*),
\end{equation*}
where the first term corresponds to the potential outcome for unit $i$ at time $t$ given all units receive no treatment, and the second corresponds to the potential outcome under $D_*$. In the following we outline sufficient assumptions such that the sample-level individual treatment effects, 
\begin{equation}
    \label{eq;ITE_app}
    \mathrm{ITE}_{it} = y_{it}^{(1)} - y_{it}^{(0)},
\end{equation}
and combinations thereof, e.g.\ \eqref{eq;EDR_causal_effects}, can be identified and estimated when $y_{it}^{(1)}$ is observed. 

\subsection{Assumptions}

\begin{assumption}[No interference]
    \label{Cassmp;Interference}
    For any $i$ and all $t$, and any $D, \tilde D \in \{0,1\}^{N\times T}$ such that $D_i = \tilde D_i$, 
    \begin{equation*}
        y_{it}(D) = y_{it}(\tilde D).
    \end{equation*}
\end{assumption}

\begin{assumption}[Consistency]
    \label{Cassmp;Consistency}
    For all $i$ and all $t$,
    \begin{equation*}
        y_{it} = \sum_{d\in\{0,1\}^{N\times T}}y_{it}(d)\mathds{1}(D = d).
    \end{equation*}
\end{assumption}

\begin{assumption}[No anticipation, no carry-over]
    \label{Cassmp;AnticipationCarryover}
    For all $i$ and all $t$ and any $D_i, \tilde D_i \in \{0,1\}^{T}$ such that $D_{it} = \tilde D_{it}$, then $y_{it}(D) = y_{it}(\tilde D)$.
\end{assumption}

\begin{assumption}[Strict exogeneity]
    \label{Cassmp;StrictExogeneity}
    For all $i$ and all $t$
    \begin{equation*}
        \epsilon_{it} \independent D_{it}, X_{it}, \Lambda_{it}, \eta_t
    \end{equation*}
\end{assumption}

\begin{assumption}[Independent potential outcomes]
    \label{Cassmp;IndependentPOs}
    For all $i$ and all $t$ and for any $D_1, D_2 \in \mathcal{P}(\{0,1\}^{N\times T})$, such that $D_{1,it} \neq D_{2,it}$, we have
    \begin{equation*}
        y_{it}(D_1) \independent y_{it}(D_2).
    \end{equation*}
\end{assumption}

\begin{assumption}[Functional form]
    \label{Cassmp;FunctionalForm}
    The data-generating mechanism of the untreated outcomes is given by the time-varying factor loadings model \eqref{eq;2TensorFactorModel}.
\end{assumption}

These assumptions are standard in the panel data setting, see for example \citet{xu2017generalized,arkhangelsky2024causal,schmidt2025bayesian}. Assumption \ref{Cassmp;Interference} states that a unit's potential outcomes are only affected by treatment applied to that unit. Assumption \ref{Cassmp;Consistency} states that there is only one version of each treatment matrix $D$. Assumption \ref{Cassmp;AnticipationCarryover} states that the potential outcomes for $y_{it}$ are only affected by the treatment through the treatment indicator $d_{it}$. In particular, untreated potential outcomes are not affected by future treatments, and untreated potential outcomes in previously treated units (for example under the reversible treatment scenarios considered in Section \ref{sec;7.1CF}) are not affected by past treatment. Together Assumptions \ref{Cassmp;Interference}--\ref{Cassmp;AnticipationCarryover} ensure that the potential outcomes are well defined and that the potential outcomes in \eqref{eq;ITE_app} can be replaced by observed values when these are available. Further they imply that \eqref{eq;ITE_app} is equal to 0 when $D_{*,it} = 0$.

The remaining assumptions ensure that the missing counterfactuals can be imputed given the observed data. Assumption \ref{Cassmp;StrictExogeneity} implies the error associated with a given observation is independent of the latent variables, treatment assignment and covariates. Assumption \ref{Cassmp;IndependentPOs} states that the treated and untreated potential outcomes are independent. See \citet{schmidt2025bayesian} for further discussion on this issue. This allows us to specify only a model for the untreated potential outcomes. Assumption \ref{Cassmp;FunctionalForm} is required for valid Bayesian inference, and allows the untreated potential outcomes to be drawn from the posterior predictive distribution. 

\subsection{Imputing counterfactuals}

In the following denote by $y_*,y_1,y_2$ the set of unobserved untreated potential outcomes, the set of observed untreated potential outcomes and the set of observed treated potential outcomes. Denote by $\Theta_1$ the parameters corresponding to the data-generating model for $y_1$, and similarly $\Theta_2$ the parameters for $y_2$. For convenience we drop covariates from the model. 

The joint posterior over $y_*, \Theta_1, \Theta_2$ is then
\begin{align}
    \nonumber
    \Pi_T(\Theta_1, \Theta_2,y_*\mid y_1,y_2) &\propto \Pi(\Theta_1,\Theta_2)p(y_1, y_2, y_*\mid\Theta_1,\Theta_2) \\
    \label{eq;FactorisedPosterior}
    &\propto \Pi(\Theta_1)\Pi(\Theta_2)p(y_1\mid \Theta_1)p(y_2\mid\Theta_2)p(y_*\mid\Theta_1),
\end{align}
and as this clearly factorises we can write
\begin{align*}
    \Pi_T(\Theta_1,y_*\mid y_1) &\propto \Pi(\Theta_1)p(y_1\mid \Theta_1)p(y_*\mid\Theta_1) \\
    &\propto \Pi_T(\Theta_1\mid y_1)p(y_*\mid\Theta_1).
\end{align*}
Integrating over $\Theta_1$ shows that uncertainty in $y_*$ is quantified by the posterior predictive distribution. This can then be used to impute the missing untreated counterfactuals
\begin{equation*}
    p(y_*\mid y_1) \propto \int p(y_*\mid\Theta_1)\Pi_T(\Theta_1\mid y_1)d\Theta_1.
\end{equation*}
In the above we have made two implicit assumptions: there are no shared parameters between the models for the treated and untreated outcomes, and that the priors for those parameters are independent. These assumptions, alongside assumption \ref{Cassmp;IndependentPOs}, allow us to factorise the posterior in \eqref{eq;FactorisedPosterior}. As such, when we restrict our attention to treatment effects at treated time points, we are able to ignore the model for the treated potential outcomes. 

\subsection{Assumptions for Section \ref{sec;7EDR}}

We note that the above assumptions are plausible in the applied analysis in Section \ref{sec;7EDR}. Assumption \ref{Cassmp;Interference} is feasible as there is no clear mechanism such that election day voter registration in one state would encourage or discourage voter turnout in neighbouring states. The intervention is sufficiently well defined such that Assumption \ref{Cassmp;Consistency} holds, and further it would be unlikely that voters either anticipated changes in policy in future elections or adjusted their behaviour in reaction to proposed changes satisfying Assumption \ref{Cassmp;AnticipationCarryover}. Assumptions \ref{Cassmp;StrictExogeneity} and \ref{Cassmp;FunctionalForm} are not strictly testable but do not seem unreasonable given the analysis in Section \ref{sec;7EDR}. Assumption \ref{Cassmp;IndependentPOs} is not testable or verifiable, and can only be interrogated via sensitivity analysis \citep[e.g.,][]{schmidt2025bayesian}.

\section{Simulation details}
\label{app;SimulationDetails}

\subsection{Model specification}

Throughout we fit the following models:

\textbf{Tensor (multiplicative gamma process shrinkage):} The time-varying tensor decomposed factor loadings model \eqref{eq;2TensorFactorModel} with the multiplicative Gamma process shrinkage prior as specified in Example \ref{example;MGPS}, and the integrate to zero condition on the spline parameters. For the multiplicative Gamma process shrinkage prior we specify $a_{\Lambda_0,1} = a_{A,1} = 2.1$ and $a_{\Lambda_0,2} = a_{A,2} = 3.1$ \citep{durante2017note}. In all examples we set $\nu_{\Lambda_0}=\nu_{A} = 3$ and $\nu_B = 4.2$ (See Example \ref{example;MGPS}). We also specify $\sigma_{e,r}^2 \sim \text{inverse-Gamma}(10,0.1)$. All other priors are as outlined in Section~\ref{sec;2TheModel}. 

\textbf{Tensor (Dirichlet-Laplace):} The time-varying tensor decomposed factor loadings model \eqref{eq;2TensorFactorModel} with the Dirichlet-Laplace prior as specified in Example \ref{example;DL}. We take $a_J = 1/J$ and $a_R = 1/R$. All other priors are as outlined in Section~\ref{sec;2TheModel} and for the tensor (MGPS) model.

\textbf{Standard factor models:} The standard factor models with the multiplicative Gamma process shrinkage prior and Dirichlet-Laplace prior use the same hyperpriors as specified above. 

\textbf{Factor stochastic volatility:} We implement factor stochastic volatility models that model the variance of the factors dynamically following the specification of \citet{kastner2017efficient} implemented in the \texttt{factorstochvol} \texttt{R} package \citep{hosszejni2021modeling}.

\subsection{Data-generation}
\label{app;DataGeneration}
We outline all the approaches used to generate simulated data. Throughout, unless otherwise stated, $\sigma_i^2 = 0.1$ for $i=1,\dots,N$.

\subsubsection{True low rank structure}

The data generated according to a true low-rank structure used in Section~\ref{sec;6CovEst}, and Section~\ref{sec;7.1CF} are generated as follows. For given $J,R$ the data were generated by drawing
\begin{equation*}
    \Lambda_0,A,B \overset{iid}{\sim} \text{Normal}(0,1),
\end{equation*}
and defining
\begin{equation*}
    C_{t,r} = \sin\left(\varphi_{r} + b_{r}\pi\frac{t}{T}\right), \quad \varphi_{r} \sim \text{Uniform}(0,2\pi).
\end{equation*}
The frequencies $b_{r}$ are evenly spaced on $[0.5,1.5]$ to ensure the ranks can be differentiated. The data are then generated from \eqref{eq;1TensorFactorModel_simple} with $\sigma_i^2 = 0.1$.

\subsubsection{Random walk loadings}

To generate the random walk loadings we simulate $\Lambda_1 \overset{iid}{\sim}\text{Normal}(0,1)$ and then for $t=1,\dots,T-1$,
\begin{equation*}
    \Lambda_{t+1} = \Lambda_t + 0.3\sqrt{50/T}Z_t, \quad Z_t \overset{iid}{\sim}\text{Normal}(0,1).
\end{equation*}

\subsubsection{Smooth changepoint}

Generate the baseline loadings as $\Lambda_0 \overset{iid}{\sim}\text{Normal}(0,1)$. Between time $(7/10)T$ and time $T$ the loadings for the first $N/2$ units linearly interpolate between $\Lambda_0$ and $-\Lambda_0$. The remaining units' loadings stay constant.

\subsubsection{Interpolated loadings}

The loadings are generated as 
\begin{equation*}
    \Lambda_t = (t/T)\Lambda_0 + (1 - t/T) \Lambda_1, \quad \Lambda_0,\Lambda_1 \overset{iid}{\sim}\text{Normal}(0,1).
\end{equation*}

\subsubsection{No variation}

The baseline loadings are generated as $\Lambda_0 \sim \text{Normal}(0,1)$.

\subsubsection{Low rank random walk}
Parameters are generated as
\begin{equation*}
    \Lambda_0,A,B \overset{iid}{\sim} \text{Normal}(0,1),
\end{equation*}
with the temporal mode matrix initialised at $C_{1,:} \sim \text{Normal}(0,I_R)$ and then simulated as
\begin{equation*}
    C_{t+1,:} = C_{t,:} + 0.1\sqrt{50/T}Z_t, \quad Z_t \overset{iid}{\sim}\text{Normal}(0,1).
\end{equation*}

\subsection{Counterfactual imputation}
\label{app;CFSimDetails}
\subsubsection{Treatment regime}

In Section~\ref{sec;7CF} we consider block non-reversible, block reversible, staggered and reversible treatment regimes. The number of treated units was specified in advance. The treatment assignments in each regime are defined as follows: 
\begin{itemize}
    \item \textbf{Reversible:} For each treated unit a random treatment start point is chosen uniformly on $\{1,\dots, T - L + 1\}$ where $L$ is a treatment duration period shared across units.
    \item \textbf{Block:} The final $L$ observations are considered to be treated observations.
    \item \textbf{Block reversible:} All treated units are considered treated for the same interval of length $L$. After this interval observations are considered to be untreated.
    \item \textbf{Staggered:} Each treated unit randomly begins treatment with fixed probability after $t=20$. Once a unit begins treatment the treatment cannot be reversed.
\end{itemize}

\subsubsection{Dense, sparse and nullspace regimes}

For the dense, sparse and nullspace specifications we first simulate $\Lambda_0,A,B,C$ as outlined in Section~\ref{app;DataGeneration}. For the dense case we keep these values. For the sparse case we randomly set 70\% of entries in $\Lambda_0,A$ to 0. The remaining draws are scaled by $1/\sqrt{0.3}$. The final $\Lambda_0,A$ are accepted if every unit loads on at least one factor and each factor is loaded on by at least two units and re-drawn otherwise. 

For the nullspace specification we simulate $v$ as a $J+R$ dimensional unit vector. We decompose each row of $[\Lambda_0 A]$ with respect to the random unit vector $v \in \mathbb{R}^{J+R}$. For the untreated units, we then scale the component of $[\Lambda_0 A]_i$ aligned with $v$ by 0.05. For the treated units we scale this component by 2.

\subsection{Metrics}

The following metrics are used in Section~\ref{sec;6CovEst} and Section~\ref{sec;7CF} to assess model performance. In Section~\ref{sec;6.1CovEstSim} covariance estimation is assessed by the time-averaged Frobenius distance
\begin{equation*}
    \frac{1}{T}\sum_{t=1}^T\|\Omega_{t,*}-\Omega_t\|_F.
\end{equation*}
In Section~\ref{sec;7CF} we assess fit to the observed data, and counterfactual imputation using root mean square error (RMSE)
\begin{equation*}
    \sqrt{\frac{1}{NT}\sum_{i,t}(y_{it}-\tilde y_{it})^2},
\end{equation*}
where $\tilde y_{it}$ is a realisation from the posterior predictive distribution. We also use the log score
\begin{equation*}
    -\log(f_t(y_t)),
\end{equation*}
where $f_t$ is the density function of $y_t$ at time $t$. Compared to the RMSE this explicitly accounts for accuracy in the joint predictive distribution rather than just the marginal predictive distribution.

\section{Simulation studies - additional results}
\label{app;SimulationMoreResults}

\subsection{Covariance estimation}
\label{app;cov_est}

We provide further results supporting those reported in Section~\ref{sec;6CovEst}. Table~\ref{tab:cov_est_sim_full} is an expanded version of Table~\ref{tab:cov_est_sim} containing a larger number of combinations of $(J,R)$, fit under the same conditions as reported in Section~\ref{sec;6CovEst}. Table~\ref{tab:cov_est_consistency} reports the results of Section~\ref{sec;6.2Consistency}, comparing the tensor model under both the multiplicative Gamma process shrinkage and Dirichlet-Laplace priors, for $T = 10,50,100,500$ and reporting Frobenius distances for both the correlation and covariance matrices.

\begin{table}
    \centering
    \begin{tabular}{cr|rrr}
        \hline
         & &
         Time-varying loadings & 
         Fixed loadings & Factor stochastic volatility \\
        \hline
        $(J,R)$
        & (1, 1) & 2.97 (2.30, 3.66) & 13.26 (12.93, 13.63) & 10.16 ( 9.64, 10.77) \\
        & (1, 2) & 2.81 (2.07, 3.60) &  6.43 ( 6.03, 7.10) &  6.15 ( 5.69, 6.99) \\
        & (1, 3) & 2.73 (1.98, 4.13) & 12.78 (12.46, 13.26) & 11.9 (11.33, 12.52) \\
        & (1, 4) & 3.15 (2.45, 3.91) & 14.27 (14.05, 14.57) & 11.71 (11.15, 12.31) \\
        & (1, 5) & 2.17 (1.74, 2.71) & 15.23 (14.97, 15.56) & 13.97 (13.56, 14.46) \\
        & (2, 1) & 2.53 (1.60, 4.17) &  3.54 ( 2.90,  4.37) & 3.93 (3.29, 4.87) \\
        & (2, 2) & 3.52 (2.76, 4.46) & 10.74 (10.48, 11.22) & 9.48 (8.39, 10.81) \\
        & (2, 3) & 2.90 (2.23, 3.96) & 11.40 (11.09, 11.77) & 11.03 (10.44, 11.83) \\
        & (2, 4) & 2.57 (1.80, 3.75) & 10.12 ( 9.96, 10.44) & 10.04 (9.53, 10.67) \\
        & (2, 5) & 4.35 (2.39, 5.34) & 12.27 (12.00, 12.75) & 11.85 (11.43, 12.40) \\
        & (3, 1) & 2.81 (2.03, 3.91) &  8.93 ( 8.59,  9.39) & 9.10 (8.55, 9.74) \\
        & (3, 2) & 2.70 (1.92, 3.74) &  8.66 ( 8.44,  8.86) & 8.61 (8.08, 9.34) \\
        & (3, 3) & 3.10 (2.33, 3.91) &  9.17 ( 8.95,  9.51) & 8.68 (8.18, 9.35) \\
        & (3, 4) & 2.79 (2.05, 3.74) & 10.81 (10.70, 11.00) & 8.25 (7.60, 8.96) \\
        & (3, 5) & 2.88 (2.20, 3.86) &  7.38 ( 7.20,  7.71) & 7.50 (6.98, 8.28) \\
        & (4, 1) & 3.08 (2.21, 4.09) &  5.14 ( 4.74,  5.59) & 6.11 (5.30, 7.27) \\
        & (4, 2) & 3.01 (2.23, 3.82) &  7.83 ( 7.58,  8.45) & 6.86 (6.22, 7.85) \\
        & (4, 3) & 3.09 (2.43, 3.88) &  7.66 ( 7.48,  7.97) & 7.78 (7.26, 8.52) \\
        & (4, 4) & 3.10 (2.39, 4.12) &  6.99 ( 6.77,  7.26) & 6.88 (6.37, 7.54) \\
        & (4, 5) & 3.97 (3.06, 4.92) &  7.85 ( 7.42,  8.29) & 8.32 (7.56, 9.20) \\
        & (5, 1) & 2.83 (2.09, 3.63) &  4.86 ( 4.49,  5.52) & 4.85 (4.14, 5.76) \\
        & (5, 2) & 3.31 (2.60, 4.35) &  6.96 ( 6.65,  7.30) & 7.29 (6.77, 7.94) \\
        & (5, 3) & 3.72 (2.87, 4.66) &  7.77 ( 7.49,  8.16) & 7.78 (7.19, 8.43) \\
        & (5, 4) & 3.25 (2.36, 4.01) &  6.78 ( 6.55,  7.04) & 7.88 (7.23, 8.69) \\
        & (5, 5) & 3.17 (2.54, 4.00) &  8.89 ( 8.72,  9.10) & 9.16 (8.78, 9.67) \\
        \hline 
        DGP 
        & Interpolated 
        & 3.73 (2.89, 5.01) & 7.59 (7.30, 7.94) & 7.35 (6.90, 7.96) \\
        & Smooth changepoint 
        & 3.05 (2.35, 3.88) & 5.99 (5.33, 6.63) & 6.22 (5.25, 7.26) \\
        & No variation 
        & 2.58 (1.60, 4.02) & 2.29 (1.56, 3.20) & 3.47 (2.40, 5.50) \\
        & Random walk $C$ 
        & 4.01 (3.42, 4.86) & 4.74 (4.14, 5.55) & 5.59 (4.74, 6.53) \\
        & Random walk $\Lambda$ 
        & 6.48 (5.80, 7.16) & 8.27 (8.03, 8.64) & 8.78 (8.37, 9.29) \\
    \end{tabular}
    \caption{Time-averaged Frobenius distances between the true time-varying covariance matrices and the inferred covariance matrices for the time-varying factor loadings, standard factor loadings and factor stochastic volatility models. Median values with 95\% credible intervals in brackets. Top: Data generated according to \eqref{eq;2TensorFactorModel} with the given values of $J$ and $R$. Bottom: Data generated according to the data-generating processes described in Appendix~\ref{app;DataGeneration}.}
    \label{tab:cov_est_sim_full}
\end{table}

\begin{table}
    \centering
    \begin{tabular}{c|cc}
        \hline
         $T$ & Time-varying loadings & Fixed loadings \\
        \hline
        \textbf{Correlation} \\
        10  & 09.10 (07.07, 11.87) & 11.94 (11.23, 13.41) \\
        50  & 03.71 (02.64, 04.98) & 10.53 (10.28, 10.99)  \\
        100 & 02.90 (02.10, 04.06) & 10.34 (10.13, 10.54)  \\
        500 & 01.33 (00.99, 01.68) & 10.25 (10.15, 10.36)  \\
        \hline
        \textbf{Covariance} \\
        10  & 318.44 (167.90, 815.02) & 225.55 (181.82, 389.45)  \\
        50  & 087.21 (060.56, 142.94) & 185.74 (170.08, 223.99)  \\
        100 & 068.88 (047.81, 122.65) & 167.22 (163.25, 182.67)  \\
        500 & 033.53 (023.17, 045.71) & 164.38 (162.40, 166.83) \\
    \end{tabular}
    \caption{Posterior root mean squared errors with 95\% credible intervals for the covariance and correlation matrices estimated in Section~\ref{sec;6.2Consistency} under the time-varying loadings model and the standard factor model.}
    \label{tab:cov_est_consistency}
\end{table}

\subsection{Counterfactual imputation - true low rank structure}

We provide further tables extending the results of Section~\ref{sec;7.1CF}, repeating the analysis of Table~\ref{tab:CF_true_low_rank} under different conditions, with the time-varying tensor loading model and standard factor model each with both the multiplicative Gamma process shrinkage and Dirichlet-Laplace priors. Table~\ref{tab:supp_CFblock} shows the results under the block treatment regime, with 20 or 50 treated time points and 5 or 10 treated units. Table~\ref{tab:supp_CFblockonoff} shows the reversible block treatment regime with 20 or 50 treated time points, 5 or 10 treated units, and ending at $T-20$ and $T-40$. Table~\ref{tab:supp_CFstaggered} shows the staggered treatment regime for 5 and 10 treated units. Table~\ref{tab:supp_CFonoff} shows the reversible treatment regime with 20 and 50 treated times per unit and for 5 and 10 treated units. 

In each scenario, under the choice of multiplicative Gamma process shrinkage and Dirichlet-Laplace prior only has a small impact on the results for each of the models. In each scenario the nullspace setting sees the highest benefit of using the time-varying loadings model. Further, this benefit is most pronounced in the reversible and non-reversible block treatment scenarios.

\begin{table}
\centering
\resizebox{\textwidth}{!}{%
\begin{tabular}{lll|cccccccccc}
\hline
 &  &  & \multicolumn{2}{c}{Time-varying (MGPS)} & \multicolumn{2}{c}{Time-varying (DL)} & \multicolumn{2}{c}{Fixed (MGPS)} & \multicolumn{2}{c}{Fixed (DL)} & \multicolumn{2}{c}{} \\
Design & Setting & $n$ & RMSE & Log score & RMSE & Log score & RMSE & Log score & RMSE & Log score & $c_0$ & $\bar c_t$ \\
\hline
$L = 20$ & Dense & 5 & 0.23 (0.19, 0.27) & -0.51 & 0.22 (0.18, 0.26) & -0.54 & 0.24 (0.20, 0.28) & -0.43 & 0.24 (0.20, 0.29) & -0.43 & 1.60 & 1.23 \\
 &  & 10 & 0.27 (0.24, 0.31) & -0.37 & 0.26 (0.23, 0.30) & -0.40 & 0.29 (0.25, 0.32) & -0.27 & 0.29 (0.26, 0.33) & -0.25 & 1.92 & 1.35 \\
 & Sparse & 5 & 0.39 (0.34, 0.46) & 0.08 & 0.39 (0.33, 0.45) & 0.08 & 0.40 (0.35, 0.46) & 0.18 & 0.40 (0.35, 0.46) & 0.18 & 1.51 & 1.08 \\
 &  & 10 & 0.33 (0.29, 0.37) & -0.23 & 0.32 (0.29, 0.36) & -0.24 & 0.36 (0.32, 0.41) & -0.06 & 0.36 (0.32, 0.40) & -0.05 & 2.89 & 1.53 \\
 & Nullspace & 5 & 0.31 (0.23, 0.41) & -0.46 & 0.30 (0.23, 0.40) & -0.48 & 0.83 (0.64, 1.03) & 0.09 & 0.82 (0.63, 1.01) & 0.07 & 195.13 & 2.06 \\
 &  & 10 & 0.31 (0.24, 0.40) & -0.53 & 0.29 (0.23, 0.38) & -0.55 & 0.79 (0.63, 0.97) & -0.21 & 0.78 (0.61, 0.97) & -0.15 & 326.63 & 2.52 \\
\hline
$L = 50$ & Dense & 5 & 0.39 (0.30, 0.54) & -0.10 & 0.39 (0.30, 0.52) & -0.07 & 0.41 (0.33, 0.51) & 0.08 & 0.41 (0.34, 0.51)$^\dagger$ & 0.11$^\dagger$ & 1.81 & 1.25 \\
 &  & 10 & 0.48 (0.37, 0.61) & 0.20 & 0.46 (0.35, 0.59) & 0.13 & 0.49 (0.41, 0.63) & 0.04 & 0.54 (0.44, 0.67) & 0.23 & 3.31 & 1.28 \\
 & Sparse & 5 & 0.43 (0.35, 0.55) & 0.01 & 0.42 (0.34, 0.55) & -0.01 & 0.46 (0.39, 0.56) & 0.19 & 0.46 (0.37, 0.58) & 0.19 & 1.51 & 1.18 \\
 &  & 10 & 0.46 (0.39, 0.54) & 0.14 & 0.44 (0.38, 0.53) & 0.08 & 0.48 (0.42, 0.55) & 0.28 & 0.47 (0.41, 0.53) & 0.31 & 3.08 & 1.42 \\
 & Nullspace & 5 & 0.44 (0.34, 0.65) & -0.13 & 0.44 (0.33, 0.63) & -0.15 & 1.03 (0.75, 1.46)$^\dagger$ & 0.22$^\dagger$ & 1.06 (0.77, 1.82)$^\dagger$ & 0.27$^\dagger$ & 195.13 & 2.24 \\
 &  & 10 & 0.42 (0.33, 0.57) & -0.20 & 0.41 (0.32, 0.57) & -0.28 & 0.88 (0.69, 1.08)$^\dagger$ & 0.03$^\dagger$ & 1.18 (0.89, 1.50)$^\dagger$ & 1.80$^\dagger$ & 326.63 & 2.66 \\
\hline
\end{tabular}
}
\caption{\textbf{Block treatment:} Counterfactual imputation results under the block treatment regime data generated given time-varying loadings. Units are treated for the last $L$ periods with $n=5,10$ treated units. Posterior median RMSE is reported with 95\% credible intervals. $c_0$ and $\bar c_t$ are the constants from Section~\ref{sec;4OtherApproaches}. $^\dagger$: denotes instances where the MCMC was flagged for non-convergence.}
\label{tab:supp_CFblock}
\end{table}

\begin{table}
\centering
\resizebox{\textwidth}{!}{%
\begin{tabular}{lll|cccccccccccc}
\hline
 &  &  & \multicolumn{2}{c}{Time-varying (MGPS)} & \multicolumn{2}{c}{Time-varying (DL)} & \multicolumn{2}{c}{Fixed (MGPS)} & \multicolumn{2}{c}{Fixed (DL)} & \multicolumn{2}{c}{} \\
Design & Setting & $n$ & RMSE & Log score & RMSE & Log score & RMSE & Log score & RMSE & Log score & $c_0$ & $\bar c_t$ \\
\hline
$L = 20$, ends $T - 40$ & Dense & 5 & 0.20 (0.17, 0.22) & -0.66 & 0.19 (0.17, 0.22) & -0.68 & 0.21 (0.18, 0.24) & -0.59 & 0.21 (0.18, 0.24) & -0.59 & 1.48 & 1.20 \\
 &  & 10 & 0.20 (0.18, 0.23) & -0.67 & 0.20 (0.18, 0.22) & -0.68 & 0.25 (0.22, 0.28) & -0.54 & 0.25 (0.22, 0.28) & -0.54 & 3.08 & 1.61 \\
 & Sparse & 5 & 0.26 (0.22, 0.30) & -0.40 & 0.26 (0.22, 0.30) & -0.41 & 0.28 (0.24, 0.33) & -0.35 & 0.28 (0.24, 0.32) & -0.35 & 1.41 & 1.14 \\
 &  & 10 & 0.25 (0.22, 0.28) & -0.50 & 0.24 (0.22, 0.27) & -0.51 & 0.28 (0.25, 0.32) & -0.37 & 0.28 (0.25, 0.32) & -0.37 & 72.59 & 1.70 \\
 & Nullspace & 5 & 0.25 (0.21, 0.31) & -0.60 & 0.25 (0.20, 0.31) & -0.62 & 0.63 (0.47, 0.84) & -0.29 & 0.64 (0.45, 0.87) & -0.29 & 195.13 & 2.72 \\
 &  & 10 & 0.28 (0.22, 0.33) & -0.66 & 0.27 (0.22, 0.33) & -0.68 & 0.68 (0.52, 0.89) & -0.40 & 0.65 (0.48, 0.83) & -0.41 & 326.63 & 3.92 \\
\hline
$L = 20$, ends $T - 20$ & Dense & 5 & 0.23 (0.20, 0.27) & -0.51 & 0.23 (0.20, 0.26) & -0.53 & 0.26 (0.22, 0.30) & -0.42 & 0.26 (0.22, 0.30) & -0.42 & 1.85 & 1.31 \\
 &  & 10 & 0.24 (0.21, 0.26) & -0.49 & 0.23 (0.21, 0.26) & -0.50 & 0.26 (0.24, 0.29) & -0.39 & 0.26 (0.24, 0.29) & -0.39 & 1.73 & 1.22 \\
 & Sparse & 5 & 0.21 (0.18, 0.25) & -0.61 & 0.21 (0.18, 0.24) & -0.63 & 0.24 (0.21, 0.28) & -0.48 & 0.24 (0.21, 0.28) & -0.48 & 2.61 & 1.44 \\
 &  & 10 & 0.28 (0.25, 0.31) & -0.36 & 0.28 (0.25, 0.31) & -0.37 & 0.31 (0.28, 0.35) & -0.25 & 0.31 (0.28, 0.35) & -0.26 & 1.55 & 1.20 \\
 & Nullspace & 5 & 0.24 (0.19, 0.30) & -0.61 & 0.24 (0.19, 0.30) & -0.63 & 0.64 (0.46, 0.86) & -0.33 & 0.63 (0.44, 0.86) & -0.33 & 195.13 & 2.21 \\
 &  & 10 & 0.24 (0.20, 0.30) & -0.68 & 0.24 (0.20, 0.29) & -0.70 & 0.60 (0.44, 0.81) & -0.53 & 0.65 (0.47, 0.89) & -0.48 & 326.63 & 2.38 \\
\hline
$L = 50$, ends $T - 40$ & Dense & 5 & 0.31 (0.27, 0.36) & -0.24 & 0.30 (0.26, 0.36) & -0.26 & 0.33 (0.29, 0.39) & -0.18 & 0.34 (0.29, 0.39)$^\dagger$ & -0.17$^\dagger$ & 1.54 & 1.18 \\
 &  & 10 & 0.33 (0.30, 0.38) & -0.18 & 0.33 (0.29, 0.37) & -0.20 & 0.39 (0.35, 0.43) & -0.07 & 0.38 (0.35, 0.43) & -0.06 & 1.81 & 1.26 \\
 & Sparse & 5 & 0.36 (0.32, 0.42) & -0.06 & 0.36 (0.32, 0.41) & -0.07 & 0.42 (0.37, 0.48) & 0.13 & 0.43 (0.38, 0.50) & 0.18 & 1.39 & 1.11 \\
 &  & 10 & 0.36 (0.33, 0.41) & -0.11 & 0.36 (0.33, 0.40) & -0.13 & 0.40 (0.36, 0.44) & -0.03 & 0.40 (0.36, 0.45) & -0.00 & 2.18 & 1.37 \\
 & Nullspace & 5 & 0.40 (0.34, 0.49) & -0.14 & 0.39 (0.34, 0.48) & -0.15 & 0.80 (0.68, 0.96) & 0.25 & 0.79 (0.67, 0.94) & 0.25 & 195.13 & 2.85 \\
 &  & 10 & 0.41 (0.36, 0.49) & -0.21 & 0.41 (0.35, 0.49) & -0.23 & 0.80 (0.66, 0.99) & 0.05 & 0.81 (0.67, 1.00) & 0.00 & 326.63 & 3.96 \\
\hline
$L = 50$, ends $T - 20$ & Dense & 5 & 0.28 (0.25, 0.33) & -0.32 & 0.28 (0.24, 0.32) & -0.34 & 0.32 (0.28, 0.37) & -0.21 & 0.32 (0.28, 0.37) & -0.19 & 1.85 & 1.33 \\
 &  & 10 & 0.29 (0.26, 0.33) & -0.33 & 0.29 (0.26, 0.32) & -0.35 & 0.36 (0.33, 0.40) & -0.11 & 0.39 (0.36, 0.42) & 0.08 & 3.05 & 1.60 \\
 & Sparse & 5 & 0.29 (0.26, 0.33) & -0.28 & 0.29 (0.26, 0.33) & -0.30 & 0.31 (0.28, 0.35) & -0.19 & 0.31 (0.28, 0.35) & -0.19 & 1.68 & 1.15 \\
 &  & 10 & 0.36 (0.34, 0.40) & -0.15 & 0.36 (0.33, 0.39) & -0.16 & 0.38 (0.35, 0.41) & -0.07 & 0.38 (0.35, 0.41) & -0.08 & 6.23 & 1.54 \\
 & Nullspace & 5 & 0.33 (0.28, 0.40) & -0.36 & 0.32 (0.27, 0.40) & -0.38 & 1.00 (0.80, 1.22) & 0.16 & 1.09 (0.89, 1.32) & 0.91 & 195.13 & 2.55 \\
 &  & 10 & 0.33 (0.29, 0.39) & -0.44 & 0.32 (0.28, 0.39) & -0.46 & 0.92 (0.73, 1.11) & -0.07 & 0.89 (0.72, 1.11) & -0.00 & 326.63 & 3.38 \\
\hline
\end{tabular}
}
\caption{\textbf{Block reversible treatment:} Counterfactual imputation results under the block reversible treatment regime data generated given time-varying loadings. Units are treated for the last $L$ periods with $n=5,10$ treated units. Posterior median RMSE is reported with 95\% credible intervals. $c_0$ and $\bar c_t$ are the constants from Section~\ref{sec;4OtherApproaches}. $^\dagger$: denotes instances where the MCMC was flagged for non-convergence.}
\label{tab:supp_CFblockonoff}
\end{table}

\begin{table}
\centering
\resizebox{\textwidth}{!}{%
\begin{tabular}{ll|cccccccccccc}
\hline
 &  & \multicolumn{2}{c}{Time-varying (MGPS)} & \multicolumn{2}{c}{Time-varying (DL)} & \multicolumn{2}{c}{Fixed (MGPS)} & \multicolumn{2}{c}{Fixed (DL)} & \multicolumn{2}{c}{} \\
Setting & $n$ & RMSE & Log score & RMSE & Log score & RMSE & Log score & RMSE & Log score & $c_0$ & $\bar c_t$ \\
\hline
Dense & 5 & 0.25 (0.19, 0.33) & -0.30 & 0.24 (0.19, 0.32) & -0.32 & 0.28 (0.22, 0.37) & -0.20 & 0.29 (0.22, 0.37) & -0.19 & 1.58 & 1.20 \\
 & 10 & 0.47 (0.38, 0.58) & 0.36 & 0.45 (0.37, 0.56) & 0.27 & 0.45 (0.39, 0.53) & 0.53 & 0.46 (0.39, 0.54) & 0.56 & 2.23 & 1.61 \\
\hline
Sparse & 5 & 0.40 (0.30, 0.55) & 0.24 & 0.39 (0.30, 0.54) & 0.24 & 0.39 (0.30, 0.53) & 0.20 & 0.39 (0.30, 0.54) & 0.20 & 1.12 & 1.07 \\
 & 10 & 0.42 (0.36, 0.51) & 0.05 & 0.41 (0.36, 0.49) & 0.06 & 0.42 (0.36, 0.50)$^\dagger$ & 0.07$^\dagger$ & 0.43 (0.38, 0.51)$^\dagger$ & 0.13$^\dagger$ & 1.85 & 1.28 \\
\hline
Nullspace & 5 & 0.25 (0.19, 0.33) & -0.41 & 0.24 (0.18, 0.32) & -0.45 & 0.34 (0.24, 0.53) & -0.26 & 0.35 (0.24, 0.54) & -0.25 & 188.08 & 1.86 \\
 & 10 & 0.26 (0.20, 0.36) & -0.46 & 0.24 (0.20, 0.33) & -0.50 & 0.30 (0.23, 0.49) & -0.39 & 0.35 (0.25, 0.57) & -0.29 & 326.52 & 2.60 \\
\hline
\end{tabular}
}
\caption{\textbf{Staggered treatment:} Counterfactual imputation results under the staggered treatment regime data generated given time-varying loadings. Units are treated for the last $L$ periods with $n=5,10$ treated units. Posterior median RMSE is reported with 95\% credible intervals. $c_0$ and $\bar c_t$ are the constants from Section~\ref{sec;4OtherApproaches}. $^\dagger$: denotes instances where the MCMC was flagged for non-convergence.}
\label{tab:supp_CFstaggered}
\end{table}

\begin{table}
\centering
\resizebox{\textwidth}{!}{%
\begin{tabular}{lll|cccccccccccc}
\hline
 &  &  & \multicolumn{2}{c}{Time-varying (MGPS)} & \multicolumn{2}{c}{Time-varying (DL)} & \multicolumn{2}{c}{Fixed (MGPS)} & \multicolumn{2}{c}{Fixed (DL)} & \multicolumn{2}{c}{} \\
Design & Setting & $n$ & RMSE & Log score & RMSE & Log score & RMSE & Log score & RMSE & Log score & $c_0$ & $\bar c_t$ \\
\hline
$L = 20$ & Dense & 5 & 0.24 (0.21, 0.29) & -0.46 & 0.24 (0.21, 0.28) & -0.47 & 0.27 (0.23, 0.32) & -0.33 & 0.29 (0.25, 0.34) & -0.25 & 1.98 & 1.54 \\
 &  & 10 & 0.25 (0.22, 0.28) & -0.47 & 0.24 (0.22, 0.27) & -0.48 & 0.28 (0.25, 0.31) & -0.35 & 0.29 (0.26, 0.32) & -0.30 & 2.27 & 1.43 \\
 & Sparse & 5 & 0.23 (0.20, 0.27) & -0.53 & 0.23 (0.19, 0.26) & -0.54 & 0.26 (0.22, 0.30) & -0.42 & 0.26 (0.22, 0.30) & -0.42 & 3.98 & 1.55 \\
 &  & 10 & 0.27 (0.24, 0.30) & -0.41 & 0.26 (0.23, 0.29) & -0.42 & 0.32 (0.28, 0.35) & -0.22 & 0.32 (0.29, 0.36) & -0.17 & 3.53 & 1.40 \\
 & Nullspace & 5 & 0.25 (0.21, 0.29) & -0.43 & 0.25 (0.21, 0.29) & -0.44 & 0.29 (0.24, 0.34) & -0.31 & 0.29 (0.25, 0.34) & -0.29 & 195.13 & 2.62 \\
 &  & 10 & 0.23 (0.21, 0.26) & -0.53 & 0.23 (0.20, 0.26) & -0.54 & 0.26 (0.24, 0.29) & -0.39 & 0.26 (0.24, 0.29) & -0.37 & 326.63 & 3.73 \\
\hline
$L = 50$ & Dense & 5 & 0.35 (0.30, 0.41) & -0.13 & 0.34 (0.30, 0.41) & -0.15 & 0.42 (0.37, 0.49) & 0.06 & 0.43 (0.37, 0.50) & 0.09 & 1.70 & 1.14 \\
 &  & 10 & 0.33 (0.30, 0.38) & -0.19 & 0.33 (0.29, 0.37) & -0.21 & 0.37 (0.34, 0.41) & -0.08 & 0.38 (0.35, 0.43) & -0.05 & 2.50 & 1.40 \\
 & Sparse & 5 & 0.37 (0.32, 0.43) & -0.06 & 0.37 (0.32, 0.42) & -0.06 & 0.40 (0.35, 0.45) & 0.00 & 0.39 (0.35, 0.44) & -0.00 & 1.95 & 1.24 \\
 &  & 10 & 0.40 (0.36, 0.46) & -0.03 & 0.40 (0.35, 0.45) & -0.03 & 0.48 (0.44, 0.53) & 0.30 & 0.47 (0.43, 0.53) & 0.31 & 9.91 & 1.69 \\
 & Nullspace & 5 & 0.42 (0.35, 0.51) & -0.01 & 0.41 (0.34, 0.50) & -0.03 & 0.60 (0.50, 0.73) & 0.33 & 0.61 (0.51, 0.74) & 0.34 & 195.13 & 2.72 \\
 &  & 10 & 0.44 (0.39, 0.51) & 0.02 & 0.44 (0.39, 0.50) & 0.01 & 0.56 (0.49, 0.66) & 0.14 & 0.56 (0.49, 0.67) & 0.15 & 326.63 & 3.58 \\
\hline
\end{tabular}
}
\caption{\textbf{Reversible treatment:} Counterfactual imputation results under the reversible treatment regime data generated given time-varying loadings. Units are treated for the last $L$ periods with $n=5,10$ treated units. Posterior median RMSE is reported with 95\% credible intervals. $c_0$ and $\bar c_t$ are the constants from Section~\ref{sec;4OtherApproaches}. $^\dagger$: denotes instances where the MCMC was flagged for non-convergence.}
\label{tab:supp_CFonoff}
\end{table}

\section{Additional details for the Election day registration example}
\label{app;EDR}
\begin{figure}
    \centering
    \includegraphics[width=\linewidth]{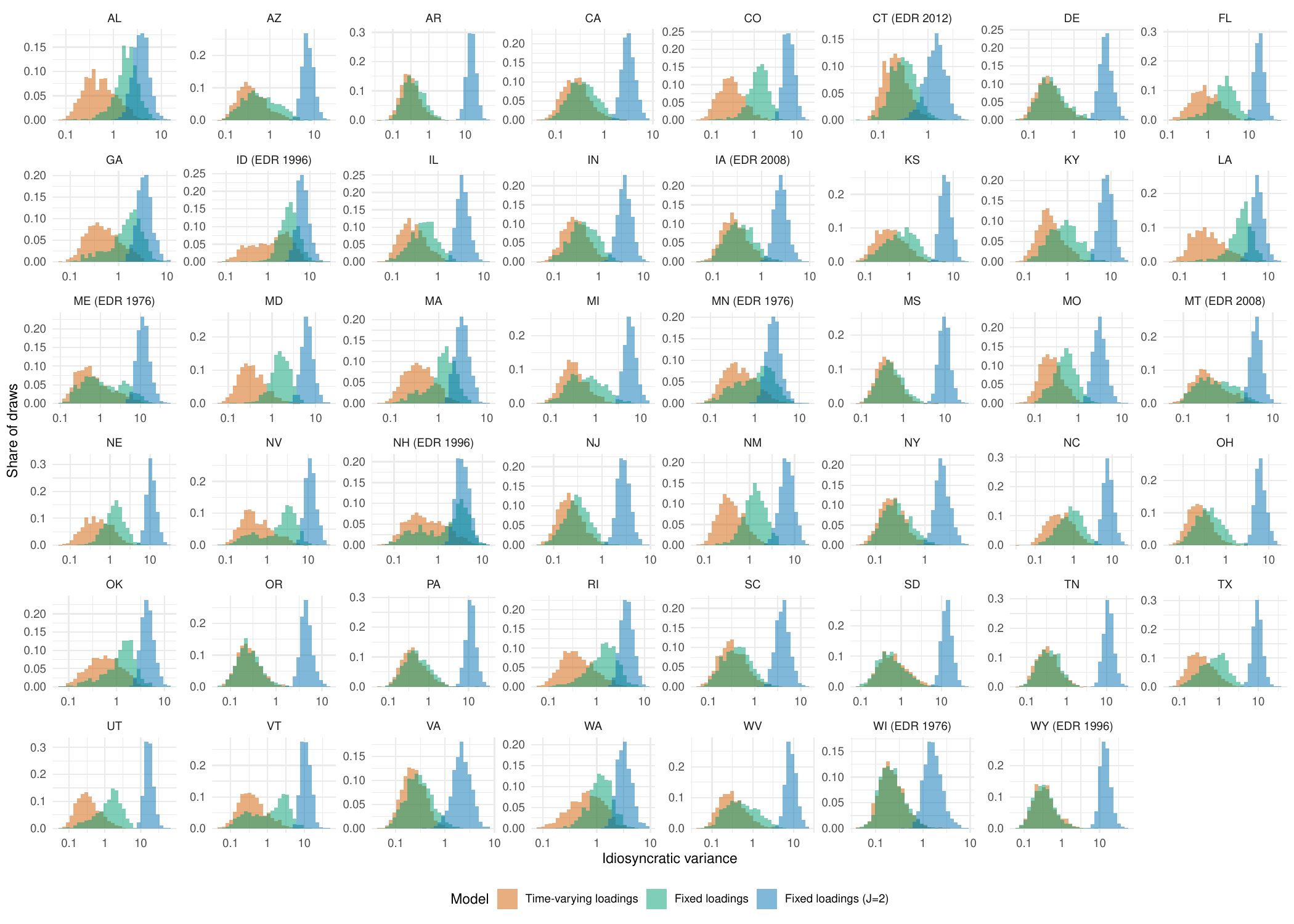}
    \caption{Plot of $\sigma_i^2$ for each of the states in Section~\ref{sec;7EDR} for the time-varying model, the factor model and the factor model with $J=2$.}
    \label{fig:EDR_variances}
\end{figure}

\begin{figure}
    \centering
    \includegraphics[width=\linewidth]{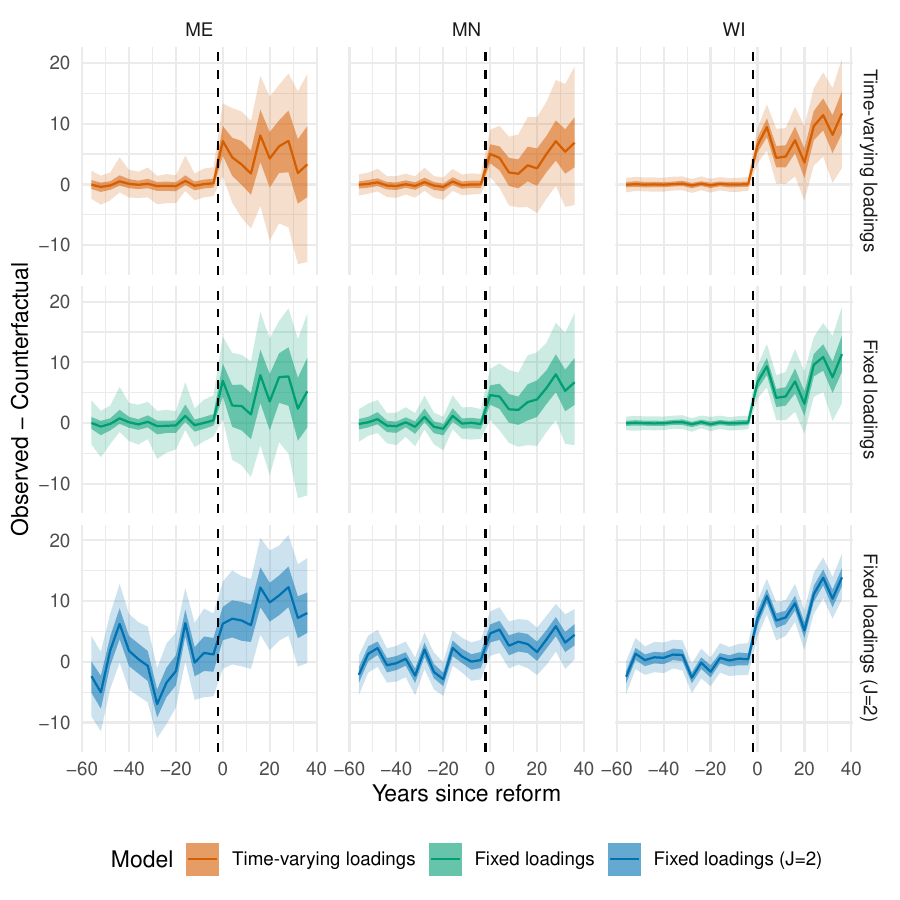}
    \caption{Differences between observed voter turnout and inferred voter turnout for the states treated in 1976, namely Maine, Minnesota and Wisconsin. The dashed line indicates 1976 when election day registration was implemented. Before this line the trajectory provides a measure of model fit. After the line the trajectory is the estimate of the individual treatment effects. The models are the time-varying loadings and standard factor models with the multiplicative Gamma process prior and the factor model with $J=2$.}
    \label{fig:EDR_CF_supp1}
\end{figure}

\begin{figure}
    \centering
    \includegraphics[width=\linewidth]{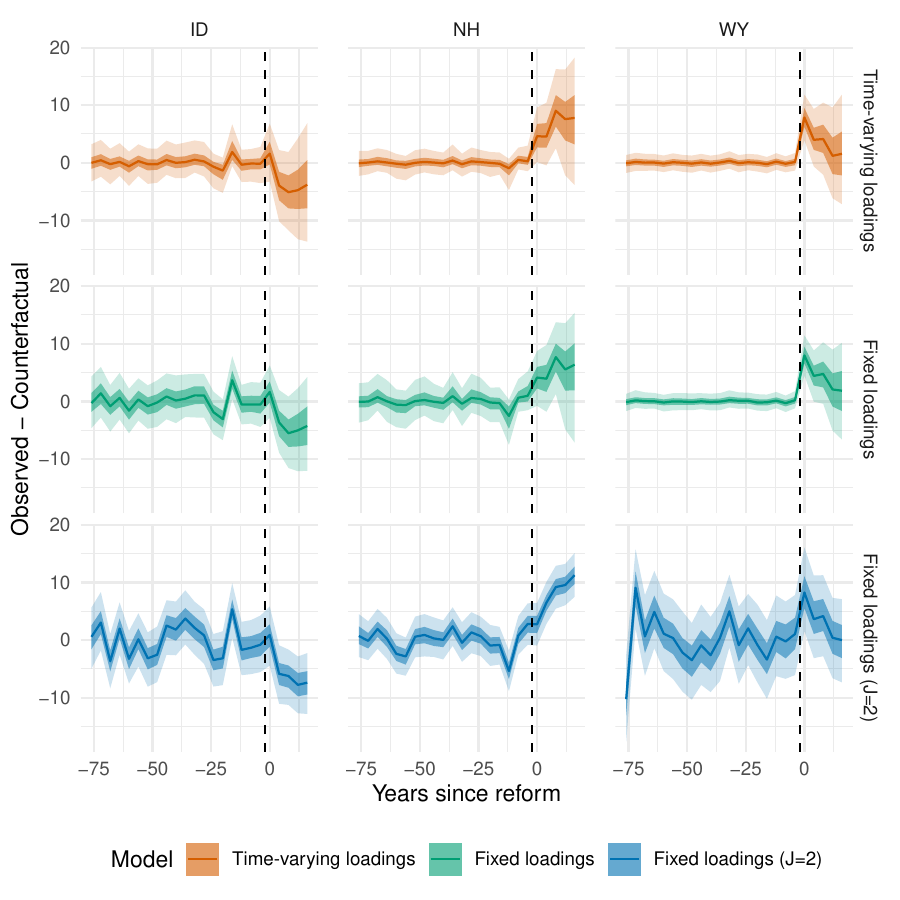}
    \caption{Differences between observed voter turnout and inferred voter turnout for the states treated in 1996, namely Idaho, New Hampshire, and Wyoming. The dashed line indicates 1996 when election day registration was implemented. Before this line the trajectory provides a measure of model fit. After the line the trajectory is the estimate of the individual treatment effects. The models are the time-varying loadings and standard factor models with the multiplicative Gamma process prior and the factor model with $J=2$.}
    \label{fig:EDR_CF_supp2}
\end{figure}

\begin{figure}
    \centering
    \includegraphics[width=\linewidth]{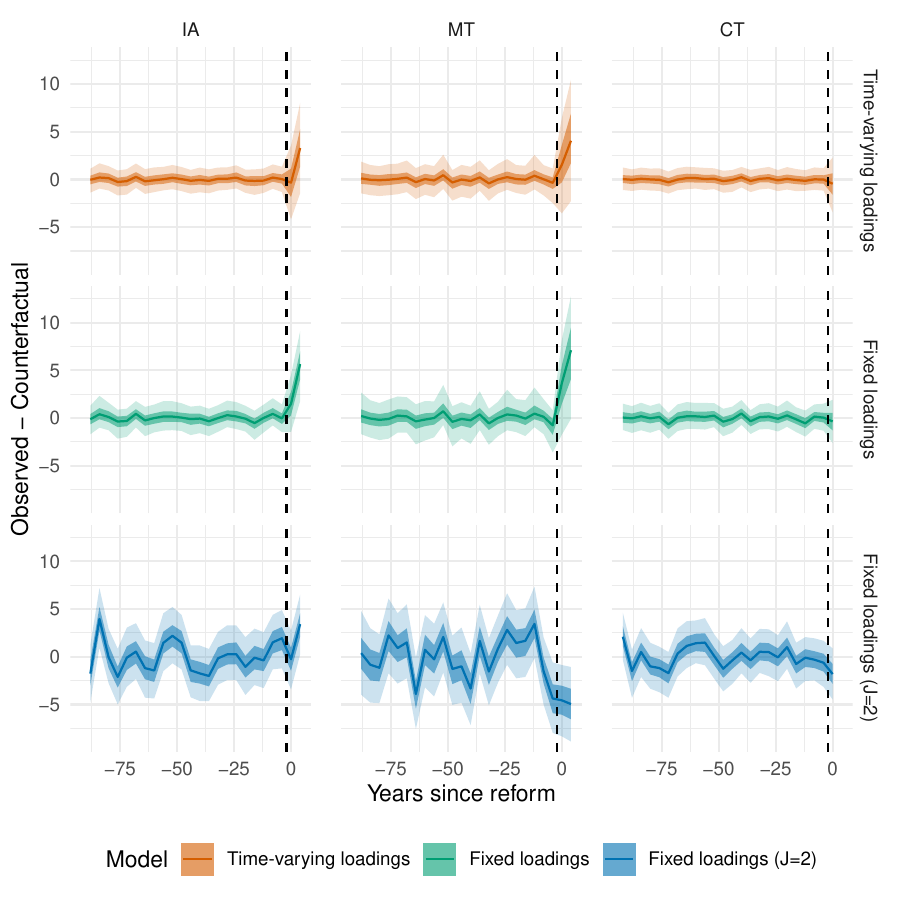}
    \caption{Differences between observed voter turnout and inferred voter turnout for the states treated in 21\textsuperscript{st} Century, namely Iowa, Montana and Connecticut. The dashed line indicates when election day registration was implemented. Before this line the trajectory provides a measure of model fit. After the line the trajectory is the estimate of the individual treatment effects. The models are the time-varying loadings and standard factor models with the multiplicative Gamma process prior and the factor model with $J=2$.}
    \label{fig:EDR_CF_supp3}
\end{figure}

We report additional results from the example in Section~\ref{sec;7EDR}. Table~\ref{tab:edr_supp} shows an extended version of Table~\ref{tab:edr} with  results for all treated states. Figure~\ref{fig:EDR_variances} shows posterior plots for $\sigma_i^2$ in all states. Note that the estimates are larger under the $J=2$ model. Figure~\ref{fig:EDR_CF_supp1}, Figure~\ref{fig:EDR_CF_supp2} and Figure~\ref{fig:EDR_CF_supp3} show inferred trajectories for all treated states with the dashed line indicating the implementation date of election day registration policies. Fit in the pre-treatment period is a measure of model fit; fit in the post-treatment period provides the estimates of individual treatment effects.

\begin{table}
\centering
\resizebox{\textwidth}{!}{%
\begin{tabular}{ll|cccc}
\hline
State & Model & RMSE & Log score & Cumulative effect & Average effect \\
\hline
ME (1976) & Time-varying loadings & 1.06 (0.53, 3.37) & 0.99 & 49.80 (-51.79, 131.92) & 4.98 (-5.18, 13.19) \\
 & Fixed loadings & 1.50 (0.59, 4.39) & 1.24 & 49.44 (-49.25, 125.89) & 4.94 (-4.93, 12.59) \\
 & Fixed loadings ($J = 2$) & 5.16 (3.76, 7.01) & 2.71 & 88.10 (33.17, 143.16) & 8.81 (3.32, 14.32) \\
\hline
MN (1976) & Time-varying loadings & 0.91 (0.47, 2.06) & 0.81 & 42.45 (-14.41, 113.72) & 4.25 (-1.44, 11.37) \\
 & Fixed loadings & 1.59 (0.56, 2.96) & 1.20 & 46.48 (-11.39, 108.33) & 4.65 (-1.14, 10.83) \\
 & Fixed loadings ($J = 2$) & 2.39 (1.72, 3.25) & 1.95 & 37.52 (8.55, 65.20) & 3.75 (0.86, 6.52) \\
\hline
WI (1976) & Time-varying loadings & 0.64 (0.37, 1.14) & 0.46 & 76.91 (26.09, 127.36) & 7.69 (2.61, 12.74) \\
 & Fixed loadings & 0.62 (0.36, 1.15) & 0.46 & 74.13 (32.01, 116.77) & 7.41 (3.20, 11.68) \\
 & Fixed loadings ($J = 2$) & 1.87 (1.30, 2.75) & 1.65 & 95.80 (73.29, 120.04) & 9.58 (7.33, 12.00) \\
\hline
ID (1996) & Time-varying loadings & 1.74 (0.57, 3.34) & 1.23 & -16.47 (-46.92, 17.34) & -3.29 (-9.38, 3.47) \\
 & Fixed loadings & 2.65 (1.68, 3.79) & 1.90 & -16.87 (-41.59, 9.70) & -3.37 (-8.32, 1.94) \\
 & Fixed loadings ($J = 2$) & 3.84 (2.93, 5.03) & 2.42 & -26.63 (-42.75, -11.80) & -5.33 (-8.55, -2.36) \\
\hline
NH (1996) & Time-varying loadings & 1.02 (0.46, 2.58) & 0.87 & 33.65 (-0.77, 65.46) & 6.73 (-0.15, 13.09) \\
 & Fixed loadings & 2.13 (0.53, 3.56) & 1.26 & 27.95 (-7.56, 54.15) & 5.59 (-1.51, 10.83) \\
 & Fixed loadings ($J = 2$) & 2.77 (2.09, 3.66) & 2.05 & 39.07 (27.73, 50.94) & 7.81 (5.55, 10.19) \\
\hline
WY (1996) & Time-varying loadings & 0.79 (0.45, 1.59) & 0.67 & 18.58 (-7.26, 49.47) & 3.72 (-1.45, 9.89) \\
 & Fixed loadings & 0.77 (0.45, 1.48) & 0.66 & 21.05 (-3.39, 45.19) & 4.21 (-0.68, 9.04) \\
 & Fixed loadings ($J = 2$) & 5.50 (4.20, 7.12) & 2.73 & 17.47 (-3.88, 37.77) & 3.49 (-0.78, 7.55) \\
\hline
IA (2008) & Time-varying loadings & 0.71 (0.42, 1.28) & 0.58 & 2.92 (-5.30, 10.84) & 1.46 (-2.65, 5.42) \\
 & Fixed loadings & 0.83 (0.47, 1.52) & 0.71 & 7.20 (0.81, 13.36) & 3.60 (0.40, 6.68) \\
 & Fixed loadings ($J = 2$) & 2.30 (1.75, 3.07) & 1.86 & 3.17 (-1.59, 7.75) & 1.58 (-0.79, 3.88) \\
\hline
MT (2008) & Time-varying loadings & 0.84 (0.45, 1.95) & 0.72 & 5.81 (-5.44, 16.54) & 2.91 (-2.72, 8.27) \\
 & Fixed loadings & 1.03 (0.48, 2.33) & 0.88 & 10.87 (-1.56, 20.33) & 5.44 (-0.78, 10.16) \\
 & Fixed loadings ($J = 2$) & 3.01 (2.33, 3.86) & 2.17 & -9.50 (-15.69, -3.73) & -4.75 (-7.84, -1.86) \\
\hline
CT (2012) & Time-varying loadings & 0.64 (0.40, 1.10) & 0.47 & -0.46 (-3.46, 2.29) & -0.46 (-3.46, 2.29) \\
 & Fixed loadings & 0.80 (0.49, 1.33) & 0.68 & -0.35 (-2.62, 1.91) & -0.35 (-2.62, 1.91) \\
 & Fixed loadings ($J = 2$) & 1.71 (1.09, 2.43) & 1.48 & -1.82 (-4.48, 0.87) & -1.82 (-4.48, 0.87) \\
\hline
\end{tabular}
}
\caption{Results for the election day registration example for all treated states under the time-varying factor loadings model, the fixed factor loadings model and the fixed factor loadings model with $J=2$. Posterior median root mean squared error (with 95\% credible intervals) and log scores are reported for the pre-treated observations. Posterior median estimates of causal effects are those defined in \eqref{eq;EDR_causal_effects} with corresponding credible intervals.}
\label{tab:edr_supp}
\end{table}

\begin{figure}
    \centering
    \includegraphics[width=\linewidth]{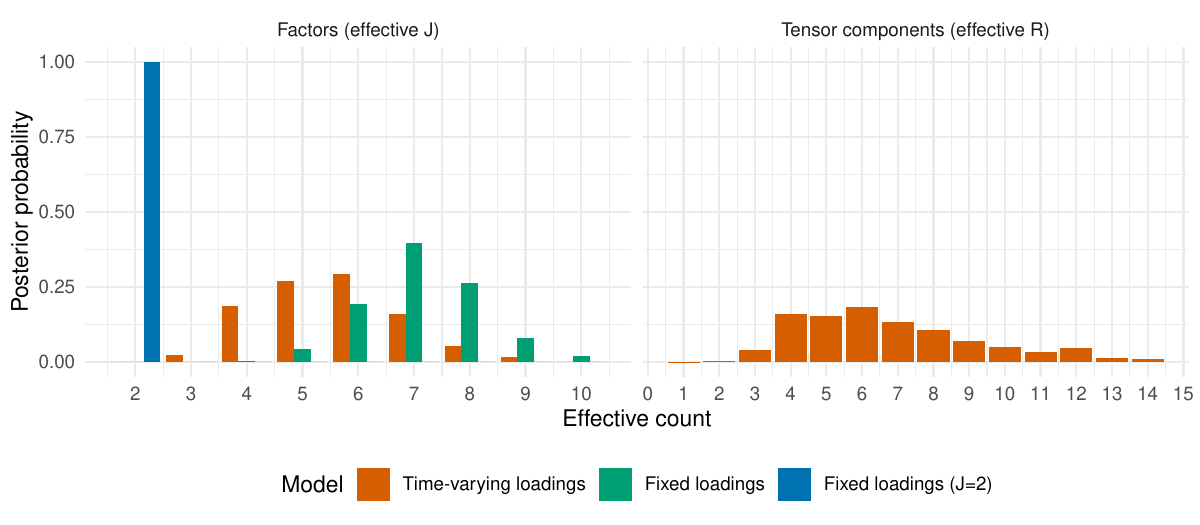}
    \caption{Posterior estimates for the number of factors $J$ in the election day registration data (Section~\ref{sec;7EDR}) under the time-varying loadings and fixed loadings models. Note that the time-varying model requires fewer factors as some of the variation is contained within the tensor components. Further almost no posterior mass is placed on $J=2$ as consider by \citet{xu2017generalized} under either model specification.}
    \label{fig:placeholder}
\end{figure}

\end{document}